\documentclass[a4paper,11pt]{article}
\usepackage[T1]{fontenc}
\usepackage[utf8]{inputenc}
\usepackage{jheppub}
\usepackage{booktabs}
\usepackage{mathtools}
\usepackage{microtype}
\usepackage{subcaption}
\usepackage{placeins}
\graphicspath{{../Fig/}{Fig/}}
\allowdisplaybreaks[1]
\usepackage{xcolor}
\newcommand{\rev}[1]{\textcolor{black}{#1}}
\newenvironment{revblock}{\color{black}}{}

\usepackage[normalem]{ulem}
\makeatletter
\newcommand{\dm}[1]{\begingroup\settowidth{\dimen@}{$#1$}\textcolor{gray}{\rlap{$#1$}\rule[0.55ex]{\dimen@}{0.4pt}}\endgroup}  % deleted math fragment
\makeatother
\newcommand{\zyx}[1]{\textcolor{black}{#1}}
\newcommand{\zyxmod}[1]{\textcolor{black}{#1}}

\newcommand{\figopt}[1]{\textcolor{black}{#1}} 

\newcommand{\Svac}{S_{\mathrm{vac}}^{(q)}}
\newcommand{\SBH}{S_{\mathrm{BH}}}
\newcommand{\SJ}{S_A^{\mathrm{Jac}}}
\newcommand{\SC}{S_A^{\mathrm{cor}}}

\title{ Non-equilibrium dynamics in \boldmath exactly solvable smooth Floquet-driven CFTs}
\author[a,b]{Akihiro Miyata,}
\author[c,d]{Masahiro Nozaki,}
\author[c]{and Yu-Xuan Zhang}
\affiliation[a]{National Institute of Technology, Maizuru College, Kyoto 625-8511, Japan}
\affiliation[b]{Yukawa Institute for Theoretical Physics, Kyoto University, Kitashirakawa Oiwakecho, Sakyo-ku, Kyoto 606-8502, Japan}
\affiliation[c]{School of Quantum \& Kavli Institute of Theoretical Sciences, University of Chinese Academy of Sciences, Beijing 100190, China}
\affiliation[d]{RIKEN Interdisciplinary Theoretical and Mathematical Sciences (iTHEMS), Wako, Saitama 351-0198, Japan}
\emailAdd{a.miyata@maizuru-ct.ac.jp, mnozaki@ucas.ac.cn, zhangyuxuan@ucas.ac.cn}
\abstract{We construct an exactly solvable class of smooth Floquet drives in two-dimensional conformal field theories through a time-dependent unitary conjugation of an inhomogeneous Hamiltonian. 
By factorizing the evolution operator into two static conformal flows, we resolve dynamics throughout each driving cycle. 
Despite an unchanged energy spectrum, varying the drive can turn bounded \textcolor{black}{oscillations of the energy density} into counterpropagating peaks whose heights grow exponentially or polynomially. 
\textcolor{black}{\zyxmod{We consider finite-temperature systems described by two-dimensional holographic conformal field theories, which admit a dual gravitational description.}
We investigate the time dependence of entanglement entropy for a single interval, and then introduce an effective description of its early-time dependence, a quasiparticle picture.
Furthermore, we find that the late-time dependence is beyond this description, and is determined by the characteristic structure of the time-dependent Hamiltonian.} \textcolor{black}{On}  the gravity side, we construct a dual geometry of the smooth drive. The radial profile of the dual black-hole horizon is determined by the boundary stress tensor.
We also propose a post-selected ancilla protocol that reproduces the smooth drive.}
\hypersetup{pdftitle={Non-equilibrium dynamics in exactly solvable smooth Floquet-driven CFTs},pdfauthor={Akihiro Miyata, Masahiro Nozaki, Yu-Xuan Zhang}}
\begin{document}
\maketitle
\clearpage
\raggedbottom
\section{Introduction}
\label{sec:introduction}
 Understanding \rev{thermalization}, energy transport, and information spreading is central to nonequilibrium many-body physics~\cite{Polkovnikov2011,Eisert2015}. Quantum quenches, ranging from \rev{global quenches, which drive the whole system out of equilibrium \cite{CalabreseCardy2006}, to local quenches, which drive it out of equilibrium only in a small region, for instance by inserting a local operator \cite{NozakiNumasawaTakayanagi2014,HeEtAl2014,Nozaki:2014uaa}}, provide controlled probes of these phenomena. In one-dimensional critical systems described at low energies by two-dimensional conformal field theories (2D CFTs), conformal symmetry allows \rev{the dynamics after such quenches} to be studied analytically \cite{CalabreseCardy2005,Calabrese:2016xau}.

 Recently, a class of global \rev{quenches} in 2D CFT based on spatially inhomogeneous deformations of the Hamiltonian density\rev{, introduced in \cite{vekic1993smooth,ueda2008hyperbolic,gendiar2009spherical,gendiar2011suppression,katsura2012sine,Ishibashi:2015jba,Ishibashi:2016bey,Okunishi2016}}, has garnered considerable attention as analytically tractable nonequilibrium processes \zyxmod{\cite{MacCormack:2018rwq,Khetrapal2023,Malvimat:2024vhr,Li:2025rzl,Porey:2026wgb}}. 
 \rev{A Hamiltonian with such a deformation can be regarded as the Hamiltonian of the CFT on a curved spacetime whose metric is determined by the deformation \zyxmod{\cite{Wen:2018vux,deBoer:2023lrd,Erdmenger:2025chu}}}.  The most well-known deformation is the sine-square deformation (SSD) \cite{gendiar2009spherical}. \rev{The quench} by the SSD Hamiltonian was first studied in \cite{Wen:2018vux}, where explicit expressions for the entanglement entropy under open boundary conditions were found. \rev{Quenches of this class have been studied with various boundary conditions and} initial states~\cite{Goto:2021sqx,Kudler-Flam:2023ahk,Bai:2024azk,Miyata:2024gvr,LiuEtAl2025,Bernamonti:2024fgx,Moosavi2024,Mao:2024cnm,Mao:2025hkp}.

 These quench studies focus on evolution under a fixed post-quench Hamiltonian, whereas \rev{one} can also continue to vary \rev{the Hamiltonian} in time, allowing the system to exchange energy with an external drive throughout its evolution \cite{GoldmanDalibard2014, BukovDAlessioPolkovnikov2015}. \rev{In the former case, the energy is conserved and restricts the states that the system can reach; in the latter case, the energy may no longer be conserved, and one expects the system to be less restricted than in the former case. As an example of a time-dependent Hamiltonian, one can consider} a periodic Hamiltonian\rev{, known as a Floquet drive. By} Floquet's theorem \cite{Shirley1965}%
\rev{, one can then separate the evolution into stroboscopic dynamics generated by a time-independent Floquet Hamiltonian and periodic} dynamics within each evolutionary cycle \cite{BukovDAlessioPolkovnikov2015}. \rev{In periodically driven systems, one finds a} series of phenomena that have no equilibrium counterpart \rev{(see, e.g.,~\cite{SenNandySengupta2016,YangEtAl2019FloquetDQPT,ZhouDu2021FloquetDQPT,Das2010Freezing,HegdeEtAl2014Freezing,ElseBauerNayak2016,Zhang2017TimeCrystal,Choi2017TimeCrystal,Lindner2011FloquetTopology,Rechtsman2013PhotonicFloquet,Jotzu2014Haldane})}.
Nevertheless, in interacting systems\rev{, one cannot easily compute the Floquet Hamiltonian~\cite{BukovDAlessioPolkovnikov2015,DAlessioRigol2014} and} has to resort to approximations \cite{Magnus1954,Maricq1982,Maricq1988,RahavGilaryFishman2003}.
More recently, an exactly solvable two-step Floquet \rev{drive} alternating between the \rev{uniform and SSD CFT Hamiltonians was introduced in}~\cite{Wen:2018agb}. Its one-cycle evolution operator implements an $SL(2,\mathbb{R})$ conformal transformation that governs the stroboscopic dynamics, yielding \rev{the heating phase, the non-heating phase, and the transition between them as one varies} the driving parameters~\rev{\cite{Han:2020kwp}. In} the heating phase, energy can concentrate near particular spatial points, with entanglement building up between the surrounding regions \cite{Fan:2019upv}. This spatial structure also enables Floquet cooling of initially thermal states \cite{wen2022floquet}. \rev{For further studies of Floquet CFTs, see~\zyxmod{\cite{Lapierre:2019rwj,Wen:2020wee,Lapierre:2020ftq,Fan:2020orx,Andersen:2020xvu,Das:2021gts,Das:2024lra,Banerjee:2024zqb,Das:2024vqe,Jiang:2024hgt,Lapierre:2025gyf,Gill:2026wcj,Ares:2026vjt}.}}

 \rev{In CFTs, much} of the existing Floquet literature focuses on piecewise-constant \rev{drives, where one periodically switches between time-independent Hamiltonians including inhomogeneous ones. One can extend the curved-spacetime description of inhomogeneous Hamiltonians mentioned above to driven systems} \cite{deBoer:2023lrd,Erdmenger:2025chu} and, via holography, \rev{relate inhomogeneous CFTs with and without drives} to 3D gravity \cite{MacCormack:2018rwq,Goto:2021sqx,deBoer:2023lrd,Jiang:2024hgt,Li:2025rzl,Erdmenger:2025chu}\rev{. However, apart from a recent solvable construction \cite{Lapierre:2025gyf}, smooth drives have so far been treated with Floquet perturbation theory, even when they are} constructed solely by global conformal charges \rev{\cite{Das:2021gts}. Thus, \textcolor{black}{one can explore novel nonequilibrium phenomena induced by smooth drives in CFTs.}    This motivates us to study exactly solvable smooth drives}. From the perspective of CFTs on curved spacetime, smooth drives provide a complementary setting in which the background geometry \rev{changes smoothly in time, rather than jumping at the switching times of piecewise-constant drives. Furthermore, we expect that} exactly solvable smooth \rev{drives} enable a detailed examination of the interplay between driving, geometry, and nonequilibrium dynamics. \rev{With} an exactly solvable \rev{drive, one can also \textcolor{black}{investigate} the dynamics at all times, not only at} stroboscopic times (i.e., integer multiples of the driving period). Although there have been some related discussions for piecewise-constant \rev{drives \cite{Andersen:2020xvu,deBoer:2023lrd,Jiang:2024hgt}, one has not yet fully understood the real-time dynamics} of entanglement and energy transport \rev{under smooth drives}.

 The purpose of this paper is to introduce a new class of solvable smooth \rev{drives} and to study in detail the nonequilibrium dynamics beyond stroboscopic times. Specifically, \rev{we obtain time-dependent Hamiltonians} by conjugating one \rev{time-independent inhomogeneous Hamiltonian, $H_2$,} with the unitary evolution generated by another\rev{, $H_1$, as}
\begin{align}
H(t):=e^{\mathrm{i}H_1 t}H_2 e^{-\mathrm{i}H_1t}.\label{intro-Ht2}
\end{align}
The key advantage of this construction is that the evolution operator factorizes exactly \rev{as}
\begin{equation}
U(t)=e^{\mathrm{i}H_1t}e^{-\mathrm{i}(H_1+H_2)t}\rev{,}\label{uniofH}
\end{equation}
 \rev{which reduces the dynamics to a composition of two static conformal flows}\footnote{A related framework is developed in \cite{Lapierre:2025gyf} using Hamiltonians of the form $H[f_t]=\mathcal U(f_t)H_0\mathcal U(f_t)^{-1}$, where $H_0$ is the \rev{uniform} CFT Hamiltonian and $f_t$ is a general time-dependent conformal transformation\rev{; there, one uses the nonequilibrium dynamics to probe the quantum geometry of Virasoro coherent states, whereas we study the nonequilibrium dynamics itself, such as energy transport and entanglement dynamics}. Our construction fixes the conjugating unitary to $e^{\mathrm{i}H_1t}$, enabling the exact factorization of the evolution operator, while allowing $H_2$ beyond the conformal orbit of $H_0$.}\rev{. In this paper}, we investigate real-time energy transport, entanglement dynamics, and the dual bulk geometry in a holographic CFT%
\rev{, that is, a CFT that admits a dual description in terms of 3D gravity. In the drives we study, $H_1$ is $\lambda$ times the uniform CFT Hamiltonian with real $\lambda$, so that $H(t)$ is periodic in time for $\lambda\neq0$, and $H_2$ is an \zyxmod{$SL^{(q)}(2,\mathbb{R})$} inhomogeneous Hamiltonian \zyxmod{\cite{Han:2020kwp}} whose deformation contains several parameters. By varying $\lambda$ and these parameters, we study the nonequilibrium phenomena that the smooth drives induce (see Section~\ref{sec:smooth-sl2}). Besides being exactly solvable, the drive \eqref{intro-Ht2} admits a geometric realization in} the curved spacetime framework of driven CFT \cite{deBoer:2023lrd,Erdmenger:2025chu} \rev{for parameters at which the corresponding metric is nondegenerate}. In contrast, we develop a complementary realization of \rev{\eqref{intro-Ht2}} based on post-selection projective measurement. \rev{When we combine the target system described by a 2D} CFT with an ancilla qubit \rev{and repeatedly perform} projective measurements\footnote{This idea of \rev{coupling a system described by a CFT to an ancilla and} applying post-selection measurements to the \rev{ancilla} has also been used to generate non-unitary evolution of \rev{such a system}, see \cite{Mao:2025cfl,Bai:2026avl,Lapierre:2025zsg}.}, the \rev{time} evolution of the \rev{target system} converges to the \rev{trajectory in} \eqref{uniofH}.

\subsection*{\rev{Summary of results}}
% Copied from the Summary paragraph of section~\ref{sec:discussion}, unchanged (2026-11-09).

\begin{revblock}
\textcolor{black}{We investigate the non-equilibrium phenomena in the finite-temperature
systems described by $2$D holographic CFTs by studying the time dependence of the energy density and entanglement entropy.}
\begin{itemize}
\item The behavior of the system under the drive changes drastically depending on the choice of $\lambda$ and the parameters of $H_2$, which classifies the drive into the hyperbolic, parabolic, and elliptic types (for details, see \eqref{quadra} and Section~\ref{sec:operator-evolution}).
\begin{itemize}
\item In the hyperbolic and parabolic types, starting from a thermal state, the energy accumulates at late times in $q$ peaks in each of the chiral and antichiral sectors, where the deformation of $H_2$ has $q$ spatial periods on the circle (see \eqref{hmt2}), and these peaks do not disperse under the time evolution. The peaks stay near fixed positions for $\lambda=0$, whereas, for $\lambda\neq0$, the peaks of the two sectors move in opposite directions with asymptotic speed $|\lambda|$. The two types differ in the growth of the peak heights, which is exponential in time in the hyperbolic type and a power law in the parabolic type (see sections~\ref{sec:energy-static} and~\ref{sec:energy-smooth}).
\item In the elliptic type with \textcolor{black}{$\lambda=0$}, energy peaks form, but they spread out under the time evolution, and the energy density returns to the uniform thermal distribution. The energy density is periodic in time for $\lambda=0$ and, in general, quasiperiodic for $\lambda\neq0$ (see sections~\ref{sec:energy-static} and~\ref{sec:energy-smooth}).
\item \textcolor{black}{In our drives of the hyperbolic type, the chiral and antichiral energy peaks continue to grow exponentially throughout each driving cycle (see Section~\ref{sec:energy-smooth}). We compare the accumulation of energy in our drives with that in the piecewise-constant drive studied in \cite{deBoer:2023lrd}. In that drive, one switches between the chiral part of the uniform CFT Hamiltonian and an elliptic M\"obius Hamiltonian in the same chiral sector, and the energy does not accumulate under the evolution by either of them alone. Nevertheless, the energy can accumulate under the drive. In the heating phase, the chiral energy peaks grow over successive cycles. Their heights change during the M\"obius step, whereas the uniform step translates the chiral energy profiles without changing their shapes. Thus, the peak heights in that drive change only during the M\"obius step, whereas those in our drives grow throughout each driving cycle (see Section~\ref{sec:energy-smooth}).}
\end{itemize}
Although $H(t)$ is unitarily equivalent to $H_2$ at each instant, one can change the type by varying $\lambda$ with $H_2$ fixed (see Section~\ref{sec:energy-smooth}). In the realization by measurements, the system itself evolves with $H_2$ alone, and the coupling to the ancilla and the measurements turn this evolution into the one under $H(t)$ with $\lambda\neq0$. Hence, they can change the dynamical behavior of the system drastically (see Section~\ref{sec:ancilla}). Since one can regard an inhomogeneous Hamiltonian as the Hamiltonian of the CFT on a curved spacetime, the interaction with the ancilla and the measurements change the geometry of this spacetime.
\item We find that, as with the behavior of the energy density, the time dependence of the entanglement entropy of a single interval falls into the hyperbolic, parabolic, and elliptic types. In particular, we find that, in the high-temperature limit, a quasiparticle picture explains this time dependence at early times. In this picture, the number of quasiparticles inside the interval gives the entanglement entropy, and the drive determines the distribution of these quasiparticles (see Section~\ref{sec:earlytimeEE}). Furthermore, at late times, we find that the entanglement entropy behaves in a way that the quasiparticle picture \textcolor{black}{may not}  explain. At these times, in the hyperbolic and parabolic types, the energy peaks inside the interval determine the behavior of the entanglement entropy. When the interval contains some but not all of the energy peaks, the entanglement entropy grows linearly in time in the hyperbolic type and logarithmically in the parabolic type. In the elliptic type, it is periodic or quasiperiodic in time (see \textcolor{black}{Sections~\ref{sec:earlytimeEE} and~\ref{sec:entanglement}}). As with the behavior of the energy density, the behavior of the entanglement entropy for $\lambda=0$ and that for $\lambda\neq0$ can belong to different types for a given $H_2$. Moreover, for $\lambda\neq0$, the energy peaks in the hyperbolic and parabolic types move, and the number of the peaks inside the interval can change within each driving period. Hence, the behavior of the entanglement entropy can also change within each driving period.
\item On the gravity side, the time evolution of the system under the drive appears as an inhomogeneous deformation, in time, of the horizon of the dual black hole. The chiral and antichiral sectors of the energy density determine this deformation (see \eqref{rphorizon}). Since the behavior of these sectors falls into the hyperbolic, parabolic, and elliptic types, as described above, the behavior of the horizon also falls into these three types (for details, see Section~\ref{sec:holography}). As with the behavior of the energy density and the entanglement entropy, the behavior of the horizon for $\lambda=0$ and that for $\lambda\neq0$ can belong to different types for a given $H_2$.
\end{itemize}
\end{revblock}

\subsection*{\rev{Organization of this paper}}
 The remainder of this paper is organized as follows. In \rev{Section}~\ref{sec:background}, we first review the general setting of time-dependent driven CFT, derive the Heisenberg evolution of primary operators, and then introduce our solvable time-dependent drive in \rev{Section} \ref{sec:protocol}. In \rev{Section} \ref{sec:smooth-sl2}, we focus on the \rev{drives described above: we} study the real-time evolution of \rev{the energy density in Section~\ref{sec:energy},} develop a quasiparticle description of the early-time entanglement entropy \rev{of a single interval} in \rev{Section~\ref{sec:earlytimeEE},} investigate how its late-time behavior varies within each driving period in \rev{Section~\ref{sec:entanglement}, and realize the drive by post-selecting projective measurements on an ancilla in Section~\ref{sec:ancilla}. In Section~\ref{sec:holography}, we construct the} dual bulk geometry of \rev{the drive and} analyze the evolution of the deformed horizon profile. Section~\ref{sec:discussion} \rev{discusses} our findings and future directions. Appendix~\ref{sec:curved}  reviews the curved-spacetime correspondence\rev{, and Appendix}~\ref{appb:TEofEE} supplies detailed calculations of entanglement entropy and comparisons with the quasiparticle predictions.

\section{Time-dependent drives in a conformal field theory}
\label{sec:background}
\subsection{Setup}
\label{sec:setup}

% \textcolor{red}{(AM: The font used for the imaginary unit "$i$" in this section differs from that in the subsequent sections "$\mathrm{i}$", so we should make it consistent.)   }

\begin{revblock}
We study the real-time nonequilibrium dynamics of a quantum many-body system described by a two-dimensional CFT with central charge $c$, placed on a spatial circle of circumference $L$ and driven by time-dependent, spatially inhomogeneous Hamiltonians built from the stress tensor,
\end{revblock}
\begin{equation}
\label{Ht}
 H(t)=\frac{1}{2\pi}\int_0^L dx\,
 \bigl[v_t(x)T(\mathrm{i}x)+\bar v_t(x)\bar T(-\mathrm{i}x)\bigr].
\end{equation}
\begin{revblock}
Here, $T$ and $\bar T$ are the chiral and antichiral components of the stress tensor, specified below, and the envelopes $v_t(x)$ and $\bar v_t(x)$ are real, smooth functions of $x$ with period $L$. The time $t$ enters only through the envelopes; it is the physical time of the drive.
\end{revblock}

\rev{The ingredients of the CFT entering \eqref{Ht} are specified as follows. We use the complex coordinates of the Euclidean cylinder,}
\begin{equation}
 w=\tau+\mathrm{i}x,\qquad \bar w=\tau-\mathrm{i}x,\qquad x\sim x+L,
\end{equation}
\begin{revblock}
where $\tau\in\mathbb R$ is the Euclidean time; it is unrelated to the drive time $t$. The operators $T(\mathrm{i}x)$ and $\bar T(-\mathrm{i}x)$ in \eqref{Ht} are the chiral and antichiral components of the stress tensor, $T(w)=-2\pi T_{ww}(w)$ and $\bar T(\bar w)=-2\pi T_{\bar w\bar w}(\bar w)$, placed on the slice $\tau=0$ of this cylinder, that is, at $w=\mathrm{i}x$ and $\bar w=-\mathrm{i}x$. \zyxmod{Their mode expansions} \textcolor{black}{\zyxmod{are}}
\begin{equation}
\label{eq:modes}
 T(w)=\Bigl(\frac{2\pi}{L}\Bigr)^2\sum_{n\in\mathbb Z}\Bigl(L_n-\frac{c}{24}\delta_{n,0}\Bigr)e^{-2\pi nw/L},
 \qquad
 \bar T(\bar w)=\Bigl(\frac{2\pi}{L}\Bigr)^2\sum_{n\in\mathbb Z}\Bigl(\bar L_n-\frac{c}{24}\delta_{n,0}\Bigr)e^{-2\pi n\bar w/L},
\end{equation}
where $L_n$ and $\bar L_n$ are two commuting copies of the Virasoro generators with central charge $c$, satisfying $L_n^\dagger=L_{-n}$ and $\bar L_n^\dagger=\bar L_{-n}$. On the slice $\tau=0$, the expansions \eqref{eq:modes} reduce to
\begin{equation}
\label{eq:modes-slice}
 T(\mathrm{i}x)=\Bigl(\frac{2\pi}{L}\Bigr)^2\sum_n\Bigl(L_n-\frac{c}{24}\delta_{n,0}\Bigr)e^{-2\pi \mathrm{i}nx/L},
 \qquad
 \bar T(-\mathrm{i}x)=\Bigl(\frac{2\pi}{L}\Bigr)^2\sum_n\Bigl(\bar L_n-\frac{c}{24}\delta_{n,0}\Bigr)e^{2\pi \mathrm{i}nx/L}.
\end{equation}
For $v_t=\bar v_t=1$, \eqref{Ht} reduces to the Hamiltonian of the undeformed CFT,
\end{revblock}
\begin{equation}
\label{eq:HCFT}
 H_{\mathrm{CFT}}=\frac{1}{2\pi}\int_0^L dx\,(T+\bar T)
 =\frac{2\pi}{L}\left(L_0+\bar L_0-\frac{c}{12}\right),
\end{equation}
\rev{whose energy density we denote by $T_{00}(x):=\frac{1}{2\pi}\bigl[T(\mathrm{i}x)+\bar T(-\mathrm{i}x)\bigr]$.}

\rev{\zyxmod{We expand} the envelopes in Fourier modes} \textcolor{black}{as}
\begin{equation}
 v_t(x)=\sum_n\hat v_t(n)e^{2\pi \mathrm{i}nx/L},\qquad
 \bar v_t(x)=\sum_n\hat{\bar v}_t(n)e^{2\pi \mathrm{i}nx/L}\zyxmod{.}
\end{equation}
\rev{\zyxmod{We substitute these expansions and~\eqref{eq:modes-slice} into~\eqref{Ht}. The integral over $x$ selects matching Fourier modes, giving}}
\begin{equation}
\label{eq:Hmodes}
 H(t)=\frac{2\pi}{L}\sum_n\left[
 \hat v_t(n)\left(L_n-\frac{c}{24}\delta_{n,0}\right)
 +\hat{\bar v}_t(-n)\left(\bar L_n-\frac{c}{24}\delta_{n,0}\right)
 \right].
\end{equation}
\rev{Reality of the envelopes gives $\hat v_t(-n)=\hat v_t(n)^*$ and $\hat{\bar v}_t(-n)=\hat{\bar v}_t(n)^*$, so that $H(t)$ is Hermitian. The Fourier support of the envelopes determines which Virasoro modes appear in $H(t)$.}

\rev{We now study how the Hamiltonian \eqref{Ht} acts on local operators. For this purpose, we work in the Heisenberg picture and consider} a primary operator $\mathcal O$ of weights $(h,\bar h)$, inserted \rev{on the slice $\tau=0$} at $(w_0,\bar w_0)=(\mathrm{i}x,-\mathrm{i}x)$. Its evolution is generated by
\begin{equation}
\label{eq:unitary-evolution2}
 U(t)=\overleftarrow{\mathcal T}
 \exp\left[-\mathrm{i}\int_0^t dt'\,H(t')\right],
\end{equation}
where later times are ordered to the left.
\begin{revblock}
\textcolor{black}{We use the} action of the Virasoro generators on a primary,
\begin{equation}
\label{eq:Ln-primary}
 [L_n,\mathcal O(w,\bar w)]=\frac{L}{2\pi}e^{2\pi nw/L}\Bigl(\partial_w+\frac{2\pi n}{L}h\Bigr)\mathcal O(w,\bar w),
\end{equation}
and similarly for $\bar L_n$\textcolor{black}{. Substituting \eqref{eq:Hmodes} into $[H(t),\mathcal O(w,\bar w)]$, we then obtain}
\begin{equation}
\label{eq:comm}
 [H(t),\mathcal O(w,\bar w)]
 =\bigl(\zeta_t(w)\partial_w+h\,\partial_w\zeta_t(w)
 +\bar\zeta_t(\bar w)\partial_{\bar w}+\bar h\,\partial_{\bar w}\bar\zeta_t(\bar w)\bigr)\mathcal O(w,\bar w),
\end{equation}
where $\zeta_t(w):=\sum_n\hat v_t(n)e^{2\pi nw/L}$ and $\bar\zeta_t(\bar w):=\sum_n\hat{\bar v}_t(n)e^{-2\pi n\bar w/L}$ reduce on the slice to $\zeta_t(\mathrm{i}x)=v_t(x)$ and $\bar\zeta_t(-\mathrm{i}x)=\bar v_t(x)$. Integrating the Heisenberg equation $\partial_t\bigl[U^\dagger\mathcal O\,U\bigr]=\mathrm{i}U^\dagger[H(t),\mathcal O]U$ with \eqref{eq:comm}, \zyxmod{we find that} the time evolution acts geometrically as
\end{revblock}
\begin{equation}
\label{eq:geom}
 U(t)^\dagger\mathcal O(w_0,\bar w_0)U(t)
 =\left(\frac{\partial w_{\mathrm{new}}}{\partial w_0}\right)^h
 \left(\frac{\partial\bar w_{\mathrm{new}}}{\partial\bar w_0}\right)^{\bar h}
 \mathcal O(w_{\mathrm{new}},\bar w_{\mathrm{new}}),
\end{equation}
where the maps satisfy the transport equations
\begin{align}
\label{eq:euclidean-transport-main}
 \partial_t w_{\mathrm{new}}
 &=\mathrm{i}\,\rev{\zeta_t(w_0)}\,\partial_{w_0}w_{\mathrm{new}},
 & w_{\mathrm{new}}(0,w_0)&=w_0,\nonumber\\
 \partial_t\bar w_{\mathrm{new}}
 &=\mathrm{i}\,\rev{\bar\zeta_t(\bar w_0)}\,\partial_{\bar w_0}\bar w_{\mathrm{new}},
 &\bar w_{\mathrm{new}}(0,\bar w_0)&=\bar w_0.
\end{align}
\rev{Since \eqref{eq:geom} follows from the commutation relations \eqref{eq:comm} alone, the holomorphic and antiholomorphic coordinates are mapped independently, and $\bar w_{\mathrm{new}}\neq w_{\mathrm{new}}^*$ in general.} For $v_t=\bar v_t=1$, the solution is $w_{\mathrm{new}}=\mathrm{i}(x+t)$ and $\bar w_{\mathrm{new}}=-\mathrm{i}(x-t)$. \rev{The action of the drive on local operators is thus determined by the transport equations \eqref{eq:euclidean-transport-main}, which we solve in the next subsection for a class of drives.}

\subsection{A solvable time-dependent protocol}
\label{sec:protocol}

For \rev{general} envelopes, the transport equations\rev{~\eqref{eq:euclidean-transport-main}} need not admit an explicit solution. \rev{Exact solutions have been obtained for inhomogeneous quenches, where the envelopes are time-independent~\cite{Goto:2021sqx,Moosavi2024,Jiang:2024hgt}, and for Floquet drives built from piecewise-constant envelopes~\cite{Wen:2018agb,Fan:2019upv,Fan:2020orx}; in both cases the maps reduce to compositions of static flows.}  \zyxmod{Apart from a recent solvable construction \cite{Lapierre:2025gyf}, smooth drives have so far been treated perturbatively~\cite{Das:2021gts}.} \zyxmod{We generalize the construction of \cite{Lapierre:2025gyf} from the perspective of conformal orbits.} We consider a smooth\rev{, genuinely time-dependent} family \rev{of drives that is nevertheless exactly solvable,} obtained by conjugating one static inhomogeneous Hamiltonian by another\rev{,}
\begin{equation}
\label{ourHt}
 H(t)=e^{\mathrm{i}H_1t}H_2e^{-\mathrm{i}H_1t},
\end{equation}
where \rev{$H_1$ and $H_2$ are static Hamiltonians of the form \eqref{Ht},}
\begin{equation}
 H_i=\frac{1}{2\pi}\int_0^L dx\,
 \bigl[v_i(x)T(\mathrm{i}x)+\bar v_i(x)\bar T(-\mathrm{i}x)\bigr],\qquad i=1,2.
\end{equation}
% EDITORIAL CORRECTION: The source has opposite conjugation signs in (ourHt).
% The convention here is fixed by its later factorization, Fourier modes, and traveling-wave envelopes.
If $H_1$ and $H_2$ are Hermitian, so is $H(t)$.

% TODO: State the global regularity assumptions for the general conjugated-envelope formula.

\rev{The key property of this protocol is that the time-evolution operator factorizes as}
\begin{equation}
\label{eq:U-factorization-main}
 U(t)=\overleftarrow{\mathcal T}\exp\left[-\mathrm{i}\int_0^t dt'\,H(t')\right]
 =e^{\mathrm{i}H_1t}e^{-\mathrm{i}(H_1+H_2)t}.
\end{equation}
Indeed, the expression on the right is the identity at $t=0$\rev{, and}
\begin{revblock}
\begin{equation}
 \partial_t\bigl[e^{\mathrm{i}H_1t}e^{-\mathrm{i}(H_1+H_2)t}\bigr]
 =-\mathrm{i}\,e^{\mathrm{i}H_1t}H_2e^{-\mathrm{i}H_1t}\;e^{\mathrm{i}H_1t}e^{-\mathrm{i}(H_1+H_2)t}
 =-\mathrm{i}H(t)\,U(t).
\end{equation}
\end{revblock}

\begin{revblock}
Each factor in \eqref{eq:U-factorization-main} is generated by a time-independent Hamiltonian, $H_1$ or $H_{1+2}:=H_1+H_2$. Its action on a primary operator is therefore of the form \eqref{eq:geom}, with a pair of maps that we denote by $w_{I,t}$ and $\bar w_{I,t}$ for the Hamiltonian $H_I$, $I=1,1+2$,
\end{revblock}
\begin{equation}
\label{eq:HI-action}
 e^{\mathrm{i}H_It}\mathcal O(w_0,\bar w_0)e^{-\mathrm{i}H_It}
 =\left(\frac{\partial w_{I,t}}{\partial w_0}\right)^h
 \left(\frac{\partial\bar w_{I,t}}{\partial\bar w_0}\right)^{\bar h}
 \mathcal O(w_{I,t},\bar w_{I,t}).
\end{equation}
\rev{Since the two factors of \eqref{eq:U-factorization-main} act in succession, with the inner factor $e^{-\mathrm{i}H_1t}$ acting first, the map $w_{\mathrm{new}}$ in \eqref{eq:geom} is given by}
\begin{align}
\label{eflow}
 w_{\mathrm{new}}(t,w_0)&=w_{1+2,t}\circ w_{1,-t}(w_0),\nonumber\\
 \bar w_{\mathrm{new}}(t,\bar w_0)&=\bar w_{1+2,t}\circ\bar w_{1,-t}(\bar w_0).
\end{align}

\textcolor{black}{We write} $v_{1+2}=v_1+v_2$ and $\bar v_{1+2}=\bar v_1+\bar v_2$ \rev{for the envelopes of $H_{1+2}$, and $\zeta_I(w):=\sum_n\hat v_I(n)e^{2\pi nw/L}$, $\bar\zeta_I(\bar w):=\sum_n\hat{\bar v}_I(n)e^{-2\pi n\bar w/L}$ as in Section~\ref{sec:setup}\textcolor{black}{. Since} $H_I$ does not depend on $t$,} \rev{the maps satisfy differential equations in which $t$ does not appear explicitly,}
\begin{align}
\label{eq:euclidean-transport-main2}
 \partial_t w_{I,t}&=\mathrm{i}\,\rev{\zeta_I(w_{I,t})},
 &w_{I,\rev{t=}0}(w\rev{_0})&=w\rev{_0},\nonumber\\
 \partial_t\bar w_{I,t}&=\mathrm{i}\,\rev{\bar\zeta_I(\bar w_{I,t})},
 &\bar w_{I,\rev{t=}0}(\bar w\rev{_0})&=\bar w\rev{_0},\qquad I=1,1+2.
\end{align}
\begin{revblock}
Since $\zeta_I(\mathrm{i}x)=v_I(x)$ is real, a map starting from a point $w_0=\mathrm{i}x$ on the slice $\tau=0$ stays on it. \textcolor{black}{We write} $w_{I,t}(\mathrm{i}x)=\mathrm{i}\,x^+_{I,t}(x)$ and $\bar w_{I,t}(-\mathrm{i}x)=-\mathrm{i}\,x^-_{I,t}(x)$, \textcolor{black}{where} the real functions $x^\pm_{I,t}$ are maps of the spatial circle, satisfying
\begin{align}
\label{eq:real-flows}
 \partial_t x^+_{I,t}(x)&=v_I(x^+_{I,t}(x)),
 &x^+_{I,0}(x)&=x,\nonumber\\
 \partial_t x^-_{I,t}(x)&=-\bar v_I(x^-_{I,t}(x)),
 &x^-_{I,0}(x)&=x.
\end{align}
\end{revblock}

\begin{revblock}
Up to a term proportional to the identity, which affects neither Heisenberg-picture operators nor density matrices, $H(t)$ is a drive of the form \eqref{Ht}, with the envelopes
\begin{equation}
\label{eq:conjugated-envelopes}
 v_t(x)=\frac{v_2\bigl(x^+_{1,-t}(x)\bigr)}{\partial_x x^+_{1,-t}(x)},\qquad
 \bar v_t(x)=\frac{\bar v_2\bigl(x^-_{1,-t}(x)\bigr)}{\partial_x x^-_{1,-t}(x)}.
\end{equation}
If $v_1$ has no zeros, $\partial_x x^+_{1,-t}(x)=v_1\bigl(x^+_{1,-t}(x)\bigr)/v_1(x)$, and \eqref{eq:conjugated-envelopes} reduces to the ratio $v_t=v_1\,(v_2/v_1)\circ x^+_{1,-t}$. The form \eqref{eq:conjugated-envelopes} itself remains valid at zeros of $v_1$.
\end{revblock}

\section{Smooth drives generated by \texorpdfstring{$\mathfrak{sl}^{(q)}(2,\mathbb R)$}{sl(2,R)} deformations}
\label{sec:smooth-sl2}

\begin{revblock}
The static Hamiltonians $H_1$ and $H_2$ of Section~\ref{sec:protocol} are of the form \eqref{Ht}, and their mode expansions follow from \eqref{eq:Hmodes} with $v_t$ replaced by the static envelopes $v_I$. For general envelopes, infinitely many Virasoro modes appear. We restrict the Fourier support of $v_I$ and $\bar v_I$ ($I=1,2$) to $\{0,\pm q\}$ with integer $q\ge1$, that is, to envelopes of the form,
\end{revblock}
\begin{equation}
\label{eq:slq-envelope}
 v(x)=\sigma_0+\sigma_+\cos\frac{2\pi qx}{L}
 +\sigma_-\sin\frac{2\pi qx}{L},
 \qquad \sigma_0,\sigma_+,\sigma_-\in\mathbb R,
\end{equation}
\begin{revblock}
so that each $H_I$ is built from $L_0$, $L_{\pm q}$ and their antichiral counterparts alone. After a central shift of $L_0$, these modes close on an $\mathfrak{sl}(2,\mathbb R)$ algebra,
\begin{equation}
\label{eq:slq}
 L^{(q)}_0:=\frac1q\Bigl(L_0+\frac{c}{24}(q^2-1)\Bigr),\qquad
 L^{(q)}_{\pm1}:=\frac1q L_{\pm q},\qquad
 [L^{(q)}_m,L^{(q)}_{m'}]=(m-m')L^{(q)}_{m+m'},\quad m,m'\in\{0,\pm1\}.
\end{equation}
We call this algebra $\mathfrak{sl}^{(q)}(2,\mathbb R)$. Since $H_1$, $H_2$ and $H_{1+2}=H_1+H_2$ all belong to this finite-dimensional algebra, the maps $w_{I,t}$ and $\bar w_{I,t}$ of \eqref{eq:euclidean-transport-main2} become M\"obius transformations, which can be obtained in closed form (see Section~\ref{sec:operator-evolution}).
\end{revblock}

We take $H_1$ and $H_2$ from this class. More specifically, we choose $H_1=\lambda H_{\mathrm{CFT}}$ \rev{with real $\lambda$, where $H_{\mathrm{CFT}}$ is the uniform Hamiltonian \eqref{eq:HCFT}}, while allowing a general envelope \rev{of the form \eqref{eq:slq-envelope}} for $H_2$\rev{,}
\begin{align}
\label{hmt2}
 H_I&=\frac{1}{2\pi}\int_0^L dx\,
 [v_I(x)T(\mathrm{i}x)+\bar v_I(x)\bar T(-\mathrm{i}x)],\qquad I=1,2,\nonumber\\
 v_1&=\bar v_1=\lambda,\nonumber\\
 v_2(x)&=\sigma_0+\sigma_+\cos\frac{2\pi qx}{L}
 +\sigma_-\sin\frac{2\pi qx}{L},\qquad \bar v_2(x)=v_2(-x).
\end{align}
\begin{revblock}
Since $v_1=\bar v_1=\lambda$, the real maps $x^\pm_{1,t}$ of \eqref{eq:real-flows} are translations, $x^\pm_{1,-t}(x)=x\mp\lambda t$, and \eqref{eq:conjugated-envelopes} gives the envelopes of $H(t)$ as
\end{revblock}
\begin{align}
\label{eq:sl2-time-dependent-envelopes}
 v_t(x)&=v_2(x-\lambda t)
 =\sigma_0+\sigma_+\cos\frac{2\pi q(x-\lambda t)}{L}
 +\sigma_-\sin\frac{2\pi q(x-\lambda t)}{L},\nonumber\\
 \bar v_t(x)&=\rev{\bar v_2(x+\lambda t)=}v_t(-x).
\end{align}
\begin{revblock}
Their Fourier coefficients are $\hat v_t(0)=\sigma_0$ and $\hat v_t(\pm q)=\tfrac12(\sigma_+\mp \mathrm{i}\sigma_-)e^{\mp2\pi \mathrm{i}q\lambda t/L}$, with $\hat{\bar v}_t(m)=\hat v_t(-m)$. Substituting them into \eqref{eq:Hmodes}, \textcolor{black}{we obtain} the time-dependent Hamiltonian \textcolor{black}{as}
\end{revblock}
\begin{align}
\label{eq:H-time-sl2-integral-main}
  H(t)&=\frac{2\pi}{L}\left\{
 \sigma_0\left(L_0+\bar L_0-\frac{c}{12}\right)
 +\frac{\sigma_+}{2}\left[e^{-2\pi \mathrm{i}q\lambda t/L}(L_q+\bar L_q)
 +e^{2\pi \mathrm{i}q\lambda t/L}(L_{-q}+\bar L_{-q})\right]\right.\nonumber\\
 &\hspace{1.3cm}\left.
 +\frac{\sigma_-}{2\mathrm{i}}\left[e^{-2\pi \mathrm{i}q\lambda t/L}(L_q+\bar L_q)
 -e^{2\pi \mathrm{i}q\lambda t/L}(L_{-q}+\bar L_{-q})\right]\right\},
\end{align}
\rev{in which the coefficients of $L_{\pm q}+\bar L_{\pm q}$ are $\frac{\pi}{L}(\sigma_+\mp \mathrm{i}\sigma_-)e^{\mp2\pi \mathrm{i}q\lambda t/L}$. Thus, $H(t)$ lies in $\mathfrak{sl}^{(q)}(2,\mathbb R)$ for all $t$.} For $\lambda\ne0$ and \rev{$(\sigma_+,\sigma_-)\neq(0,0)$, $v_t$ is periodic in $t$  and} the fundamental drive period is
\begin{equation}
\label{eq:Tdrive}
 T_{\mathrm{drive}}=\frac{L}{q|\lambda|},\qquad
 H(t+T_{\mathrm{drive}})=H(t).
\end{equation}
When $\lambda=0$, the protocol reduces to \zyx{an inhomogeneous quench} by $H_2$\rev{; when $(\sigma_+,\sigma_-)=(0,0)$, $H(t)=\sigma_0H_{\mathrm{CFT}}$ is uniform and time independent.} 

\subsection{Operator evolution in the Heisenberg picture}
\label{sec:operator-evolution}

\begin{revblock}
We now determine the maps $w_{I,t}$ and $\bar w_{I,t}$ of \eqref{eq:euclidean-transport-main2} for $H_1$ and $H_{1+2}$. Through \eqref{eflow}, these maps give the evolution of primary operators \textcolor{black}{in} \eqref{eq:geom}. For $H_1=\lambda H_{\mathrm{CFT}}$, we have $\zeta_1=\bar\zeta_1=\lambda$, and \eqref{eq:euclidean-transport-main2} gives
\begin{equation}
\label{shizi1}
 w_{1,t}(w_0)=w_0+\mathrm{i}\lambda t,\qquad
 \bar w_{1,t}(\bar w_0)=\bar w_0+\mathrm{i}\lambda t.
\end{equation}
Since these maps are translations along the spatial circle, their Jacobians are unity. By \eqref{eflow} and \eqref{shizi1}, the map for the drive is $w_{\mathrm{new}}(t,w_0)=w_{1+2,t}(w_0-\mathrm{i}\lambda t)$, so that the factor $e^{\mathrm{i}H_1t}$ in \eqref{eq:U-factorization-main} only translates the point from which the evolution by $H_{1+2}$ starts.
\end{revblock}

\begin{revblock}
We next turn to $H_{1+2}$, whose envelopes are $v_{1+2}(x)=\sigma_0+\lambda+\sigma_+\cos\frac{2\pi qx}{L}+\sigma_-\sin\frac{2\pi qx}{L}$ and $\bar v_{1+2}(x)=v_{1+2}(-x)$. We exclude the trivial case $(\sigma_+,\sigma_-)=(0,0)$, in which $H(t)=\sigma_0H_{\mathrm{CFT}}$ is uniform and time independent. We introduce the exponential coordinates as
\begin{equation}
\label{zhishu}
 z=e^{2\pi qw/L},\qquad \bar z=e^{2\pi q\bar w/L}.
\end{equation}
Since $H_{1+2}$ is a linear combination of the generators $L^{(q)}_{0,\pm1}$ in \eqref{eq:slq} and their antichiral counterparts, \textcolor{black}{in $z$ coordinate,} the transformation~\eqref{eq:HI-action} generated by $H_{1+2}$ acts as a M\"obius transformation. This transformation maps the unit circle $|z|=1$, which corresponds to the slice $\tau=0$, to itself (see \eqref{eq:real-flows}), and it reduces to the identity at $t=0$. Hence, $z_{1+2,t}:=e^{2\pi qw_{1+2,t}/L}$ takes the form
\begin{equation}
\label{emob}
 z_{1+2,t}(z)=\frac{{\mathcal A}(t)z+{\mathcal B}(t)}{{\mathcal B}(t)^*z+{\mathcal A}(t)^*},
\end{equation}
where $|{\mathcal A}(t)|^2-|{\mathcal B}(t)|^2=1$, ${\mathcal A}(0)=1$, and ${\mathcal B}(0)=0$. Note that ${\mathcal A}(t)$ and ${\mathcal B}(t)$ are determined by $H_{1+2}$, and their explicit forms are given in \eqref{eq:static-sl2-ab} below. \textcolor{black}{Then, we obtain $w_{1+2,t}$ as}
\begin{equation}
\label{eq:w12}
 w_{1+2,t}(w_0)=\frac{L}{2\pi q}\log\frac{{\mathcal A}(t)\,e^{2\pi qw_0/L}+{\mathcal B}(t)}{{\mathcal B}(t)^*e^{2\pi qw_0/L}+{\mathcal A}(t)^*},
\end{equation}
where the branch of the logarithm is fixed by continuity in $t$ from $w_{1+2,0}(w_0)=w_0$. Since $\bar v_{1+2}(x)=v_{1+2}(-x)$ implies $\bar\zeta_{1+2}=\zeta_{1+2}$, the antichiral maps $\bar z_{1+2,t}$ and $\bar w_{1+2,t}$ are given by the same functions.
\end{revblock}

\begin{revblock}
To determine the late-time behavior of $w_{1+2,t}$, we classify the transformation \eqref{emob}, which we write in terms of the matrix
\begin{equation}
\label{eq:Mt}
 M(t):=\begin{pmatrix}{\mathcal A}(t)&{\mathcal B}(t)\\{\mathcal B}(t)^*&{\mathcal A}(t)^*\end{pmatrix}\in SU(1,1)\cong SL(2,\mathbb R).
\end{equation}
Since the transformations generated by $H_{1+2}$ compose as $M(t+t')=M(t)M(t')$, we have $M(t)=e^{tX}$ with $X:=\dot M(0)$. Comparing the derivative of \eqref{emob} at $t=0$ with \eqref{eq:euclidean-transport-main2}, in which $\zeta_{1+2}=\sigma_0+\lambda+\frac12(\sigma_+-\mathrm{i}\sigma_-)z+\frac12(\sigma_++\mathrm{i}\sigma_-)z^{-1}$ in the coordinate $z$, we find
\begin{equation}
\label{eq:generator}
 X=\frac{\pi q}{L}\begin{pmatrix} \mathrm{i}(\sigma_0+\lambda) & \mathrm{i}\sigma_+-\sigma_-\\ -\mathrm{i}\sigma_+-\sigma_- & -\mathrm{i}(\sigma_0+\lambda)\end{pmatrix}.
\end{equation}
The generator $X$ in \eqref{eq:generator} satisfies $X^2=(\pi q/L)^2c^{(2)}\mathbf 1$ with
\begin{equation}
\label{quadra}
 c^{(2)}=\sigma_+^2+\sigma_-^2-(\sigma_0+\lambda)^2,
\end{equation}
so that the sign of $c^{(2)}$ determines the type of the time dependence of $e^{tX}$, and hence that of $w_{1+2,t}$. We call the transformation hyperbolic, elliptic, or parabolic for $c^{(2)}>0$, $c^{(2)}<0$, or $c^{(2)}=0$, respectively. In Floquet CFTs, the same classification, applied to the transformation over one period of piecewise-constant drives, distinguishes the heating phase, the non-heating phase, and the transition between them~\cite{Wen:2018agb,Han:2020kwp}. Here, the classification is applied to the transformation generated by $H_{1+2}$ in the factorization~\eqref{eq:U-factorization-main} of the smooth drive. As shown below, the three classes differ in the late-time behavior of $w_{1+2,t}$, which underlies the behaviors of the energy density and the entanglement entropy in \zyx{Sections}~\ref{sec:energy-smooth} and~\ref{sec:entropy-smooth} below. With 
\begin{align}
\zyx{\mathcal{C}:=\sqrt{|c^{(2)}|}=\sqrt{|\sigma_+^2+\sigma_-^2-(\sigma_0+\lambda)^2|}},\label{mathcalC}
\end{align}
expanding $e^{tX}$ gives the coefficients \textcolor{black}{as}
\begin{equation}
\label{eq:static-sl2-ab}
\begin{array}{c|c|c}
 &{\mathcal A}(t)&{\mathcal B}(t)\\[3pt]\hline
 \text{hyperbolic}
 &\displaystyle\cosh\frac{\pi q\mathcal Ct}{L}
 +\mathrm{i}\frac{\sigma_0+\lambda}{\mathcal C}\sinh\frac{\pi q\mathcal Ct}{L}
 &\displaystyle\frac{\mathrm{i}\sigma_+-\sigma_-}{\mathcal C}\sinh\frac{\pi q\mathcal Ct}{L}\\[9pt]
 \text{elliptic}
 &\displaystyle\cos\frac{\pi q\mathcal Ct}{L}
 +\mathrm{i}\frac{\sigma_0+\lambda}{\mathcal C}\sin\frac{\pi q\mathcal Ct}{L}
 &\displaystyle\frac{\mathrm{i}\sigma_+-\sigma_-}{\mathcal C}\sin\frac{\pi q\mathcal Ct}{L}\\[9pt]
 \text{parabolic}
 &\displaystyle1+\mathrm{i}\frac{(\sigma_0+\lambda)\pi qt}{L}
 &\displaystyle\frac{(\mathrm{i}\sigma_+-\sigma_-)\pi qt}{L}
\end{array}
\end{equation}
\end{revblock}
% EDITORIAL CORRECTION: sigma_0 in A(t) is replaced by sigma_0+lambda, as required by H_1+H_2 and |A|^2-|B|^2=1.

\begin{figure}[htbp]
\centering
\begin{subfigure}[b]{0.32\textwidth}
 \centering
 \includegraphics[width=\linewidth]{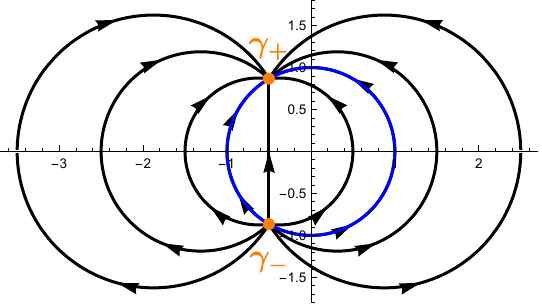}
 \caption{\rev{Hyperbolic case}}
 \label{fig:mobius-hyperbolic}
\end{subfigure}\hfill
\begin{subfigure}[b]{0.32\textwidth}
 \centering
 \includegraphics[width=\linewidth]{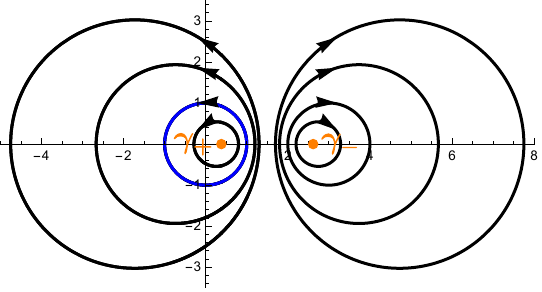}
 \caption{\rev{Elliptic case}}
 \label{fig:mobius-elliptic}
\end{subfigure}\hfill
\begin{subfigure}[b]{0.32\textwidth}
 \centering
 \includegraphics[width=\linewidth]{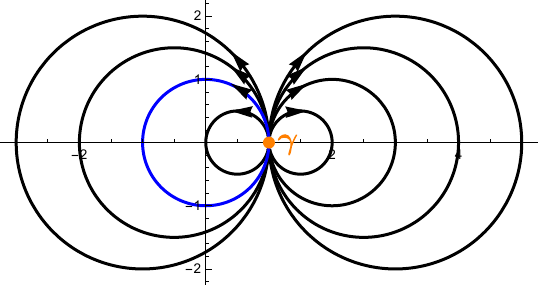}
 \caption{\rev{Parabolic case}}
 \label{fig:mobius-parabolic}
\end{subfigure}
\caption{\rev{Trajectories of the positions $z_{1+2,t}(z)$ of primary operators initially at $z$ under the time evolution generated by $H_{1+2}$, in the complex $z$-plane.
The horizontal and vertical axes are $\operatorname{Re}z$ and $\operatorname{Im}z$, respectively.
The blue circle is $|z|=1$, orange points mark fixed points, and arrows indicate the direction of motion as $t$ increases.
(a) Hyperbolic trajectories run from the unstable fixed point $\gamma_-$ toward the stable fixed point $\gamma_+$.
(b) Elliptic trajectories are closed, with one fixed point inside the unit circle and one outside.
(c) Parabolic trajectories approach the single fixed point $\gamma$, with the distance decreasing as $1/t$ at late times.
The time evolution under the drive is obtained from the evolution shown here, combined with the translation generated by $H_1$ through~\eqref{eflow}.}}
\label{fig:mobius-flows}
\end{figure}

\begin{revblock}
We now describe the late-time behavior of $w_{1+2,t}$ in each class, using the fixed points of the transformation \eqref{emob}. By~\eqref{eq:HI-action}, the evolution generated by $H_{1+2}$ moves a primary operator at $z$ to $z_{1+2,t}(z)$. A fixed point of \eqref{emob} is a point $\gamma$ that satisfies $z_{1+2,t}(\gamma)=\gamma$ for all $t$. Since such a point does not move, \eqref{eq:euclidean-transport-main2} implies that $\zeta_{1+2}$ vanishes there. From the expression of $\zeta_{1+2}$ given above \eqref{eq:generator}, the condition $\zeta_{1+2}(\gamma)=0$ can be rewritten as
\begin{equation}
\label{eq:fixed-quadratic}
 \frac12(\sigma_+-\mathrm{i}\sigma_-)\gamma^2+(\sigma_0+\lambda)\gamma+\frac12(\sigma_++\mathrm{i}\sigma_-)=0.
\end{equation}
Since the discriminant of this quadratic equation is $-c^{(2)}$, the transformation has two fixed points for $c^{(2)}\neq0$ and one for $c^{(2)}=0$. We first consider the hyperbolic and elliptic transformations, and denote their two fixed points by $\gamma_\pm$. From \eqref{eq:fixed-quadratic}, they are
\begin{align}
\label{zongjie}
 \text{hyperbolic:}\quad
 \gamma_\pm&=\frac{-(\sigma_0+\lambda)\pm \mathrm{i}\mathcal C}{\sigma_+-\mathrm{i}\sigma_-},\nonumber\\
 \text{elliptic:}\quad
 \gamma_\pm&=\frac{-(\sigma_0+\lambda)\pm\mathcal C}{\sigma_+-\mathrm{i}\sigma_-}.
\end{align}
In the hyperbolic case, the fixed points lie on the unit circle, $\zyx{|\gamma_{\pm}|=1}$. In the elliptic case, one lies inside the unit circle, while the other lies outside. In terms of $\gamma_\pm$, the transformation \eqref{emob} is written as
\begin{equation}
\label{ztz}
 \frac{z_{1+2,t}-\gamma_-}{z_{1+2,t}-\gamma_+}
 =\Lambda(t)\frac{z-\gamma_-}{z-\gamma_+},\qquad
 \Lambda(t)=\begin{cases}
 e^{2\pi q\mathcal Ct/L} & \text{for the hyperbolic case},\\[3pt]
 e^{-2\pi \mathrm{i}q\mathcal Ct/L} & \text{for the elliptic case}.
 \end{cases}
\end{equation}
On the slice $\tau=0$, which corresponds to the unit circle $|z|=1$, \eqref{eq:real-flows} gives $w_{1+2,t}(\mathrm{i}x)=\mathrm{i}\,x^+_{1+2,t}(x)$ with $\partial_t x^+_{1+2,t}=v_{1+2}(x^+_{1+2,t})$. An operator at $x$ on the spatial circle thus moves to $x^+_{1+2,t}(x)$ with velocity $v_{1+2}$. Since $\zeta_{1+2}(\mathrm{i}x)=v_{1+2}(x)$, each fixed point \zyx{in the hyperbolic case} corresponds to $q$ zeros of $v_{1+2}$ .

In the hyperbolic case, $\Lambda(t)$ grows exponentially \textcolor{black}{in $t$}, so that every point other than $\gamma_-$ approaches $\gamma_+$ exponentially as $t\to+\infty$ (see Figure~\ref{fig:mobius-flows}\subref{fig:mobius-hyperbolic}). Since points near $\gamma_+$ approach it and points near $\gamma_-$ move away from it, we call $\gamma_+$ and $\gamma_-$ the stable and unstable fixed points, respectively, and write $\gamma_{\mathrm s}=\gamma_+$ and $\gamma_{\mathrm u}=\gamma_-$. Since both lie on the unit circle, we write $\gamma_{\mathrm s}=e^{\mathrm{i}\theta_{\mathrm s}}$ and $\gamma_{\mathrm u}=e^{\mathrm{i}\theta_{\mathrm u}}$. By \eqref{zhishu}, a point $x$ on the spatial circle corresponds to $z=e^{2\pi \mathrm{i}qx/L}$, so that $\gamma_{\mathrm s}$ and $\gamma_{\mathrm u}$ correspond to the $2q$ zeros of $v_{1+2}$ as
\begin{equation}
\label{ee106}
 x_k^{(\mathrm s)}=\frac{L}{q}\left(\frac{\theta_{\mathrm s}}{2\pi}+k\right),\qquad
 x_k^{(\mathrm u)}=\frac{L}{q}\left(\frac{\theta_{\mathrm u}}{2\pi}+k\right),\qquad k=0,\ldots,q-1.
\end{equation}
At late times, $x^+_{1+2,t}(x)$ approaches one of the points $x_k^{(\mathrm s)}$ exponentially for every $x$ other than the points $x_k^{(\mathrm u)}$. 

In the elliptic case, $\Lambda(t)$ is periodic in $t$ with period $T_{1+2}:=L/(q\mathcal C)$. Hence, $z_{1+2,t}$ is periodic with the same period, and the position $z_{1+2,t}(z)$ of an operator initially at $z$ moves along a closed trajectory (see Figure~\ref{fig:mobius-flows}\subref{fig:mobius-elliptic}). Since neither fixed point lies on the unit circle, $v_{1+2}$ has no zeros on the spatial circle. Indeed, $c^{(2)}<0$ implies $|\sigma_+\cos(2\pi qx/L)+\sigma_-\sin(2\pi qx/L)|\le(\sigma_+^2+\sigma_-^2)^{1/2}<|\sigma_0+\lambda|$, so that $v_{1+2}(x)$ has the sign of $\sigma_0+\lambda$ for every $x$. Hence, $x^+_{1+2,t}(x)$ increases monotonically in $t$ for $\sigma_0+\lambda>0$ and decreases for $\sigma_0+\lambda<0$. The time needed for $x^+_{1+2,t}(x)$ to move by one period $L/q$ of $v_{1+2}$ is $\int_0^{L/q}dx/|v_{1+2}(x)|=T_{1+2}$. Therefore,
\begin{equation}
\label{eq:elliptic-shift}
 x^+_{1+2,t+T_{1+2}}(x)=x^+_{1+2,t}(x)+\mathrm{sgn}(\sigma_0+\lambda)\frac{L}{q}.
\end{equation}
Applying \eqref{eq:elliptic-shift} repeatedly shifts $x^+_{1+2,t}(x)$ by integer multiples of $\mathrm{sgn}(\sigma_0+\lambda)L/q$. Since $x$ and $x+L$ are the same point on the spatial circle, $x^+_{1+2,t}$ returns to itself for the first time after $q$ periods, whereas $z_{1+2,t}$ does so after one period.
\end{revblock}

\begin{revblock}
We next consider the parabolic transformation, for which $c^{(2)}=0$. In this case, \eqref{eq:fixed-quadratic} gives the single fixed point \zyx{on the unit circle} as
\begin{equation}
\label{fpp}
 \gamma=-\frac{\sigma_0+\lambda}{\sigma_+-\mathrm{i}\sigma_-}.
\end{equation}
 In terms of $\gamma$, the transformation \eqref{emob} is written as
\begin{equation}
\label{eq:ztz-para}
 \frac{1}{z_{1+2,t}-\gamma}=\frac{1}{z-\gamma}-\Lambda(t),\qquad
 \Lambda(t)=(\mathrm{i}\sigma_++\sigma_-)\frac{\pi qt}{L}.
\end{equation}
Since $|\Lambda(t)|$ grows linearly in $t$, every point other than $\gamma$ approaches $\gamma$ algebraically, with $z_{1+2,t}(z)-\gamma\propto1/t$ at late times (see Figure~\ref{fig:mobius-flows}\subref{fig:mobius-parabolic}). Writing $\gamma=e^{\mathrm{i}\theta}$, we find from \eqref{zhishu} that $\gamma$ corresponds to the $q$ zeros of $v_{1+2}$ as
\begin{equation}
\label{para}
 x_k^{\zyx{(\mathrm{para})}}=\frac{L}{q}\left(\frac{\theta}{2\pi}+k\right),\qquad k=0,\ldots,q-1.
\end{equation}
 The velocity $v_{1+2}(x)$ has the sign of $\sigma_0+\lambda$ at every $x$ other than the points in \eqref{para}. \zyx{Hence $x^+_{1+2,t}(x)$ increases or decreases monotonically, depending on the sign of $\sigma_0+\lambda$.}  \zyx{On the other hand, $v_{1+2}$ vanishes quadratically at the points in \eqref{para}}, so that an operator starting at any other point takes an infinite time to reach them. 
\end{revblock}
% User-supplied vector diagrams, copied into Fig/ for a self-contained project.
% Old caption (before 2026-11-01): M\"obius flows generated by $H_1+H_2$ in the complex $z$-plane.
% The blue circle is $|z|=1$, orange points mark fixed points, and arrows indicate increasing real time.
% (a) Hyperbolic trajectories run from the unstable fixed point $\gamma_-$ toward the stable fixed point $\gamma_+$.
% (b) Elliptic trajectories are closed, with one fixed point inside the unit circle and one outside.
% (c) Parabolic trajectories approach the single fixed point $\gamma$ algebraically.
% These are the static flows entering the composition~\eqref{eflow}.
% Old subfigure captions: Hyperbolic flow, Elliptic flow, Parabolic flow.
\FloatBarrier

\subsection{Energy density}
\label{sec:energy}

\rev{We now study the evolution of the stress tensor under the drive~\eqref{eq:H-time-sl2-integral-main}. We take the initial state to be the thermal state  \zyx{generated} by the \zyx{undeformed CFT}  Hamiltonian $H_{\mathrm{CFT}}$~\eqref{eq:HCFT},}
\begin{equation}
\label{rhozero}
\rho(t=0)\equiv\rho_0:=\frac{1}{Z_{\mathbb T^2}}e^{-\beta H_{\mathrm{CFT}}},
\qquad \beta<L,
\end{equation}
\zyx{where  $\beta$ is the inverse temperature and $Z_{\mathbb T^2}:=\operatorname{tr}\!\left(e^{-\beta H_{\mathrm{CFT}}}\right)$ is the partition function on the torus $\mathbb T^2:=\mathbb C/(\mathbb Z+\tau_{\mathrm{mod}}\mathbb Z)$ with modular parameter $\tau_{\mathrm{mod}}=\mathrm{i}\beta/L$.}  We consider the high-temperature regime defined by the condition $\beta\ll L$ in~\eqref{rhozero}.

\rev{We define the energy density at time $t$ as the expectation value of $T_{00}(x)$, defined in \zyx{Section}~\ref{sec:setup}, in the state $U(t)\rho_0U(t)^\dagger$,}
\begin{revblock}
\begin{equation}
\label{Edef}
\mathcal E(t,x):=\operatorname{tr}\!\left[T_{00}(x)\,U(t)\rho_0U(t)^\dagger\right]
=\frac{1}{2\pi}\operatorname{tr}\!\left[U(t)^\dagger T(w_0)U(t)\rho_0\right]
+\frac{1}{2\pi}\operatorname{tr}\!\left[U(t)^\dagger\bar T(\bar w_0)U(t)\rho_0\right],
\end{equation}
\end{revblock}%
\rev{where $w_0=\mathrm{i}x$ and $\bar w_0=-\mathrm{i}x$. In the Heisenberg picture, the stress tensor transforms with the same map $w_{\mathrm{new}}$ as the primary operators in~\eqref{eq:geom}, with an additional term proportional to the Schwarzian derivative $\{w_{\mathrm{new}};w_0\}$,}
\begin{equation}
\label{yhfc}
U(t)^\dagger T(w_0)U(t)
=\left(\frac{\partial w_{\mathrm{new}}}{\partial w_0}\right)^2T(w_{\mathrm{new}})
+\frac{c}{12}\{w_{\mathrm{new}};w_0\},
\end{equation}
\rev{where we define the Schwarzian derivative as}
\begin{equation}
\{f(w);w\}:=\frac{f'''}{f'}-\frac{3}{2}\left(\frac{f''}{f'}\right)^2.
\end{equation}
\rev{The antichiral stress tensor obeys the corresponding barred equation, so that~\eqref{Edef} becomes}
\begin{revblock}
\begin{align}
\label{eq:E-wnew}
\mathcal E(t,x)
&=\frac{1}{2\pi}\left(\frac{\partial w_{\mathrm{new}}}{\partial w_0}\right)^2
\operatorname{tr}\!\left[T(w_{\mathrm{new}})\rho_0\right]
+\frac{c}{24\pi}\{w_{\mathrm{new}};w_0\}
\nonumber\\[4pt]
&\quad+\frac{1}{2\pi}\left(\frac{\partial\bar w_{\mathrm{new}}}{\partial\bar w_0}\right)^2
\operatorname{tr}\!\left[\bar T(\bar w_{\mathrm{new}})\rho_0\right]
+\frac{c}{24\pi}\{\bar w_{\mathrm{new}};\bar w_0\}.
\end{align}
\end{revblock}%
\rev{We obtain the one-point function of the stress tensor in $\rho_0$ by differentiating the logarithm of the torus partition function,}
\begin{equation}
\operatorname{tr}\!\left[T(w)\rho_0\right]
=\left(\frac{2\pi}{L}\right)^2\frac{1}{2\pi \mathrm{i}}
\left.\partial_{\tau_{\mathrm{mod}}}\log Z_{\mathbb T^2}\right|_{\tau_{\mathrm{mod}}=\mathrm{i}\beta/L}.
\end{equation}
\rev{For a holographic CFT, the leading term in the large central charge expansion in the high-temperature regime is~\cite{MaldacenaStrominger1998}}
\begin{equation}
\label{eq:onept-holo}
\operatorname{tr}\!\left[T(w)\rho_0\right]
=\operatorname{tr}\!\left[\bar T(\bar w)\rho_0\right]
=\frac{c\pi^2}{6\beta^2}+O(c^0).
\end{equation}
\rev{We next evaluate the Schwarzian derivatives in~\eqref{eq:E-wnew}. By~\eqref{eflow} and~\eqref{shizi1}, the map $w_{\mathrm{new}}$ is a translation followed by $w_{1+2,t}$, that is, $w_{\mathrm{new}}(t,w_0)=w_{1+2,t}(w_0-\mathrm{i}\lambda t)$.  Using the composition rule}
\begin{equation}
\{w_3;w_1\}
=\left(\frac{dw_2}{dw_1}\right)^2\{w_3;w_2\}+\{w_2;w_1\},
\end{equation}
\rev{together with~\eqref{zhishu}, we obtain}
\begin{equation}
\label{eq:schwarzian-J}
\{w_{\mathrm{new}};w_0\}
=\left[\left(\frac{\partial w_{\mathrm{new}}}{\partial w_0}\right)^2-1\right]
\frac{2\pi^2q^2}{L^2}.
\end{equation}
\rev{The same argument applies to $\bar w_{\mathrm{new}}$. Thus, the behavior of the energy density under the drive is determined by the Jacobians of $w_{\mathrm{new}}$ and $\bar w_{\mathrm{new}}$. We define the Jacobian of $w_{1+2,t}$ on the slice $\tau=0$ as}
\begin{revblock}
\begin{equation}
\label{eq:J12}
J_{1+2}(t,x):=\left.\frac{\partial w_{1+2,t}(w)}{\partial w}\right|_{w=\mathrm{i}x},
\end{equation}
\end{revblock}%
\rev{which equals $\partial_x x^+_{1+2,t}(x)$ by~\eqref{eq:real-flows} and is therefore real and positive\footnote{The positivity comes from the fact that from \eqref{eq:real-flows} we obtain the following flow equation for $J_{1+2}$ 
\begin{align}
    \partial_t J_{1+2}(t,x)=v'_{1+2}\big(x^+_{1+2,t}(x)\big)J_{1+2}(t,x),
\end{align}
which, together with the initial condition $J_{1+2}(0,x)=1$, yields a positive $J_{1+2}$.}. Since $\bar w_{1+2,t}$ is given by the same function as $w_{1+2,t}$ (see Section~\ref{sec:operator-evolution}) and $\bar w_0-\mathrm{i}\lambda t=\mathrm{i}(-x-\lambda t)$, we obtain}
\begin{revblock}
\begin{equation}
\label{JCB1+2}
\frac{\partial w_{\mathrm{new}}}{\partial w_0}=J_{1+2}(t,x-\lambda t),\qquad
\frac{\partial\bar w_{\mathrm{new}}}{\partial\bar w_0}=J_{1+2}(t,-x-\lambda t).
\end{equation}
\end{revblock}%

\rev{ Using~\eqref{ztz} and~\eqref{eq:ztz-para}, we obtain $J_{1+2}$ for the three classes in terms of the fixed points $\gamma_\pm$ in~\eqref{zongjie} and $\gamma$ in~\eqref{fpp}. In the hyperbolic case,}
\begin{equation}
\label{JH}
J_{1+2}(t,x)
=\frac{\Lambda(t)|\gamma_--\gamma_+|^2}
{\left|(e^{2\pi \mathrm{i}qx/L}-\gamma_+)-\Lambda(t)(e^{2\pi \mathrm{i}qx/L}-\gamma_-)\right|^2},
\qquad
\Lambda(t)=e^{2\pi q\mathcal Ct/L}.
\end{equation}
\rev{In the elliptic case,}
\begin{equation}
\label{JE}
J_{1+2}(t,x)
=\frac{|\gamma_--\gamma_+|^2}
{\left|(e^{2\pi \mathrm{i}qx/L}-\gamma_+)-\Lambda(t)(e^{2\pi \mathrm{i}qx/L}-\gamma_-)\right|^2},
\qquad
\Lambda(t)=e^{-2\pi \mathrm{i}q\mathcal Ct/L}.
\end{equation}
\rev{In the parabolic case,}
\begin{equation}
\label{JP}
J_{1+2}(t,x)
=\frac{1}{\left|1-\Lambda(t)(e^{2\pi \mathrm{i}qx/L}-\gamma)\right|^2},
\qquad
\Lambda(t)=(\mathrm{i}\sigma_++\sigma_-)\frac{\pi qt}{L}.
\end{equation}
\rev{Substituting~\eqref{eq:onept-holo}, \eqref{eq:schwarzian-J}, and~\eqref{JCB1+2} into~\eqref{eq:E-wnew}, we obtain the chiral and antichiral energy densities at the leading order in the large central charge expansion,}
\begin{revblock}
\begin{align}
\label{eca}
\mathcal E_{\mathrm{chiral}}(t,x)
&:=\frac{1}{2\pi}\operatorname{tr}\!\left[T(\mathrm{i}x)U(t)\rho_0U(t)^\dagger\right]
\nonumber\\
&=J_{1+2}(t,x-\lambda t)^2
\left(\frac{c\pi}{12\beta^2}+\frac{c\pi q^2}{12L^2}\right)
-\frac{c\pi q^2}{12L^2},
\nonumber\\[4pt]
\mathcal E_{\mathrm{antichiral}}(t,x)
&:=\frac{1}{2\pi}\operatorname{tr}\!\left[\bar T(-\mathrm{i}x)U(t)\rho_0U(t)^\dagger\right]
\nonumber\\
&=J_{1+2}(t,-x-\lambda t)^2
\left(\frac{c\pi}{12\beta^2}+\frac{c\pi q^2}{12L^2}\right)
-\frac{c\pi q^2}{12L^2},
\\[4pt]
\mathcal E(t,x)&=\mathcal E_{\mathrm{chiral}}(t,x)+\mathcal E_{\mathrm{antichiral}}(t,x).
\nonumber
\end{align}
\end{revblock}%
\rev{In the following subsections, we investigate the behavior of the energy density under the drive at this order.}

\subsubsection{\texorpdfstring{ $\lambda=0$ \rev{(inhomogeneous quench)}}{lambda=0 (inhomogeneous quench)}}
\label{sec:energy-static}

\begin{figure}[hptb]
\centering
\begin{subfigure}[b]{0.65\textwidth}
 \centering
 \includegraphics[width=\linewidth]{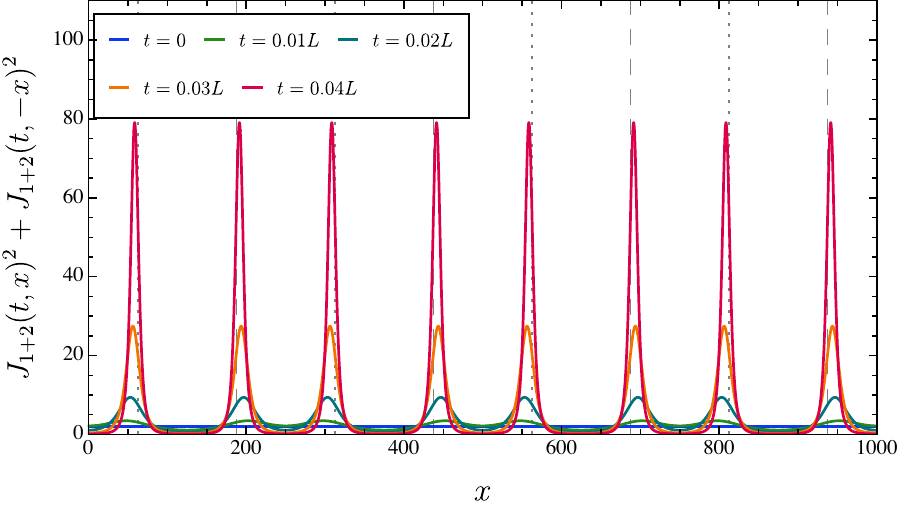}
 % old: \caption{Hyperbolic static quench}
 \caption{\rev{Hyperbolic case}}
 \label{fig:static-energy-hyperbolic}
\end{subfigure}

\vspace{1pt}
\begin{subfigure}[b]{0.65\textwidth}
 \centering
 \includegraphics[width=\linewidth]{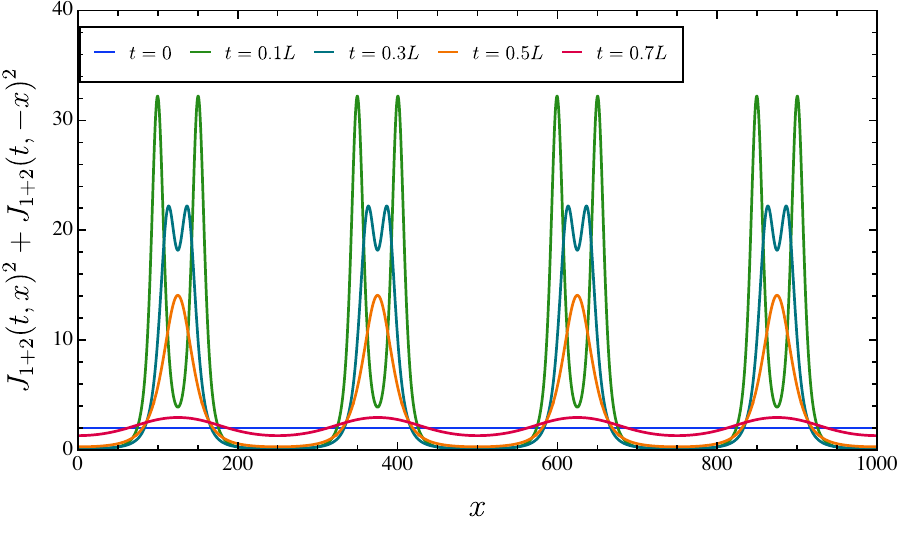}
 % old: \caption{Elliptic static quench}
 \caption{\rev{Elliptic case}}
 \label{fig:static-energy-elliptic}
\end{subfigure}

\vspace{1pt}
\begin{subfigure}[b]{0.65\textwidth}
 \centering
 \includegraphics[width=\linewidth]{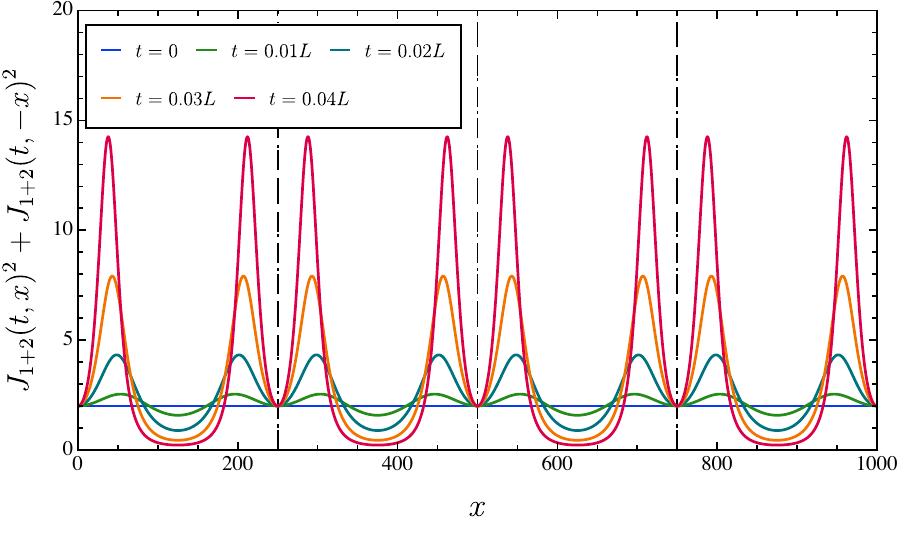}
 % old: \caption{Parabolic static quench}
 \caption{\rev{Parabolic case}}
 \label{fig:static-energy-parabolic}
\end{subfigure}
% old caption: Energy-density profiles after a static quench, with $q=4$ and $L=2\pi$. The dimensionless quantity plotted is $J_{1+2}(t,x)^2+J_{1+2}(t,-x)^2$, which determines $\mathcal E(t,x)$ through~\eqref{eq:energy-static-density}. (The rest is unchanged.)
\caption{Energy-density profiles after \rev{an inhomogeneous quench by $H_2$}, with $q=4$ and \figopt{$L=1000$}.
\rev{The abscissa is the spatial coordinate $x$, and the ordinate is the dimensionless quantity} $J_{1+2}(t,x)^2+J_{1+2}(t,-x)^2$, which determines \rev{the $t$- and $x$-dependence of} $\mathcal E(t,x)$ through~\eqref{eq:energy-static-density}.
The parameters $(\sigma_0,\sigma_+,\sigma_-)$ are $(1,2,1)$ in (a), $(2,1,1)$ in (b), and $(\sqrt2,-\sqrt2,0)$ in (c).
Colors denote the times specified in the legends.
In (a) and (c), long-dashed and dash-dotted vertical lines mark the chiral and antichiral fixed points, respectively.
These are unstable fixed points in (a) and parabolic fixed points in (c); the two sets coincide in (c).}
\label{fig:static-energy}
\end{figure}

When $\lambda=0$, the \rev{drive} reduces to an inhomogeneous \rev{quench by $H_2$}. \rev{Since $H_{1+2}=H_2$ in this case, we can use the results of \zyx{Section}~\ref{sec:operator-evolution} with $\lambda=0$.} \rev{By~\eqref{eca}, the} energy density becomes
\begin{equation}
\label{eq:energy-static-density}
\mathcal E(t,x)
=\left[J_{1+2}(t,x)^2+J_{1+2}(t,-x)^2\right]
\left(\frac{c\pi}{12\beta^2}+\frac{c\pi q^2}{12L^2}\right)
-\frac{c\pi q^2}{6L^2}.
\end{equation}
The Jacobians~\eqref{JH}--\eqref{JP} distinguish three types of \rev{time} evolution, \rev{shown} in Figure~\ref{fig:static-energy}. \rev{They are the hyperbolic, elliptic, and parabolic cases, for which $c^{(2)}>0$, $c^{(2)}<0$, and $c^{(2)}=0$, respectively, where $c^{(2)}=\sigma_+^2+\sigma_-^2-\sigma_0^2$ by~\eqref{quadra} with $\lambda=0$.}

\paragraph{Hyperbolic case: $\sigma_+^2+\sigma_-^2>\sigma_0^2$.}
\label{par:energy-static-hyperbolic}

There are $q$ equally spaced chiral unstable fixed points $x_k^{(\mathrm u)}$, $k=0,\ldots,q-1$, defined in~\eqref{ee106}. Their antichiral counterparts are reflected about $x=0$\rev{, written as}
\begin{revblock}
\begin{equation}
\label{eq:xbar-u}
\bar x_k^{(\mathrm u)}:=L-x_k^{(\mathrm u)},\qquad k=0,\ldots,q-1,
\end{equation}
\end{revblock}%
\rev{where we have used the identification $x\sim x+L$ on the spatial circle. Since $\bar v_{1+2}(x)=v_{1+2}(-x)$ and $v_{1+2}$ is periodic in $x$ with period $L$, we have $\bar v_{1+2}(\bar x_k^{(\mathrm u)})=v_{1+2}(x_k^{(\mathrm u)}-L)=v_{1+2}(x_k^{(\mathrm u)})=0$. By~\eqref{eq:real-flows}, the relation $\bar v_{1+2}(x)=v_{1+2}(-x)$ also gives $x^-_{1+2,t}(x)=-x^+_{1+2,t}(-x)$, so that the Jacobian $\partial_xx^-_{1+2,t}(x)$ of the antichiral map equals $J_{1+2}(t,-x)$. The reflection in~\eqref{eq:xbar-u} comes from the argument $-x$ of $J_{1+2}$ in the antichiral term of~\eqref{eq:energy-static-density}. As shown in \zyx{Section}~\ref{sec:operator-evolution}, $x^+_{1+2,t}(x)$ exponentially approaches one of the points $x_k^{(\mathrm s)}$ at late times for every $x$ other than the points $x_k^{(\mathrm u)}$. For such $x$, we have $e^{2\pi \mathrm{i}qx/L}\ne\gamma_-$. Since the denominator in~\eqref{JH} then grows in time as $\Lambda(t)^2$, $J_{1+2}(t,x)=\partial_xx^+_{1+2,t}(x)$ decays exponentially in time as $1/\Lambda(t)$. In contrast, at $x=x_k^{(\mathrm u)}$, where $e^{2\pi \mathrm{i}qx/L}=\gamma_-$, \eqref{JH} gives $J_{1+2}(t,x)=\Lambda(t)$, which grows exponentially.} \rev{Hence, the late-time behavior of $J_{1+2}(t,x)^2$ and $J_{1+2}(t,-x)^2$ in~\eqref{eq:energy-static-density} shows that the energy in the chiral and antichiral sectors accumulates in neighborhoods of the points $x_k^{(\mathrm u)}$ and $\bar x_k^{(\mathrm u)}$, respectively, as shown in Figure~\ref{fig:static-energy}\subref{fig:static-energy-hyperbolic}. We call each of these accumulations of energy an energy peak.} \textcolor{black}{At each time $t>0$, we define the position of each energy peak in the chiral sector as a local maximum of the chiral term in~\eqref{eq:energy-static-density} with respect to $x$. These local maxima coincide with those of $J_{1+2}(t,x)$ in~\eqref{JH}, and we obtain them as
\begin{equation}
\label{eq:hyp-peak-static}
x^{(\mathrm u)}_{\mathrm{peak},k}(t):=\Bigl[x_k^{(\mathrm u)}-\frac{L}{2\pi q}\arctan\frac{\sin(\theta_{\mathrm s}-\theta_{\mathrm u})}{\Lambda(t)-\cos(\theta_{\mathrm s}-\theta_{\mathrm u})}\Bigr]\bmod L,\qquad k=0,\ldots,q-1,
\end{equation}
\zyxmod{by solving $\partial_xJ_{1+2}(t,x)=0$ and selecting the local maxima}. Similarly, the positions of the energy peaks in the antichiral sector are their reflections $L-x^{(\mathrm u)}_{\mathrm{peak},k}(t)$, as in~\eqref{eq:xbar-u}. Hence, the energy peaks approach the points $x_k^{(\mathrm u)}$ and $\bar x_k^{(\mathrm u)}$ exponentially in time. We define the height of a peak as the value of the corresponding term in~\eqref{eq:energy-static-density} at its position, and the width of a peak as the half width at half maximum of this term. At late times, each peak has a width proportional to $e^{-2\pi q\mathcal Ct/L}$ and a height proportional to $e^{4\pi q\mathcal Ct/L}$.} Away from the unstable fixed points of both sectors, the \rev{value of the} energy density approaches
$-c\pi q^2/(6L^2)$ at late times\rev{, since $J_{1+2}(t,x)$ and $J_{1+2}(t,-x)$ in~\eqref{eq:energy-static-density} decay exponentially in time there}. This is the vacuum Casimir energy density of the CFT on a cylinder of circumference $L/q$.

\paragraph{Elliptic case: $\sigma_+^2+\sigma_-^2<\sigma_0^2$.}
\label{par:energy-static-elliptic}

There are no fixed points on the spatial circle. \rev{Since $\Lambda(t)$ in~\eqref{JE} is periodic with period $T_{1+2}$, so is $J_{1+2}$.} The energy density evolves periodically, with period \rev{$T_{1+2}=L/(q\mathcal C)$. In each period,} it becomes inhomogeneous, develops peaks of finite height, spreads out, and returns to the uniform thermal density. \rev{At $t=T_{1+2}$, we have $\Lambda(t)=1$ and hence $J_{1+2}=1$, so that~\eqref{eq:energy-static-density} gives the uniform thermal value $c\pi/(6\beta^2)$.} Figure~\ref{fig:static-energy}\subref{fig:static-energy-elliptic} shows profiles \rev{of the energy density} at several times. There is no late-time limit in which \rev{the value of the energy density at} generic fixed spatial points \rev{approaches} the Casimir background.

\paragraph{Parabolic case: $\sigma_+^2+\sigma_-^2=\sigma_0^2$.}
\label{par:energy-static-parabolic}

There are $q$ equally spaced chiral fixed points $x_k^{\zyx{(\mathrm{para})}}$ and $q$ equally spaced antichiral fixed points $\bar x_k^{\zyx{(\mathrm{para})}}$, with $k=0,\ldots,q-1$. \rev{Here, $x_k^{\zyx{(\mathrm{para})}}$ is given in~\eqref{para}, and, for the same reason as in the hyperbolic case, the antichiral fixed points are their reflections about $x=0$, written as}
\begin{revblock}
\begin{equation}
\label{eq:xbar-para}
\bar x_k^{\zyx{(\mathrm{para})}}:=L-x_k^{\zyx{(\mathrm{para})}},\qquad k=0,\ldots,q-1.
\end{equation}
\end{revblock}%
\rev{As shown in \zyx{Section}~\ref{sec:operator-evolution}, $x^+_{1+2,t}(x)$ approaches one of the points $x_k^{\zyx{(\mathrm{para})}}$ at late times, with the distance decreasing as $1/t$, for every $x$ other than these points. For such $x$, we have $e^{2\pi \mathrm{i}qx/L}\ne\gamma$. Since the denominator in~\eqref{JP} then grows in time as $t^2$, $J_{1+2}(t,x)$ decays in time as $t^{-2}$.}
\rev{The profiles of the energy density in \zyx{Figure}~\ref{fig:static-energy}\subref{fig:static-energy-parabolic} show that the energy in the chiral and antichiral sectors accumulates in neighborhoods of the points $x_k^{\zyx{(\mathrm{para})}}$ and $\bar x_k^{\zyx{(\mathrm{para})}}$, respectively. \textcolor{black}{As in the hyperbolic case, the positions of the energy peaks in the chiral sector are the local maxima of the chiral term in~\eqref{eq:energy-static-density}, which coincide with those of $J_{1+2}(t,x)$ in~\eqref{JP}. At each time $t>0$, we obtain them as
\begin{equation}
\label{eq:para-peak-static}
x^{(\mathrm{para})}_{\mathrm{peak},k}(t):=\Bigl[x_k^{(\mathrm{para})}+\frac{L}{2\pi q}\arctan\frac{L}{\pi qt\sigma_0}\Bigr]\bmod L,\qquad k=0,\ldots,q-1,
\end{equation}
\zyxmod{by solving $\partial_xJ_{1+2}(t,x)=0$ and selecting the local maxima}, and the positions of the energy peaks in the antichiral sector are their reflections $L-x^{(\mathrm{para})}_{\mathrm{peak},k}(t)$, as in~\eqref{eq:xbar-para}. Since the second term in~\eqref{eq:para-peak-static} is of order $t^{-1}$ at late times, the energy peaks approach the points $x_k^{(\mathrm{para})}$ and $\bar x_k^{(\mathrm{para})}$ with a displacement of order $t^{-1}$. At late times, their widths shrink in time as $t^{-2}$, while their heights grow in time as $t^4$.} Away from the fixed points of both sectors, the value of the energy density approaches $-c\pi q^2/(6L^2)$ at late times, since $J_{1+2}(t,x)$ and $J_{1+2}(t,-x)$ in~\eqref{eq:energy-static-density} decay in time as $t^{-2}$ there.}

\subsubsection{\texorpdfstring{$\lambda\ne0$ \rev{(smooth drive)}}{lambda != 0 (time-dependent Hamiltonian)}}
\label{sec:energy-smooth}

For $\lambda\ne0$, the \rev{driving Hamiltonian in~\eqref{eq:H-time-sl2-integral-main} is time-dependent}. \rev{By~\eqref{eca}, we obtain the} energy density \rev{as}
\begin{equation}
\label{eq:energy-smooth-density}
\mathcal E(t,x)
=\left[J_{1+2}(t,x-\lambda t)^2+J_{1+2}(t,-x-\lambda t)^2\right]
\left(\frac{c\pi}{12\beta^2}+\frac{c\pi q^2}{12L^2}\right)
-\frac{c\pi q^2}{6L^2}.
\end{equation}
\rev{At each time $t$, the chiral term in~\eqref{eq:energy-smooth-density} is \textcolor{black}{that} in~\eqref{eq:energy-static-density} translated in $x$ by $\lambda t$, and the antichiral term in~\eqref{eq:energy-smooth-density} is \textcolor{black}{that} in~\eqref{eq:energy-static-density} translated in $x$ by $-\lambda t$, with $\sigma_0+\lambda$ in place of $\sigma_0$ in~\eqref{eq:energy-static-density}. Hence, we obtain the behavior of the energy density by applying these translations to the results of \zyx{Section}
~\ref{sec:energy-static}.}

\rev{For $\lambda\ne0$, we call the drive a smooth hyperbolic, elliptic, or parabolic Floquet drive according to the type of the time evolution generated by $H_{1+2}$ in~\eqref{eq:U-factorization-main}, that is, according to the sign of $c^{(2)}$ in~\eqref{quadra}. The type of the drive is thus determined by $\sigma_0+\lambda$, whereas that of the quench by $H_2$ alone is determined by $\sigma_0$, as in \zyx{Section}~\ref{sec:energy-static}. These two types can differ, although $H(t)$ in~\eqref{ourHt} is unitarily equivalent to $H_2$ at each instant. For example, when $\sigma_0^2>\sigma_+^2+\sigma_-^2>(\sigma_0+\lambda)^2$, the quench by $H_2$ alone is elliptic, whereas the drive is hyperbolic. In this case, the energy accumulates under the drive, although it does not under the quench by $H_2$ alone. Conversely, when $\sigma_0^2<\sigma_+^2+\sigma_-^2<(\sigma_0+\lambda)^2$, the quench by $H_2$ alone is hyperbolic, whereas the drive is elliptic. In this case, the energy accumulates under the quench by $H_2$ alone but not under the drive. The drive is parabolic when $(\sigma_0+\lambda)^2=\sigma_+^2+\sigma_-^2$. Thus, for a given $H_2$ with $(\sigma_+,\sigma_-)\ne(0,0)$, all three types are realized by choosing $\lambda$. We consider the three types in turn below.}

\paragraph{Hyperbolic case: $\sigma_+^2+\sigma_-^2>(\sigma_0+\lambda)^2$.}
\label{par:energy-smooth-hyperbolic}

\begin{figure}[htbp]
\centering
\includegraphics[width=0.8\textwidth]{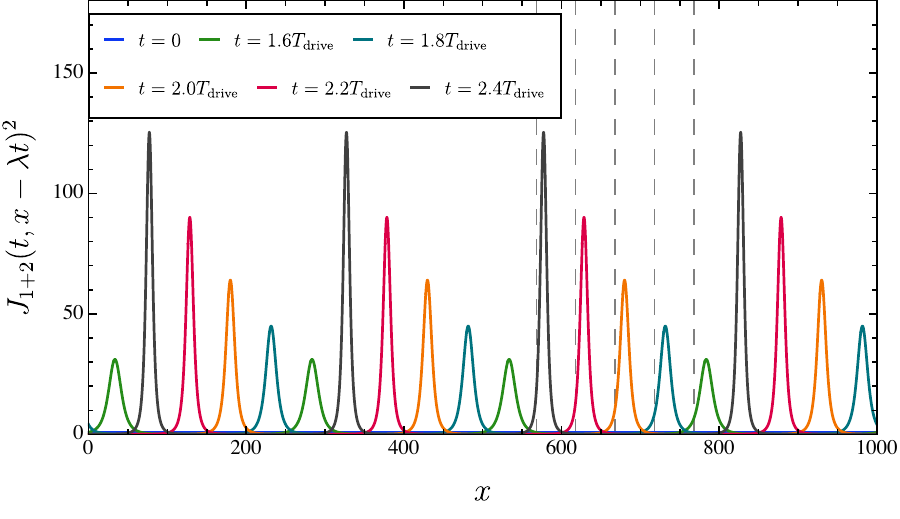}
\caption{Chiral energy-density evolution under a smooth hyperbolic Floquet drive, with $q=4$, \figopt{$L=1000$}, and $(\lambda,\sigma_0,\sigma_+,\sigma_-)=(-2\pi,1+2\pi,1,3/5)$. \figopt{$T_{\text{drive}}=125/\pi$.}
\rev{For these parameters, the quench by $H_2$ alone is elliptic, whereas the drive is hyperbolic.}
\rev{The abscissa is the spatial coordinate $x$, and the ordinate is} the dimensionless factor $J_{1+2}(t,x-\lambda t)^2$\rev{, which determines the $t$- and $x$-dependence of the chiral term in~\eqref{eq:energy-smooth-density}.}
\rev{For simplicity, we omit the antichiral term.}
The curves show \figopt{$t=0,\,1.6T_{\text{drive}},\,1.8T_{\text{drive}},\,2.0 T_{\text{drive}},\,2.2T_{\text{drive}},\, 2.4T_{\text{drive}}$}.
\rev{At each of the five nonzero times, a vertical dashed line marks the position of the moving point $x_0^{(\mathrm{CEP,hype})}(t)$ in~\eqref{eq:chiral-hyperbolic-peak-trajectory}, near which the chiral energy accumulates at late times. \figopt{The exact locations of the chiral energy peaks are given by \eqref{eq:hyp-cep}.}
Since $\lambda<0$, this point moves in the negative $x$ direction, so that the lines from right to left correspond to the nonzero times in increasing order.
At each of these times, the maximum of the corresponding peak lies to the right of the dashed line, not on it, \textcolor{black}{since the position of the peak is $x^{(\mathrm{CEP,hype})}_{\mathrm{peak},0}(t)$ in~\eqref{eq:hyp-cep}, which differs from the moving point $x_0^{(\mathrm{CEP,hype})}(t)$ at finite $t$.}}
The peaks become narrower and higher as they move around the circle.}
\label{fig:floquet-hyperbolic-chiral-energy}
\end{figure}

\rev{As shown in \zyx{Section}~\ref{sec:energy-static}, for $\lambda=0$, the energy in the chiral and antichiral sectors accumulates at late times in neighborhoods of the points $x_k^{(\mathrm u)}$ in~\eqref{ee106} and $\bar x_k^{(\mathrm u)}$ in~\eqref{eq:xbar-u} \zyx{respectively}, which are independent of time. For $\lambda\ne0$, the chiral and antichiral terms in~\eqref{eq:energy-smooth-density} are translated by $\lambda t$ and $-\lambda t$, so that, at late times, the positions near which the energy accumulates move with velocities $\lambda$ and $-\lambda$, respectively. That is, at late times, the energy in the chiral sector accumulates in neighborhoods of the moving points}
\begin{revblock}
\begin{equation}
\label{eq:chiral-hyperbolic-peak-trajectory}
x_k^{(\mathrm{CEP,hype})}(t):=\bigl(x_k^{(\mathrm u)}+\lambda t\bigr)\bmod L,
\qquad k=0,\ldots,q-1,
\end{equation}
\end{revblock}%
\rev{and the energy in the antichiral sector accumulates in neighborhoods of the moving points}
\begin{revblock}
\begin{equation}
\label{eq:antichiral-hyperbolic-peak-trajectory}
x_k^{(\mathrm{AEP,hype})}(t):=\bigl(L-x_k^{(\mathrm u)}-\lambda t\bigr)\bmod L,
\qquad k=0,\ldots,q-1.
\end{equation}
\end{revblock}%
\rev{We call these accumulations of energy the chiral energy peaks (CEPs) and the antichiral energy peaks (AEPs), respectively, and write \textcolor{black}{the velocities of the moving points in~\eqref{eq:chiral-hyperbolic-peak-trajectory} and~\eqref{eq:antichiral-hyperbolic-peak-trajectory}} as $v_{\mathrm{CEP}}=\lambda$ and $v_{\mathrm{AEP}}=-\lambda$. \textcolor{black}{At each time $t>0$, the positions of the CEPs and AEPs are
\begin{align}
x^{(\mathrm{CEP,hype})}_{\mathrm{peak},k}(t)
&:=\bigl(x^{(\mathrm u)}_{\mathrm{peak},k}(t)+\lambda t\bigr)\bmod L,
\label{eq:hyp-cep}\\[5pt]
x^{(\mathrm{AEP,hype})}_{\mathrm{peak},k}(t)
&:=\bigl(L-x^{(\mathrm u)}_{\mathrm{peak},k}(t)-\lambda t\bigr)\bmod L,
\label{eq:hyp-aep}
\end{align}
respectively, where $x^{(\mathrm u)}_{\mathrm{peak},k}(t)$ is given in~\eqref{eq:hyp-peak-static} with $\sigma_0+\lambda$ in place of $\sigma_0$. These positions approach the moving points in~\eqref{eq:chiral-hyperbolic-peak-trajectory} and~\eqref{eq:antichiral-hyperbolic-peak-trajectory} exponentially in time.} At each time $t$, the translations change only the positions of the peaks, not the profile of  them. Hence, the widths and heights of the peaks are the same as for $\lambda=0$, with $\sigma_0+\lambda$ in place of $\sigma_0$, and retain the exponential scalings \textcolor{black}{shown} in \zyx{Section}~\ref{sec:energy-static}.  The value of the energy density at points away from the moving peaks is close to $-c\pi q^2/(6L^2)$.  Figure~\ref{fig:floquet-hyperbolic-chiral-energy} shows only the chiral term in~\eqref{eq:energy-smooth-density}, since the AEPs, which move in the opposite direction, would cross the CEPs in the total energy density.}

\paragraph{Elliptic case: $\sigma_+^2+\sigma_-^2<(\sigma_0+\lambda)^2$.}
\label{par:energy-smooth-elliptic}

\begin{figure}[htbp]
\centering
\includegraphics[width=0.8\textwidth]{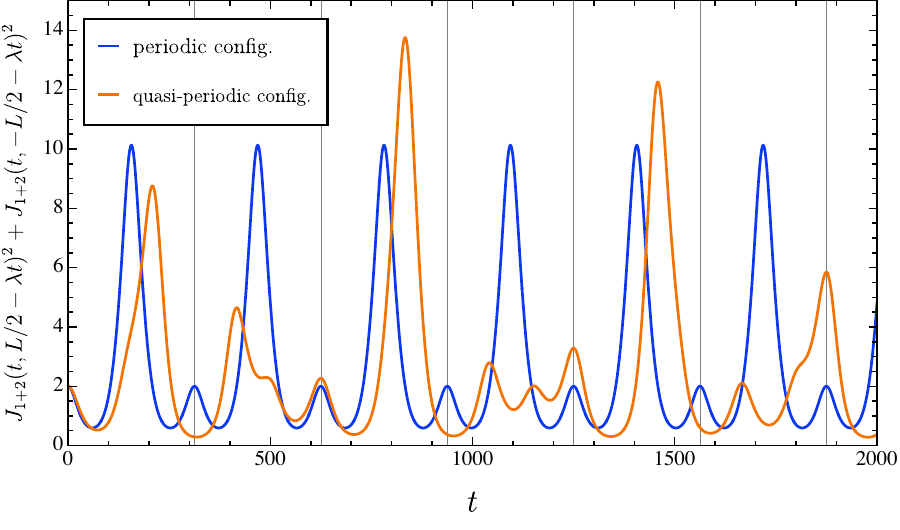}
\caption{Time dependence of the \rev{energy density} at $x=L/2$ for \rev{smooth elliptic} Floquet drives with $q=4$ and \figopt{$L=1000$}.
\rev{The abscissa is the time $t$, and the ordinate is the dimensionless factor $J_{1+2}(t,L/2-\lambda t)^2+J_{1+2}(t,-L/2-\lambda t)^2$, which determines the time dependence of $\mathcal E(t,L/2)$ through~\eqref{eq:energy-smooth-density}.}
The parameters $(\lambda,\sigma_0,\sigma_+,\sigma_-)$ are $(8/5,1,-1,0)$ for the blue periodic curve and $(6/5,1,-1,0)$ for the orange quasiperiodic curve.
\rev{For both parameter sets, the quench by $H_2$ alone is parabolic, whereas the drives are elliptic.}
Gray vertical \rev{lines} mark $t=nT_{\mathrm{com}}$, where $\rev{T_{\mathrm{com}}=2T_{\mathrm{drive}}=3T_{1+2}=625/2}$ is the period of the blue curve and $n$ is a \rev{positive} integer.
\rev{For the orange curve, $T_{\mathrm{drive}}$ and $T_{1+2}$ are incommensurate, and the curve does not repeat exactly.}}
\label{fig:floquet-elliptic-energy}
\end{figure}

\rev{As shown in \zyx{Section}~\ref{sec:energy-static}, for $\lambda=0$, the energy density periodically evolves in time with period $T_{1+2}$. For $\lambda\ne0$, the chiral and antichiral terms in~\eqref{eq:energy-smooth-density} are also translated by $\lambda t$ and $-\lambda t$. Replacing $x$ in~\eqref{JE} by $\pm x-\lambda t$, we find that $J_{1+2}(t,\pm x-\lambda t)$ depends on $t$ only through $\Lambda(t)=e^{-2\pi \mathrm{i}q\mathcal Ct/L}$ and $e^{2\pi \mathrm{i}q(\pm x-\lambda t)/L}=e^{\pm2\pi \mathrm{i}qx/L}e^{-2\pi \mathrm{i}q\lambda t/L}$. Hence, at a fixed position $x$, the energy density depends on $t$ only through $\Lambda(t)$ and $e^{-2\pi \mathrm{i}q\lambda t/L}$. The former comes from the evolution by $H_{1+2}$, and the latter comes from the translations by $H_1$.}
\rev{The smallest positive periods of these two factors are $T_{1+2}=L/(q\mathcal C)$ and the drive period $T_{\mathrm{drive}}=L/(q|\lambda|)$ in~\eqref{eq:Tdrive}, respectively.}
\rev{Since $T_{\mathrm{drive}}/T_{1+2}=\mathcal C/|\lambda|$, these periods are incommensurate when $\mathcal C/|\lambda|$ is irrational, which is the case for generic parameters. In this case, the energy density is quasiperiodic in $t$ and, in general, does not repeat exactly. When $\mathcal C/|\lambda|$ is rational, the periods are commensurate, and the energy density is periodic in $t$, with the least common multiple of $T_{\mathrm{drive}}$ and $T_{1+2}$ as a period.}
\rev{We show in \zyx{Figure}~\ref{fig:floquet-elliptic-energy} the time dependence of the energy density at $x=L/2$ for a rational and an irrational value of $\mathcal C/|\lambda|$. For the blue curve, we choose the parameters such that $\mathcal C/|\lambda|=3/2$, so that the least common multiple of $T_{\mathrm{drive}}$ and $T_{1+2}$ is $\zyx{T_{\text{com}}=2T_{\mathrm{drive}}=3T_{1+2}}$.}
For the orange curve, \rev{we choose the parameters such that} $\mathcal C/|\lambda|=2\sqrt6/3$\rev{, which} is irrational, so \rev{that} there is no common period.

\paragraph{Parabolic case: $\sigma_+^2+\sigma_-^2=(\sigma_0+\lambda)^2$.}
\label{par:energy-smooth-parabolic}

\begin{figure}[htbp]
\centering
\includegraphics[width=0.8\textwidth]{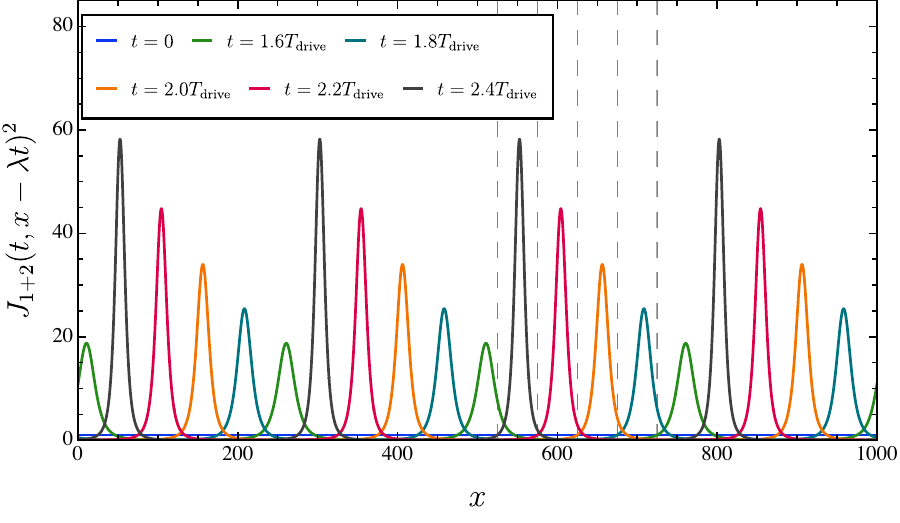}
% old caption: Chiral energy-density evolution under a smooth parabolic Floquet drive, with $q=4$, $L=2\pi$, and $(\lambda,\sigma_0,\sigma_+,\sigma_-)=(-1,2,-1,0)$. The ordinate is $J_{1+2}(t,x-\lambda t)^2$, the dimensionless factor entering the chiral energy density in~\eqref{eca}. The curves show $t=0,0.3,0.4,0.5,0.6$; the legend gives rounded values of $t/L$. Vertical dashed lines mark the trajectory $x_0^{(\mathrm{CEP,para})}(t)=(x_0^{\text{para}}+\lambda t)\bmod L$ of the translated chiral parabolic fixed point at the four nonzero times shown. The energy maxima remain offset from these reference positions at finite times and approach them with an $O(t^{-1})$ displacement at late times.
\caption{Chiral energy-density evolution under a smooth parabolic Floquet drive, with $q=4$, \figopt{$L=1000$}, and \figopt{$(\lambda,\sigma_0,\sigma_+,\sigma_-)=(-2\pi,1+2\pi,1,0)$. $T_{\text{drive}}=125/\pi$. Turning off $\zyxmod{\sigma_-}$ in Figure \ref{fig:floquet-hyperbolic-chiral-energy} yields this figure.}
\rev{For these parameters, the quench by $H_2$ alone is elliptic, whereas the drive is parabolic.}
\rev{The abscissa is the spatial coordinate $x$, and the ordinate is the dimensionless factor $J_{1+2}(t,x-\lambda t)^2$, which determines the $t$- and $x$-dependence of the chiral term in~\eqref{eq:energy-smooth-density}.}
\rev{For simplicity, we omit the antichiral term.}
The curves show \figopt{$t=0,1.6T_{\text{drive}},\,1.8T_{\text{drive}},\,2.0 T_{\text{drive}},\,2.2T_{\text{drive}},\, 2.4T_{\text{drive}}$}.
\rev{At each of the \zyxmod{five} nonzero times, a vertical dashed line marks the position of the moving point $x_0^{(\mathrm{CEP,para})}(t)$ in~\eqref{eq:parabolic-asymptotic-peak-trajectories}, near which the chiral energy accumulates at late times. \figopt{The exact locations of the chiral energy peaks are given by \eqref{cep1}.}
Since $\lambda<0$, this point moves in the negative $x$ direction, so that the lines from right to left correspond to the nonzero times in increasing order.
At each of these times, the peak lies to the right of the dashed line, on which the ordinate equals $1$, since~\eqref{JP} gives $J_{1+2}(t,x_0^{\mathrm{para}})=1$.
The peaks become narrower and higher as they move around the circle.}}
\label{fig:floquet-parabolic-chiral-energy}
\end{figure}

\rev{As shown in \zyx{Section}~\ref{sec:energy-static}, for $\lambda=0$, the energy in the chiral and antichiral sectors accumulates at late times in neighborhoods of the points $x_k^{\zyx{(\mathrm{para})}}$ in~\eqref{para} and $\bar x_k^{\zyx{(\mathrm{para})}}$ in~\eqref{eq:xbar-para} \zyx{respectively}. For $\lambda\ne0$, the chiral and antichiral terms in~\eqref{eq:energy-smooth-density} are translated by $\lambda t$ and $-\lambda t$, as in the hyperbolic case, so that, at late times, the positions near which the energy accumulates move with velocities $\lambda$ and $-\lambda$, respectively. That is, at late times, the energy in the chiral and antichiral sectors accumulates in neighborhoods of the moving points}
\begin{revblock}
\begin{align}
\label{eq:parabolic-asymptotic-peak-trajectories}
x_k^{(\mathrm{CEP,para})}(t)
&:=\bigl(x_k^{\zyx{(\mathrm{para})}}+\lambda t\bigr)\bmod L,
\nonumber\\[5pt]
x_k^{(\mathrm{AEP,para})}(t)
&:=\bigl(L-x_k^{\zyx{(\mathrm{para})}}-\lambda t\bigr)\bmod L,
\qquad k=0,\ldots,q-1,
\end{align}
\end{revblock}%
\rev{respectively, and we call these accumulations of energy the CEPs and AEPs, as in the hyperbolic case. \textcolor{black}{At each time $t>0$, the positions of the CEPs and AEPs are
\begin{align}
x^{(\mathrm{CEP,para})}_{\mathrm{peak},k}(t)
&:=\bigl(x^{(\mathrm{para})}_{\mathrm{peak},k}(t)+\lambda t\bigr)\bmod L,
\label{cep1}\\[5pt]
x^{(\mathrm{AEP,para})}_{\mathrm{peak},k}(t)
&:=\bigl(L-x^{(\mathrm{para})}_{\mathrm{peak},k}(t)-\lambda t\bigr)\bmod L,
\label{AEP1}
\end{align}
respectively, where $x^{(\mathrm{para})}_{\mathrm{peak},k}(t)$ is given in~\eqref{eq:para-peak-static} with $\sigma_0+\lambda$ in place of $\sigma_0$.} The widths and heights of the peaks are the same as for $\lambda=0$, with $\sigma_0+\lambda$ in place of $\sigma_0$, and retain the algebraic scalings \textcolor{black}{shown} in \zyx{Section}~\ref{sec:energy-static}. In particular, at late times, the peaks approach the moving points in~\eqref{eq:parabolic-asymptotic-peak-trajectories} with a displacement of order $t^{-1}$.   The energy density away from the moving peaks is close to $-c\pi q^2/(6L^2)$.  We show in \zyx{Figure}~\ref{fig:floquet-parabolic-chiral-energy} only the chiral term in~\eqref{eq:energy-smooth-density}.  At the displayed times, the peaks are separated from the moving points by more than their widths. This is consistent with the scalings \textcolor{black}{shown in Section~\ref{sec:energy-static}}, in which the displacement, of order $t^{-1}$, decreases more slowly than the widths, of order $t^{-2}$.}

\subsection{Entanglement entropy in high-temperature limit and quasiparticle pictures}
\label{sec:earlytimeEE}

We next \rev{investigate the time dependence of} the entanglement entropy of a single interval under the drive~\eqref{eq:H-time-sl2-integral-main}, starting again from the thermal state~\eqref{rhozero} \rev{ in the high-temperature regime $\beta\ll L$}. We first derive the general expression for the entanglement entropy and then discuss its early-time behavior and quasiparticle description. The late-time behavior will be investigated in Section~\ref{sec:entanglement}.

\rev{We define the entanglement entropy of a spatial interval $A$ at time $t$ as the von Neumann entropy for the reduced density matrix $\rho_A(t)$,}
\begin{revblock}
\begin{equation}
\label{eq:EE-def}
S_A:=-\operatorname{tr}_A\bigl[\rho_A(t)\log\rho_A(t)\bigr],\qquad
\rho_A(t):=\operatorname{tr}_{A^{\mathrm c}}\bigl[U(t)\rho_0U(t)^\dagger\bigr],
\end{equation}
\end{revblock}%
\rev{where $A^{\mathrm c}$ is the complement of $A$, and $\operatorname{tr}_A$ and $\operatorname{tr}_{A^{\mathrm c}}$ are the traces over the Hilbert spaces associated with $A$ and $A^{\mathrm c}$, respectively.}
% deleted footnote: \footnote{For example, given $x_1=0.8L$, $x_2=0.2L$, we have $\ell_A=x_2+L-x_1=0.4L$.}

\rev{For two points $x_1$ and $x_2$ on the circle, with $0\le x_1,x_2<L$ and $x_1\ne x_2$, we take $A=[x_1,x_2]$ for $x_1<x_2$, and $A=[x_1,L)\cup[0,x_2]$ for $x_2<x_1$, in which case $A$ contains the point $x=0$. Hence, the length of $A$ is}
\begin{revblock}
\begin{equation}
\label{eq:ellA}
\ell_A:=
\begin{cases}
x_2-x_1, & x_1<x_2,\\
x_2+L-x_1, & x_2<x_1,
\end{cases}
\end{equation}
\end{revblock}%
\rev{which satisfies $0<\ell_A<L$. By employing the twist-operator formalism~\cite{calabrese2009entanglement}, we compute $S_A$ as $S_A=\lim_{p\to1}\frac{1}{1-p}\log\operatorname{tr}_A\rho_A(t)^p$, where $\operatorname{tr}_A\rho_A(t)^p$ is given by the two-point function, in the state $U(t)\rho_0U(t)^\dagger$, of the twist operators $\Phi_p$ and $\bar\Phi_p$. They are primary operators with conformal weights $h_p=\bar h_p=\frac{c}{24}\bigl(p-\frac{1}{p}\bigr)$, inserted at $w_1=\mathrm{i}x_1$, $\bar w_1=-\mathrm{i}x_1$ and $w_2=\mathrm{i}x_2$, $\bar w_2=-\mathrm{i}x_2$. By~\eqref{eq:geom}, this two-point function equals the two-point function in $\rho_0$ of the twist operators inserted at}
\begin{revblock}
\begin{align}
w_{\mathrm{new},1}&\equiv w_{\mathrm{new}}(t,w_1),
&\bar w_{\mathrm{new},1}&\equiv\bar w_{\mathrm{new}}(t,\bar w_1),
\nonumber\\
w_{\mathrm{new},2}&\equiv w_{\mathrm{new}}(t,w_2),
&\bar w_{\mathrm{new},2}&\equiv\bar w_{\mathrm{new}}(t,\bar w_2),
\end{align}
\end{revblock}%
\rev{multiplied by the Jacobian factors in~\eqref{eq:geom}, where $w_{\mathrm{new}}$ and $\bar w_{\mathrm{new}}$ are given in~\eqref{eflow}. Hence, we obtain}
\begin{revblock}
\begin{align}
S_A=&\lim_{p\to 1}\frac{1}{1-p}\log\operatorname{tr}\Big[\Phi_p(w_{\mathrm{new},1},\bar w_{\mathrm{new},1})\,\bar\Phi_p(w_{\mathrm{new},2},\bar w_{\mathrm{new},2})\,\rho_0\Big]\nonumber\\
&-\frac{c}{12}\log\left(\frac{\partial w_{\mathrm{new},1}}{\partial w_1}\frac{\partial\bar w_{\mathrm{new},1}}{\partial\bar w_1}\frac{\partial w_{\mathrm{new},2}}{\partial w_2}\frac{\partial\bar w_{\mathrm{new},2}}{\partial\bar w_2}\right).\label{SA}
\end{align}
\end{revblock}%

The  second line of \eqref{SA}, which we call $S_A^{\mathrm{Jac}}$ hereafter, is \rev{the contribution of the Jacobians.}
\rev{By~\eqref{JCB1+2} with $x=x_1$ and $x=x_2$, we obtain} \textcolor{black}{it as}
\begin{revblock}
\begin{equation}
\label{JcsJ}
S_A^{\mathrm{Jac}}(t)
=-\frac{c}{12}\log\left[\prod_{i=1}^{2}
J_{1+2}(t,x_i-\lambda t)\,J_{1+2}(t,-x_i-\lambda t)\right].
\end{equation}
\end{revblock}%

The first line of~\eqref{SA}, which we call $S_A^{\mathrm{cor}}$ hereafter, involves a \rev{two-point correlation function of the twist operators on the torus} and is therefore theory\textcolor{black}{-}dependent. We focus on holographic CFTs, for which \rev{$S_A^{\mathrm{cor}}$ at the leading order in the large central charge expansion} is given by the Ryu--Takayanagi prescription\rev{~\cite{Ryu:2006bv}} in the BTZ geometry\rev{~\cite{Banados:1992wn}. We define $\hat x_2:=x_2$ for $x_1<x_2$ and $\hat x_2:=x_2+L$ for $x_2<x_1$, so that $\hat x_2-x_1=\ell_A$ by~\eqref{eq:ellA}. Using $\hat w_{\mathrm{new},2}\equiv w_{\mathrm{new}}(t,\mathrm{i}\hat x_2)$ and $\hat{\bar w}_{\mathrm{new},2}\equiv\bar w_{\mathrm{new}}(t,-\mathrm{i}\hat x_2)$, we can write $S_A^{\mathrm{cor}}$ as}
\begin{revblock}
\begin{align}
\label{eq:SAcor}
S_A^{\mathrm{cor}}(t)
&=\frac{c}{3}\log\frac{\beta}{\pi}
+\min\left\{\vphantom{\frac{c\pi L}{3\beta}}
\frac{c}{6}\log\left[\sin\frac{\pi(\hat w_{\mathrm{new},2}-w_{\mathrm{new},1})}{\beta}\,
\sin\frac{\pi(\hat{\bar w}_{\mathrm{new},2}-\bar w_{\mathrm{new},1})}{\beta}\right],\right.
\nonumber\\
&\hspace{20mm}\left.
\frac{c}{6}\log\left[\sin\frac{\pi(\hat w_{\mathrm{new},2}-w_{\mathrm{new},1}-\mathrm{i}L)}{\beta}\,
\sin\frac{\pi(\hat{\bar w}_{\mathrm{new},2}-\bar w_{\mathrm{new},1}+\mathrm{i}L)}{\beta}\right]
+\frac{c\pi L}{3\beta}\right\}.
\end{align}
\end{revblock}%
\rev{The first and second entries in the braces in~\eqref{eq:SAcor} come from the length of the geodesic homologous to $A$ and from the length of the geodesic homologous to $A^{\mathrm c}$ together with the area of the black hole horizon, respectively. The horizon area gives the term $c\pi L/(3\beta)$, which is the thermal entropy. We define the light-cone coordinates} \textcolor{black}{by}
\begin{revblock}
\begin{equation}
\label{eq:xnew-explicit}
x^+_{\mathrm{new}}(t,x):=x^+_{1+2,t}(x-\lambda t),\qquad
x^-_{\mathrm{new}}(t,x):=x^-_{1+2,t}(x+\lambda t),
\end{equation}
\end{revblock}%
\rev{which are real since $x^\pm_{1+2,t}$ are real functions defined in \zyx{Section}~\ref{sec:protocol}. By~\eqref{eflow}, \eqref{shizi1}, and the definition of $x^\pm_{1+2,t}$, we have $w_{\mathrm{new}}(t,\mathrm{i}x)=\mathrm{i}\,x^+_{\mathrm{new}}(t,x)$ and $\bar w_{\mathrm{new}}(t,-\mathrm{i}x)=-\mathrm{i}\,x^-_{\mathrm{new}}(t,x)$.}
Since \rev{$v_{1+2}$ and $\bar v_{1+2}$ are periodic in $x$ with period $L$, $x^\pm_{1+2,t}(x+L)-L$ satisfies~\eqref{eq:real-flows} with the same initial condition as $x^\pm_{1+2,t}(x)$. Hence, $x^\pm_{1+2,t}(x+L)=x^\pm_{1+2,t}(x)+L$, and~\eqref{eq:xnew-explicit} gives}
\begin{equation}
\label{eqforxpm2}
x^\pm_{\mathrm{new}}(t,x+L)=x^\pm_{\mathrm{new}}(t,x)+L.
\end{equation}
\rev{Moreover, by~\eqref{JCB1+2}, $\partial_xx^+_{\mathrm{new}}(t,x)=J_{1+2}(t,x-\lambda t)$ and $\partial_xx^-_{\mathrm{new}}(t,x)=J_{1+2}(t,-x-\lambda t)$, which are positive as shown in \zyx{Section}~\ref{sec:energy}. Hence, $x^\pm_{\mathrm{new}}(t,x)$ are increasing functions of $x$. We define new variables as}
\begin{revblock}
\begin{equation}
\label{eq:dpm}
d_\pm(t):=x^\pm_{\mathrm{new}}(t,\hat x_2)-x^\pm_{\mathrm{new}}(t,x_1).
\end{equation}
\end{revblock}%
\rev{Since $0<\hat x_2-x_1=\ell_A<L$ and $x^\pm_{\mathrm{new}}$ are increasing in $x$, \eqref{eqforxpm2} gives $0<d_\pm(t)<L$.}
\rev{Substituting $d_{\pm}$  into~\eqref{eq:SAcor}, we rewrite $S_A^{\mathrm{cor}}$ as}
\begin{revblock}
\begin{align}
S_A^{\mathrm{cor}}
=\frac{c}{3}\log\frac{\beta}{\pi}
+\min\Bigg\{&\frac{c}{6}\log\left[\sinh\frac{\pi d_+}{\beta}\sinh\frac{\pi d_-}{\beta}\right],
\nonumber\\
&\frac{c}{6}\log\left[\sinh\frac{\pi(L-d_+)}{\beta}\sinh\frac{\pi(L-d_-)}{\beta}\right]+\frac{c\pi L}{3\beta}\Bigg\}.\label{SA1}
\end{align}
\end{revblock}%

In previous studies on M\"obius/SSD inhomogeneous quench \cite{Goto:2021sqx} and piecewise-constant SSD-Floquet CFT \cite{Fan:2019upv}, the so-called semiclassical picture of quasiparticle propagation \cite{CalabreseCardy2005} was successfully employed to explain phenomena such as the emergence of energy peaks and the characterization of stroboscopic dynamical phases. In this section, we examine
the extent to which the quasiparticle picture explains the evolution of energy density and entanglement entropy.%We next examine how this picture describes the energy-density evolution discussed in Section~\ref{sec:energy} and the early-time behavior of the entanglement entropy.

Before introducing the model of quasiparticle propagation, we derive the leading contribution to $S_A$ in the high-temperature limit, i.e., ${L}/{\beta}\to\infty$. In this limit, the conditions
\begin{align}
    \frac{\pi d_\pm}{\beta}\gg 1,\quad  \frac{\pi(L-d_\pm)}{\beta}\gg 1\label{timescale1}
\end{align}
hold at each fixed $t$. \textcolor{black}{Thus,} $S_{A}^{\text{cor}}$ is well approximated by
\begin{align}
    S_A^{\text{cor}}\approx\frac{c\pi}{6\beta}(d_++d_-),\label{apprx}
\end{align}
where we have dropped the term $\frac{c}{3}\log\frac{\beta}{2\pi}$, which does not contribute at the leading order in
the high-temperature expansion. 
\textcolor{black}{Furthermore,} $\SJ$
in \eqref{JcsJ} is of the $O(\beta^0)$ order under the high-temperature expansion and does not contribute at the leading order. 
\rev{Therefore, by~\eqref{SA}, \eqref{apprx}, and~\eqref{eq:dpm}, we approximate the} entanglement entropy \textcolor{black}{for the single interval} as
\begin{align}
    S_A(t)\simeq \frac{c\pi}{3\beta}(x_{\text{new}}(t,\hat x_2)-x_{\text{new}}(t,x_1)),\label{SAhighT}
\end{align}
where we have defined new spacetime coordinates in terms of $x^\pm_{\text{new}}$ \textcolor{black}{as}
\begin{align}
    x_{\text{new}}(t,x)=\frac{x^+_{\text{new}}(t,x)+x^-_{\text{new}}(t,x)}{2},\qquad  t_{\text{new}}(t,x)=\frac{x^+_{\text{new}}(t,x)-x^-_{\text{new}}(t,x)}{2}.\label{xnewsp}
\end{align}
The new coordinates also have the identification
$(t_{\text{new}},x_{\text{new}})\sim (t_{\text{new}},x_{\text{new}}+L)$.
\textcolor{black}{By~\eqref{JcsJ}, \eqref{eq:xnew-explicit}, and~\eqref{eq:dpm}, we obtain $S_A^{\mathrm{Jac}}$ and $d_\pm$ from the maps $x^\pm_{1+2,t}$ generated by $H_{1+2}$. Hence, as with the energy density, we find that the time dependence of $S_A$ falls into the hyperbolic, elliptic, and parabolic types according to the type of the drive introduced in Section~\ref{sec:energy-smooth}. For a given $H_2$, we can therefore change the type of the time dependence of $S_A$ by choosing $\lambda$. For example, in the elliptic type, by~\eqref{JcsJ} and $\partial_xx^\pm_{\mathrm{new}}(t,x)=J_{1+2}(t,\pm x-\lambda t)$, we find that $S_A$ depends on $t$ only through $\Lambda(t)$ and $e^{-2\pi \mathrm{i}q\lambda t/L}$, as shown for $J_{1+2}(t,\pm x-\lambda t)$ in Section~\ref{sec:energy-smooth}. Hence, we find that $S_A$ is periodic in $t$ for $\lambda=0$ and, in general, quasiperiodic for $\lambda\neq0$.}
At a fixed high temperature, the Jacobian contribution, although of order
$O(\beta^0)$ in the high-temperature expansion, can become comparable to
or even larger than the correlation-function contribution at sufficiently
late times, as we will show in Section~\ref{sec:entanglement}.
Therefore, \eqref{SAhighT} describes the early-time evolution of the
entanglement entropy. The growth laws in Section \ref{sec:entanglement} suggest the following time-scale estimates for this early-time regime,
%\begin{align}
%\begin{cases}
%\label{earlytimeregime}
%  \displaystyle \frac{L}{q^2\beta}\gg \frac{\mathcal{C}t}{L}>0,& \quad\text{for}~~\sigma_+^2+\sigma_-^2 >(\sigma_0+\lambda)^2,\\[6pt]
%\displaystyle{\frac{\pi L}{q\beta}}\gg \log\frac{q\sqrt{\sigma_+^2+\sigma_-^2}\,t}{L}>0,&\quad \text{for}~~\sigma_+^2+\sigma_-^2=(\sigma_0+\lambda)^2,
%\end{cases}
%\end{align}
\textcolor{black}{\begin{subequations}\label{earlytimeregime}
\begin{align}
  \frac{L}{q^2\beta} &\gg \frac{\mathcal{C}t}{L}>0
  &&\text{for}~~\sigma_+^2+\sigma_-^2 >(\sigma_0+\lambda)^2,\\
  \frac{\pi L}{q\beta} &\gg \log\frac{q\sqrt{\sigma_+^2+\sigma_-^2}\,t}{L}>0
  &&\text{for}~~\sigma_+^2+\sigma_-^2=(\sigma_0+\lambda)^2,
\end{align}
\end{subequations}}
where $\mathcal{C}$ is defined in \eqref{mathcalC}.
As will become clear from the discussion in Section~\ref{sec:entanglement},
this condition ensures that $S_A^{\mathrm{cor}}$ remains the dominant
contribution to the entanglement entropy.

We next introduce quasiparticle pictures from the perspective of the thermofield double state (the TFD state).
It is well known that thermal states admit a purification as a TFD state,
\begin{align}
    |\text{TFD}\rangle:=\frac{1}{\sqrt{\rev{Z_{\mathbb T^2}}}}\sum_E e^{-\frac{\beta E}{2}}|E\rangle_{\mathcal{H}_1}\otimes |E\rangle_{\mathcal{H}_2},
\end{align}
where $|E\rangle$ is an eigenstate of the uniform CFT Hamiltonian, \rev{$Z_{\mathbb T^2}$ is the partition function in~\eqref{rhozero}, and} $\mathcal{H}_1$ and $\mathcal{H}_2$ are the original and replicated Hilbert
spaces\rev{,} respectively. \rev{We have also CPT-conjugated the second Hilbert space.} In the high-temperature limit where $\beta\to0$, \rev{we assume that we can approximate} $|\text{TFD}\rangle$ by a product of EPR pairs at each spatial position
\begin{align}
    |\text{TFD}\rangle\approx \prod_x|\text{EPR}_x\rangle_{\mathrm L}\otimes|\text{EPR}_x\rangle_{\mathrm R},\label{eq:TFD-EPR}
\end{align}
where $|\text{EPR}_x\rangle_{\mathrm L,\mathrm R}$ ($\mathrm L$ \rev{ and} $\mathrm R$ denote the left-moving and right-moving \rev{quasiparticles}, respectively) is an EPR pair with one \rev{quasiparticle}
in each Hilbert space located at spatial position $x$.\footnote{\begin{revblock}For a spin system with $\mathcal N$ sites and a $\mathcal D$-dimensional Hilbert space at each site, $|\mathrm{TFD}\rangle$ at $\beta=0$ reads
\[
|\mathrm{TFD}\rangle=\frac{1}{\sqrt{\mathcal D^{\mathcal N}}}\sum_E|E\rangle\otimes|E^*\rangle,
\]
where $|E^*\rangle$ denotes the CPT-conjugated state in the second Hilbert space. Since this sum does not depend on the choice of the orthonormal basis, we can replace it by the product basis $|\boldsymbol\vartheta\rangle=|\vartheta_1\rangle\otimes\cdots\otimes|\vartheta_{\mathcal N}\rangle$ of the spins,
\[
\sum_E|E\rangle\otimes|E^*\rangle=\sum_{\boldsymbol\vartheta}|\boldsymbol\vartheta\rangle\otimes|\boldsymbol\vartheta^*\rangle,
\]
so that
\[
|\mathrm{TFD}\rangle=\bigotimes_{\text{sites}}\Bigl(\frac{1}{\sqrt{\mathcal D}}\sum_{\vartheta}|\vartheta\rangle\otimes|\vartheta^*\rangle\Bigr),
\]
where $\{|\vartheta\rangle\}$ is an orthonormal basis of the Hilbert space at each site. This is exactly a product of the maximally entangled pairs (EPR pairs for $\mathcal D=2$) of the spins at the same site~\cite{Hosur:2015ylk}. In the CFT, there are no such sites, and we use~\eqref{eq:TFD-EPR} as an assumption.\end{revblock}} Acting \rev{with} the unitary evolution operator on the first Hilbert space will drive the motion of the \rev{quasiparticles} in the first Hilbert space, while the \rev{quasiparticles} in the second
Hilbert space remain stationary. The velocity of the \rev{quasiparticles is determined by the envelope functions $v_t$ and $\bar v_t$ of the Hamiltonian $H(t)$ in~\eqref{Ht} acting on the first Hilbert space}, and specifically it is given by
\begin{align}
   \begin{cases}
\displaystyle \frac{d Y_{\mathrm L}}{d t}=-v_t(Y_{\mathrm L}),    &\quad\text{for left-moving quasiparticles} ,\\[12pt]
\displaystyle \frac{dY_{\mathrm R}}{dt}=\bar v_t(Y_{\mathrm R}),&\quad\text{for right-moving quasiparticles}
   \end{cases}\label{qpfloweq}
\end{align}
in our case\rev{, where $Y_{\mathrm L}(t,x)$ and $Y_{\mathrm R}(t,x)$ are the positions at time $t$ of the left-moving and right-moving quasiparticles starting at $x$.} The above equations of motion arise naturally from the curved geometry yielding the same Hamiltonian \eqref{Ht} (in the Schr\"odinger picture) \cite{deBoer:2023lrd,Erdmenger:2025chu},
\begin{align}
    ds^2=e^{2\omega}(dx+v_tdt)(dx-\bar v_tdt),\label{curveM3}
\end{align}
where \rev{we may choose} the Weyl factor $\omega$  freely\footnote{
For completeness and to facilitate the discussion of the holographic duality in the next section, we review the curved-spacetime realization
of driven CFTs using Euclidean CFT \rev{techniques} followed by Wick rotation in Appendix \ref{sec:curved}.}. The quasiparticles now propagate along the null geodesics of this
background, with the two null branches reproducing~\eqref{qpfloweq}.

Let \rev{$\varrho_{\mathrm R}(t,x)$ and $\varrho_{\mathrm L}(t,x)$} denote the \rev{densities of the right-moving and left-moving quasiparticles in the first Hilbert space} at position $x$ and time
$t$\rev{,} respectively. Initially, \rev{by~\eqref{eq:TFD-EPR},} the quasiparticles are uniformly distributed\rev{, that is,}
\begin{revblock}
\begin{align}
\varrho_{\mathrm R}(t=0,x)=\varrho_{\mathrm L}(t=0,x)=\varrho_0.\label{eq:rho-initial}
\end{align}
\end{revblock}%
We assume \rev{that the numbers of the left-moving and right-moving} quasiparticles are
conserved \rev{ separately. Then,} at $t>0$, the densities should satisfy the continuity \rev{equations}
\begin{revblock}
\begin{align}
  \partial_t\varrho_{\mathrm L}-\partial_x\big(v_t\varrho_{\mathrm L} \big)=0,\qquad  \partial_t\varrho_{\mathrm R}+\partial_x\big(\bar v_t\varrho_{\mathrm R} \big)=0.\label{eq:continuity}
\end{align}
\end{revblock}%
\rev{In terms of $Y_{\mathrm L}$ and $Y_{\mathrm R}$ in~\eqref{qpfloweq}, \eqref{eq:continuity} with the initial condition~\eqref{eq:rho-initial} is equivalent to}
\begin{revblock}
\begin{align}
    \varrho_{\mathrm L}(t,Y_{\mathrm L}(t,x))\frac{\partial Y_{\mathrm L}(t,x)}{\partial x}=\varrho_0,\qquad \varrho_{\mathrm R}(t,Y_{\mathrm R}(t,x))\frac{\partial Y_{\mathrm R}(t,x)}{\partial x}=\varrho_0,\label{eqphy}
\end{align}
\end{revblock}%
\rev{which states that, for each of the left-moving and right-moving quasiparticles, the number of quasiparticles between the trajectories starting at $x$ and $x+dx$ stays equal to its initial value $\varrho_0\,dx$.}

\rev{For each $t$, we define $y_{\mathrm L}(t,x)$ and $y_{\mathrm R}(t,x)$ as the inverse functions of $Y_{\mathrm L}(t,x)$ and $Y_{\mathrm R}(t,x)$ with respect to $x$, that is, $Y_{\mathrm L}(t,y_{\mathrm L}(t,x))=x$ and $Y_{\mathrm R}(t,y_{\mathrm R}(t,x))=x$, so that $y_{\mathrm L}(t,x)$ and $y_{\mathrm R}(t,x)$ are the initial positions of the left-moving and right-moving quasiparticles that are at $x$ at time $t$. Differentiating these identities with respect to $t$ and $x$ and using~\eqref{qpfloweq}, we find}
\begin{revblock}
\begin{align}
    \frac{\partial y_{\mathrm L}(t,x)}{\partial t}=&v_t(x)\frac{\partial y_{\mathrm L}(t,x)}{\partial x},&\quad y_{\mathrm L}(t=0,x)=x,&\nonumber\\[6pt]
      \frac{\partial y_{\mathrm R}(t,x)}{\partial t}=&-\bar v_t(x)\frac{\partial y_{\mathrm R}(t,x)}{\partial x},&\quad y_{\mathrm R}(t=0,x)=x.&\label{eq:y-flow}
\end{align}
\end{revblock}%
\rev{On the other hand, by~\eqref{eq:euclidean-transport-main} with $\zeta_t(\mathrm{i}x)=v_t(x)$ and $\bar\zeta_t(-\mathrm{i}x)=\bar v_t(x)$  and by $w_{\mathrm{new}}(t,\mathrm{i}x)=\mathrm{i}\,x^+_{\mathrm{new}}(t,x)$ and $\bar w_{\mathrm{new}}(t,-\mathrm{i}x)=-\mathrm{i}\,x^-_{\mathrm{new}}(t,x)$, the light-cone coordinates $x^+_{\mathrm{new}}$ and $x^-_{\mathrm{new}}$ of the local operator in the Heisenberg picture satisfy the same equations as $y_{\mathrm L}$ and $y_{\mathrm R}$ in~\eqref{eq:y-flow}, respectively, with the same initial conditions.} \rev{We therefore have}
\begin{revblock}
\begin{align}
\varrho_{\mathrm L}(t,x)=&\,\varrho_0\frac{\partial y_{\mathrm L}(t,x)}{\partial x}=\varrho_0J_{1+2}(t,x-\lambda t),\nonumber\\[6pt]
\varrho_{\mathrm R}(t,x)=&\,\varrho_0\frac{\partial y_{\mathrm R}(t,x)}{\partial x}=\varrho_0J_{1+2}(t,-x-\lambda t).\label{rhoteq}
\end{align}
\end{revblock}%
Comparing the above equation with the one-point function of the stress tensor \eqref{eca} obtained earlier, we readily find the relation \textcolor{black}{between $\mathcal{E}_{\text{chiral},\text{antichiral}}$ and $\varrho_{L,R}(t,x)$ as} 
\begin{align}
\mathcal{E}_{\text{chiral}}(t,x)=\#_1\cdot\varrho_L(t,x)^2+\#_2,\qquad \mathcal{E}_{\text{antichiral}}(t,x)=\#_1\cdot\varrho_R(t,x)^2+\#_2,
\end{align}
where $\#_1$ and $\#_2$ are constants independent of spacetime coordinates.
\textcolor{black}{Therefore, the peaks of the quasiparticle density are located precisely
at the energy peaks of the smoothly Floquet-driven CFT.
Moreover, the hyperbolic, elliptic, and critical phases determined by
$c^{(2)}$ in~\eqref{quadra} correspond to the exponential convergence,
non-convergence, and polynomial convergence of the quasiparticles,
respectively (see Appendix~\ref{app:numercompare} for concrete examples).}

\textcolor{black}{Next, we assume that the entanglement entropy of $A$ at time $t$ is given by the total number of quasiparticles inside $A$ as}
\begin{revblock}
\begin{align}
    S^{\text{quasiparticles }}_A(t)=&\int _A dx\big[\varrho_{\mathrm L}(t,x)+\varrho_{\mathrm R}(t,x)\big]\nonumber\\
    =&\varrho_0\cdot\Big(y_{\mathrm L}(t,\hat x_2)+y_{\mathrm R}(t,\hat x_2)-y_{\mathrm L}(t, x_1)-y_{\mathrm R}(t,x_1)\Big)\nonumber\\
=&2\varrho_0\cdot\big(x_{\text{new}}(t,\hat x_2)-x_{\text{new}}(t,x_1)\big),\label{quasipre}
\end{align}
\end{revblock}%
where \rev{we have used~\eqref{rhoteq} in the second line, and $y_{\mathrm L}=x^+_{\mathrm{new}}$, $y_{\mathrm R}=x^-_{\mathrm{new}}$, and~\eqref{xnewsp} in the last line.}
One can find that the above formula precisely matches the early-time
entanglement entropy \eqref{SAhighT} \cite{Goto:2021sqx}, provided that
\begin{align}
    \varrho_0=\frac{c\pi}{6\beta}.
\end{align}
\textcolor{black}{ In Appendix~\ref{app:numercompare}, by plotting the early-time entanglement
entropy under high-temperature conditions and that obtained from the
quasiparticle picture, we will compare them.}

\subsection{Late-time entanglement entropy}
\label{sec:entanglement}

\rev{Having obtained the early-time entanglement entropy and its quasiparticle
 description in Section~\ref{sec:earlytimeEE}, we now investigate the
late-time behavior at fixed high temperature, when the Jacobian
contribution can no longer be neglected.
\zyx{We therefore retain both $S_A^{\mathrm{Jac}}$ and $S_A^{\mathrm{cor}}$
and focus on time scales satisfying the following condition:}
\textcolor{black}{\begin{subequations}\label{latetimeregime}
\begin{align}
  \frac{\mathcal{C}t}{L} &\gtrsim \frac{L}{\beta}\gg 1
  &&\text{for}~~\sigma_+^2+\sigma_-^2 >(\sigma_0+\lambda)^2,\\
  \frac{q\sqrt{\sigma_+^2+\sigma_-^2}\,t}{L} &\gtrsim e^{\pi L/(q\beta)}\gg 1
  &&\text{for}~~\sigma_+^2+\sigma_-^2=(\sigma_0+\lambda)^2\rev{.}
\end{align}
\end{subequations}} \textcolor{black}{In this regime, depending on the subsystem $A$, there are time regions in which the conditions~\eqref{timescale1} do not hold. Hence, we do not use the approximation~\eqref{apprx}, and we investigate the time dependence of $S_A$ at late times by using~\eqref{SA}.} \zyx{We first consider the inhomogeneous quench with $\lambda=0$ and then turn to the smooth drive with $\lambda\ne0$.} }

\subsubsection{\texorpdfstring{ $\lambda=0$ \rev{(inhomogeneous quench)}}{lambda=0 (inhomogeneous quench)}}
\label{sec:entropy-static}

\rev{When $\lambda=0$,} the \rev{drive}~\eqref{eq:H-time-sl2-integral-main} reduces to \rev{the inhomogeneous quench by} $H_2$ in~\eqref{hmt2}. 
\rev{Since $v_1=\bar v_1=\lambda$ vanish in this case, we have $v_{1+2}=v_2$ and $\bar v_{1+2}=\bar v_2$. Hence, by~\eqref{eq:xnew-explicit} and~\eqref{eq:real-flows} with $I=1+2$, the light-cone coordinates satisfy}
\begin{equation}
\label{eqxnew2}
\frac{\partial x_{\mathrm{new}}^+}{\partial t}=v_2(x_{\mathrm{new}}^+),
\qquad
\frac{\partial x_{\mathrm{new}}^-}{\partial t}=-\bar v_2(x_{\mathrm{new}}^-),
\qquad
\rev{x_{\mathrm{new}}^\pm}(t=0,x)=x,
\end{equation}
\rev{where $v_2$ and $\bar v_2$ are given in~\eqref{hmt2}.} 

\paragraph{Hyperbolic case: $\sigma_+^2+\sigma_-^2>\sigma_0^2$.}
\label{par:entropy-static-hyperbolic}

\begin{figure}[htbp]
\centering
\includegraphics[width=0.8\textwidth]{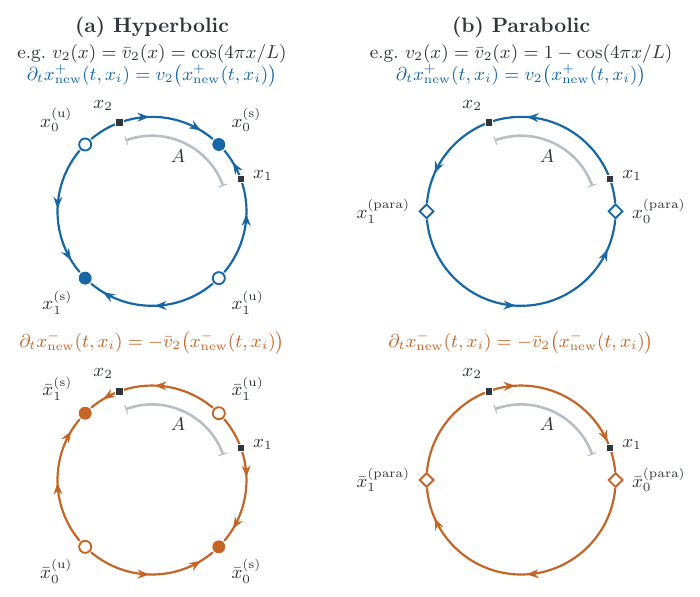}
% old caption: Endpoint flows for static quenches ($\lambda=0$), illustrated with $q=2$. The upper and lower circles show the holomorphic and antiholomorphic flows of~\eqref{eqxnew2}, respectively; $x$ increases counterclockwise from $x=0$ at the rightmost point. Black squares mark the initial endpoints $x_1,x_2$, and the gray arc marks the initial interval $A$. Colored arrows indicate the direction of motion under $v_2$ (blue) and $-\bar v_2$ (orange). (a) For the representative hyperbolic envelope $v_2(x)=\cos(4\pi x/L)$, filled and open circles denote stable and unstable fixed points. Each endpoint approaches the stable point in its basin. (b) For the parabolic envelope $v_2(x)=1-\cos(4\pi x/L)$, diamonds denote double zeros, which attract from one side. The endpoints shown approach $x_1^{\mathrm{para}}$ in the holomorphic sector and $\bar x_0^{\mathrm{para}}$ in the antiholomorphic sector. Both envelopes are even, so $\bar v_2=v_2$; the barred fixed points are the reflections of their unbarred counterparts, with indices preserved. All limiting positions are reached only as $t\to\infty$.
\caption{\zyx{Flows of the endpoints of the subsystem $A$ under the inhomogeneous quench by $H_2$ \textcolor{black}{for $q=2$}. The upper and lower circles show the chiral and antichiral flows of~\eqref{eqxnew2}, respectively; $x$ increases counterclockwise from $x=0$ at the rightmost point. The gray arc is the subsystem $A$ with two endpoints marked as black squares. Colored arrows indicate the direction of motion under $v_2$ (blue) and $-\bar v_2$ (orange). (a) For the hyperbolic example, $v_2(x)=\bar v_2(x)=\cos(4\pi x/L)$, filled and open circles denote stable and unstable fixed points, respectively, where the stable fixed points attract points from two sides; (b) For the parabolic example, $v_2(x)=\bar v_2(x)=1-\cos(4\pi x/L)$, diamonds denote the fixed points. Since $v_2$ vanishes quadratically there, each fixed point attracts points only from one side.}}
\label{fig:static-entanglement-endpoint-flows}
\end{figure}

As \rev{shown} in \zyx{Section}~\ref{sec:operator-evolution}, \rev{$v_2$ has $2q$ zeros on the circle, the $q$ chiral stable fixed points $x_k^{(\mathrm s)}$ and the $q$ chiral unstable fixed points $x_k^{(\mathrm u)}$ in~\eqref{ee106}, and $v_2$ changes sign at each of them.  Exactly one stable fixed point lies between two consecutive unstable fixed points.} \rev{Since $x^+_{\mathrm{new}}(t,x)$ follows the velocity field $v_2$ by~\eqref{eqxnew2}, it cannot cross a zero of $v_2$. Therefore, for every $x$ other than the unstable fixed points, $x^+_{\mathrm{new}}(t,x)$ never leaves the interval between the two unstable fixed points adjacent to $x$, and it approaches the stable fixed point in this interval at late times, exponentially in $t$ as shown in Section~\ref{sec:operator-evolution}.} \rev{The antichiral fixed points are the reflections of the chiral ones about $x=0$, namely $\bar x_k^{(\mathrm u)}$ in~\eqref{eq:xbar-u} and $\bar x_k^{(\mathrm s)}:=L-x_k^{(\mathrm s)}$, since $x^-_{1+2,t}(x)=-x^+_{1+2,t}(-x)$ as shown in \zyx{Section}~\ref{sec:energy-static}.} \rev{By the same relation, $x^-_{\mathrm{new}}(t,x)$ approaches the antichiral stable fixed point between the two antichiral unstable fixed points adjacent to $x$.}  In Figure~\ref{fig:static-entanglement-endpoint-flows}(a)\textcolor{black}{, we show} these two flows.

\zyx{Let $n_{\text{CEP}}$ and $n_{\text{AEP}}$ be the numbers of the points $x_k^{(\mathrm u)}$ and $\bar x_k^{(\mathrm u)}$ contained in $A$, respectively (We assume that neither endpoint is an unstable fixed point of either sector). As shown in \zyx{Section}~\ref{sec:energy-static},  $n_{\text{CEP}}$ and $n_{\text{AEP}}$ are \zyx{also} the numbers of the chiral and antichiral energy peaks in $A$ \zyx{at late times}, which we call CEPs and AEPs  in \zyx{Section}~\ref{sec:energy-smooth}.} \zyx{According to the discussion above, the stable fixed points approached by $x^+_{\mathrm{new}}(t,x_1)$ and $x^+_{\mathrm{new}}(t,\hat x_2)$ are separated by $n_{\text{CEP}}L/q$. Hence, $d_+(t)$ in~\eqref{eq:dpm} approaches $n_{\text{CEP}}L/q$ at late times. Similarly, $d_-(t)$ approaches $n_{\text{AEP}}L/q$. Since the unstable fixed points of each sector are equally spaced with spacing $L/q$ and neither endpoint is one of them, $n_{\text{CEP}}$ and $n_{\text{AEP}}$ satisfy}

\begin{revblock}
\begin{equation}
\label{eq:nbound}
\frac{(n_{\text{CEP}}-1)L}{q}<\ell_A<\frac{(n_{\text{CEP}}+1)L}{q},\qquad \frac{(n_{\text{AEP}}-1)L}{q}<\ell_A<\frac{(n_{\text{AEP}}+1)L}{q}.
\end{equation}
\end{revblock}%
\rev{Hence, $n_{\text{AEP}}\in\{n_{\text{CEP}}-1,n_{\text{CEP}},n_{\text{CEP}}+1\}$. Since the late-time behavior of $S_A^{\mathrm{cor}}$ in~\eqref{SA1} depends on whether each of $d_+$ and $d_-$ approaches $0$, $L$, or a value in between, we classify the pairs $(n_{\text{CEP}},n_{\text{AEP}})$ into the following five classes,}
\begin{equation}
\label{eq:classes}
\begin{gathered}
(0,0),\qquad (q,q),\qquad 1\leq n_{\text{CEP}}, \rev{n_{\text{AEP}}}\leq q-1,\\[3pt]
(0,1)\ \text{or}\ (1,0),\qquad
(q,q-1)\ \text{or}\ (q-1,q).
\end{gathered}
\end{equation}

\paragraph{\texorpdfstring{\rev{Elliptic case: $\sigma_+^2+\sigma_-^2<\sigma_0^2$.}}{Elliptic case}}
\label{par:entropy-static-elliptic}

\rev{As shown in Section~\ref{sec:energy-static}, $J_{1+2}$ is periodic in $t$ with period $T_{1+2}$. Hence, $S_A^{\mathrm{Jac}}$ in~\eqref{JcsJ} is also periodic in $t$ with period $T_{1+2}$. By~\eqref{eq:xnew-explicit} and~\eqref{eq:elliptic-shift} with $\lambda=0$, we have $x^+_{\mathrm{new}}(t+T_{1+2},x)=x^+_{\mathrm{new}}(t,x)+\mathrm{sgn}(\sigma_0)L/q$. By the relation $x^-_{1+2,t}(x)=-x^+_{1+2,t}(-x)$ shown in Section~\ref{sec:energy-static}, we also have $x^-_{\mathrm{new}}(t+T_{1+2},x)=x^-_{\mathrm{new}}(t,x)-\mathrm{sgn}(\sigma_0)L/q$. Since these shifts do not depend on $x$, \eqref{eq:dpm} gives $d_\pm(t+T_{1+2})=d_\pm(t)$. Hence, $S_A^{\mathrm{cor}}$ in~\eqref{SA1} is also periodic in $t$ with period $T_{1+2}$. Therefore, by~\eqref{SA}, $S_A$ is periodic in $t$ with period $T_{1+2}$, and its behavior at late times is the same as that for $0\le t\le T_{1+2}$.}

\paragraph{Parabolic case: $\sigma_+^2+\sigma_-^2=\sigma_0^2$.}
\label{par:entropy-static-parabolic}

\zyx{The analysis parallels the hyperbolic case.} \rev{As shown in Section~\ref{sec:operator-evolution}, $v_2$ vanishes quadratically at the $q$ chiral fixed points $x_k^{\zyx{(\mathrm{para})}}$ in~\eqref{para}. At every other point, the sign of $v_2$ is the same as that of $\sigma_0$. Hence, by~\eqref{eqxnew2}, for every $x$ other than these points, $x^+_{\mathrm{new}}(t,x)$ increases monotonically in $t$ for $\sigma_0>0$ and decreases for $\sigma_0<0$.  $x^+_{\mathrm{new}}(t,x)$ approaches the nearest chiral fixed point ahead in the direction of motion, with the distance decreasing as $1/t$ at late times. The antichiral fixed points are $\bar x_k^{\zyx{(\mathrm{para})}}$ in~\eqref{eq:xbar-para}.  $x^-_{\mathrm{new}}(t,x)$ moves in the direction opposite to $x^+_{\mathrm{new}}$ and approaches the nearest antichiral fixed point ahead in its direction of motion.} In Figure~\ref{fig:static-entanglement-endpoint-flows}(b)\textcolor{black}{, we show} these two flows. \zyx{Parallel to the discussions in the hyperbolic case, let $n_{\text{CEP}}$ and $n_{\text{AEP}}$ be the numbers of the points $x_k^{(\mathrm{para})}$ and $\bar x_k^{(\mathrm{para})}$ contained in $A$, respectively (we assume again that neither endpoint is an unstable fixed point of either sector). Then, the chiral fixed points approached by $x^+_{\mathrm{new}}(t,x_1)$ and $x^+_{\mathrm{new}}(t,\hat x_2)$ are separated by $n_{\text{CEP}}L/q$, yielding a late-time value  $n_{\text{CEP}}L/q$ of $d_+(t)$. Similarly, $d_-(t)$ approaches $n_{\text{AEP}}L/q $. $n_{\text{CEP}}$ and $n_{\text{AEP}}$ satisfy~\eqref{eq:nbound} and the pairs $(n_{\text{CEP}},n_{\text{AEP}})$ fall into the five classes in~\eqref{eq:classes} as in the hyperbolic case.}

\rev{Since the late-time behavior of $S_A$ in the elliptic case is determined by its periodicity shown above, we summarize in \zyx{Table}~\ref{tab:late-time-entanglement} the late-time behavior of $S_A$ in the hyperbolic and parabolic cases ($q\geq2$).\footnote{For $q=1$, the plateau expressions for $(0,0)$ and $(1,1)$ remain valid. The last two rows of
Table~\ref{tab:late-time-entanglement} describe the same configurations,
$(0,1)$ and $(1,0)$. In these configurations, both RT branches in \eqref{eq:SAcor} contain
a shrinking effective length and must be compared separately. See Appendix~\ref{app:late-time-entropy}
for the corresponding expressions.} \textcolor{black}{We postpone the derivations of $S_A$ at late times to Appendix~\ref{app:late-time-entropy}}. In \zyx{Table}~\ref{tab:late-time-entanglement}, \zyxmod{"\dots"} \zyx{denotes the subleading-order terms (functions of the endpoint coordinates and logarithmic terms of temperature) in the late-time regime \eqref{latetimeregime}.}  } 
\begin{table}[t]
\centering
\small
\begin{tabular}{c|c|c}
$(n_{\mathrm{CEP}},n_{\mathrm{AEP}})$
& Hyperbolic late-time behavior
& Parabolic late-time behavior \\
\hline

\rule[-14pt]{0pt}{33pt}$(0,0)$
& $S_{\mathrm{vac}}^{(q)}(\ell_A)$
& $S_{\mathrm{vac}}^{(q)}(\ell_A)$ \\
\hline

\rule[-14pt]{0pt}{33pt}$(q,q)$
& $S_{\mathrm{vac}}^{(q)}(L-\ell_A)+S_{\mathrm{BH}}$
& $S_{\mathrm{vac}}^{(q)}(L-\ell_A)+S_{\mathrm{BH}}$ \\
\hline

\rule[-14pt]{0pt}{33pt}$1\leq n_{\mathrm{CEP}},n_{\mathrm{AEP}}\leq q-1$
& $\begin{gathered}
    \dfrac{2\pi qc\mathcal C}{3L}t+\dfrac{c\pi(n_{\text{CEP}}+n_{\text{AEP}})L}{6q\beta}\\+\zyxmod{\dots} 
    \end{gathered}
    $
& $\begin{gathered}
\dfrac{2c}{3}\log(\frac{2\pi q \sqrt{\sigma_+^2+\sigma_-^2}t}{L})+\dfrac{c\pi(n_{\text{CEP}}+n_{\text{AEP}})L}{6q\beta}\\+\zyxmod{\dots}
\end{gathered}
$ \\
\hline

\rule[-14pt]{0pt}{33pt}$
\begin{gathered}
(0,1),\ (1,0),\\
\end{gathered}$
& $\dfrac{\pi qc\mathcal C}{3L}t+\dfrac{c\pi L}{6q\beta}+\zyxmod{\dots}$
& $\dfrac{c}{3}\log(\frac{2\pi q \sqrt{\sigma_+^2+\sigma_-^2}t}{L})+\dfrac{c\pi L}{6q\beta}+\zyxmod{\dots}$ \\
\hline

\rule[-14pt]{0pt}{33pt}$
\begin{gathered}
(q-1,q),\ (q,q-1)
\end{gathered}$
& $\dfrac{\pi qc\mathcal C}{3L}t+\dfrac{c\pi (2q+1)L}{6q\beta}+\zyxmod{\dots}$
& $\dfrac{c}{3}\log(\frac{2\pi q\sqrt{\sigma_+^2+\sigma_-^2} t}{L})+\dfrac{c\pi (2q+1)L}{6q\beta}+\zyxmod{...}$ \\
\hline
\end{tabular}
% old caption: Late-time entanglement entropy for the static hyperbolic and parabolic quenches, classified by the holomorphic and antiholomorphic fixed-point counts in the interval.
\caption{High-temperature late-time \rev{behavior of the} entanglement entropy \rev{$S_A$ of the subsystem $A$ under the inhomogeneous quench by $H_2$ . The rows correspond to the values of $(n_{\text{CEP}},n_{\text{AEP}})$, the numbers of the chiral and antichiral energy peaks (CEPs and AEPs) in $A$, and the columns correspond to the hyperbolic and parabolic cases. For $S_{\mathrm{vac}}^{(q)}$, $S_{\mathrm{BH}}$, see~\eqref{Svacq}, \eqref{eq:SBH}. $\mathcal C$ is defined in~\eqref{mathcalC}.}}
\label{tab:late-time-entanglement}
\end{table}
 \zyx{We define}
\begin{equation}
S_{\mathrm{vac}}^{(q)}(\rev{\ell})
:=\frac{c}{3}\log\left[\frac{L}{q\pi}\sin\frac{q\pi\rev{\ell}}{L}\right]\rev{,\qquad 0<\ell<\frac{L}{q},}\label{Svacq}
\end{equation}
\rev{which is the entanglement entropy of an interval of length $\ell$ in the vacuum state of the CFT on a circle of circumference $L/q$~\cite{calabrese2009entanglement}. By~\eqref{eq:nbound}, $(0,0)$ requires $\ell_A<L/q$ and $(q,q)$ requires $L-\ell_A<L/q$, so that the arguments of $S_{\mathrm{vac}}^{(q)}$ in Table~\ref{tab:late-time-entanglement} lie in this range. We also define}
\begin{equation}
S_{\mathrm{BH}}\rev{:=}\frac{c\pi L}{3\beta}\rev{,}\label{eq:SBH}
\end{equation}
\rev{which is the thermal entropy of the whole system and appears in~\eqref{eq:SAcor}. }

 \zyx{The linear or logarithmic growth appearing in the last three lines of Table \ref{tab:late-time-entanglement} comes from the contribution of the Jacobian. This contribution is independent of the system's initial state and the imposed boundary conditions, and has therefore also been reported in studies of the vacuum state with open or closed boundary conditions \cite{Wen:2018agb,Fan:2019upv,Fan:2020orx,Wen:2018vux}.}

\subsubsection{\texorpdfstring{$\lambda\ne0$}{lambda != 0} (smooth drive)}
\label{sec:entropy-smooth}

\zyxmod{We next move to the Floquet drive corresponding to $\lambda\ne0$. We investigate the entanglement entropy during a driving cycle $\big\{t\,\big|\,nT_{\text{drive}}\leq t<(n+1)T_{\text{drive}}\big\}$ at late times \eqref{latetimeregime} under high-temperature condition $\beta\ll L$. We write the physical time as
$t=nT_{\mathrm{drive}}+s$, with $0\leq s<T_{\mathrm{drive}}$, and investigate the
late-time behavior at a fixed phase $s$. The maps governing the evolution are generated by $H_{1+2}$,
whose envelope contains $\sigma_0+\lambda$ in place of $\sigma_0$.
The hyperbolic and parabolic regimes therefore satisfy}
\begin{equation}
\label{eq:entropy-smooth-regimes}
\begin{aligned}
\text{hyperbolic:}\quad & (\sigma_0+\lambda)^2<\sigma_+^2+\sigma_-^2,\\[3pt]
\text{parabolic:}\quad & (\sigma_0+\lambda)^2=\sigma_+^2+\sigma_-^2,
\end{aligned}
\end{equation}

\zyxmod{We start from the exact expressions \eqref{JcsJ},
\eqref{eq:xnew-explicit}, and \eqref{eq:dpm}. The envelopes $v_{1+2}$ and $\bar v_{1+2}$ have spatial period $L/q$. Their maps, lifted continuously to
the real line as in \eqref{eqforxpm2}, obey}
\begin{equation}
\label{eq:entropy-cell-periodicity}
x^\pm_{1+2,t}(x+L/q)=x^\pm_{1+2,t}(x)+L/q,
\qquad
J_{1+2}(t,x+L/q)=J_{1+2}(t,x).
\end{equation}
\zyxmod{Using $\lambda T_{\mathrm{drive}}=\operatorname{sgn}(\lambda)L/q$, the integer-cell
translations cancel between the two endpoints in $d_\pm$. Thus, at every finite time $t=nT_{\mathrm{drive}}+s$, we have the exact identities}
\begin{align}
\label{eq:dpm-cycle}
d_\pm(t)&=x^\pm_{1+2,t}(\hat x_2\mp\lambda s)
          -x^\pm_{1+2,t}(x_1\mp\lambda s),\nonumber\\[3pt]
J_{1+2}(t,\pm x_i-\lambda t)&=J_{1+2}(t,\pm x_i-\lambda s),
\qquad i=1,2.
\end{align}
\zyxmod{ The shifted endpoints $x_i\mp\lambda s$
are independent of $n$, and their separation remains $\ell_A$.} \zyxmod{\textcolor{black}{Therefore, at fixed $s$, we obtain the late-time endpoint motion by applying the results of Section~\ref{sec:entropy-static} to the shifted endpoints, with $\sigma_0+\lambda$ in place of $\sigma_0$.}
For a hyperbolic drive, each shifted endpoint approaches the stable fixed point
between its two neighboring unstable fixed points. For a parabolic drive, it
approaches the fixed point ahead in the direction of motion. Equivalently,
we may keep $A$ fixed and count the moving points}
\begin{equation}
\label{eq:entropy-translated-fixed-points}
x_k^{(\mathrm{CEP},X)}(t)=(x_k^{(X)}+\lambda t)\bmod L,
\qquad
x_k^{(\mathrm{AEP},X)}(t)=(-x_k^{(X)}-\lambda t)\bmod L,
\end{equation}
\zyxmod{where $X=\mathrm{hype},\mathrm{para}$,
$x_k^{(\mathrm{hype})}\equiv x_k^{(\mathrm u)}$ (i.e., the chiral unstable fixed point), with $k=0,\ldots,q-1$.
These are the asymptotic trajectories of the energy peaks described in
Section~\ref{sec:energy-smooth}. Each set returns to itself after one driving
period. Let $n_{\mathrm{CEP}}(s)$ and $n_{\mathrm{AEP}}(s)$ count these points
inside $A$. We consider phases for which neither endpoint lies on a trajectory.
The maps preserve the ordering of the endpoints because their Jacobians are positive.}
\zyxmod{In the hyperbolic case, an interval spanning $m$ unstable fixed points has endpoints
that approach stable fixed points separated by $mL/q$. The parabolic flow gives the same separation by approaching the fixed points ahead in the direction of motion. \textcolor{black}{We therefore obtain}}
\begin{equation}
\label{eq:entropy-cycle-limits}
\lim_{n\to\infty}d_+(nT_{\mathrm{drive}}+s)
 =\frac{n_{\mathrm{CEP}}(s)L}{q},
\qquad
\lim_{n\to\infty}d_-(nT_{\mathrm{drive}}+s)
 =\frac{n_{\mathrm{AEP}}(s)L}{q}.
\end{equation}
\zyxmod{\textcolor{black}{When we evaluate the entanglement entropy, we must expand the Jacobians and the shrinking effective lengths together.} Their late-time expansions follow directly from
\eqref{eq:dpm-cycle} at fixed $s$, and are given in Appendix~\ref{app:late-time-entropy}. \textcolor{black}{By substituting them into both RT branches, we reproduce} the five cases in Table~\ref{tab:late-time-entanglement} for $q\geq2$, with the effective parameters of $H_{1+2}$ and $t=nT_{\mathrm{drive}}+s$. The $(0,0)$ and $(q,q)$ sectors approach their phase-independent plateau values, whereas the remaining sectors retain linear or logarithmic growth and the thermal terms displayed in the table. The $"\dots"$ term can depend on $s$ and contain logarithms of $\beta$. These extensions apply to moments when the energy peaks are far from the endpoints, and become invalid when the energy peak crosses the endpoints.}

\zyxmod{The energy-peak counts $(n_{\text{CEP}},n_{\text{AEP}})$ thus determine the entanglement entropy within each
late-time driving cycle. This relation between energy peaks and entanglement is also
found in inhomogeneous quenches~\cite{Goto:2021sqx} and piecewise-constant Floquet drives~\cite{Fan:2019upv}. The quasiparticle picture introduced in Section~\ref{sec:earlytimeEE} describes the early-time entanglement entropy and the associated energy transport. \textcolor{black}{The late-time linear and logarithmic growth found above cannot be captured by this picture, even at high temperature. In this picture, the total number of quasiparticles is fixed, and the entanglement entropy is therefore bounded by the total entanglement carried by these quasiparticles. We discuss possible explanations for this breakdown in Section~\ref{sec:discussion}.}}

\zyxmod{As shown in Section~\ref{sec:energy-smooth}, the asymptotic CEP trajectories
have spacing $L/q$ and velocity $\lambda$. The AEP trajectories are their
reflections about $x=0$ and have velocity $-\lambda$. The two peak counts
inside $A$ can change within a cycle and need not be equal. If the midpoint
of $A$ is an integer multiple of $L/(2q)$, the two counts are equal for all
phases considered. We refer to this configuration as symmetric, and to the
other configurations as asymmetric.}

\paragraph{Concrete examples.}
\zyxmod{We next consider the entanglement entropy within late-time driving cycles $t=nT_{\mathrm{drive}}+s$, where $0\leq s<T_{\mathrm{drive}}$.
The examples focus on asymmetric intervals, with a symmetric small interval as a special case. \figopt{For these examples we measure lengths and times in units of the UV cutoff.}
The parameters are}
\begin{equation}
\begin{gathered}
q=4,\quad L=\figopt{1000},\quad\lambda=-1,\quad
\beta=L/10,\quad T_{\mathrm{drive}}=\figopt{L/4=250},\\[3pt]
\begin{cases}
(\sigma_0,\sigma_+,\sigma_-)=(1,0,-1),&\mathrm{hyperbolic}\\
(\sigma_0,\sigma_+,\sigma_-)=(2,1,0),&\mathrm{parabolic}
\end{cases}.
\end{gathered}
\label{eq:example-parameters}
\end{equation}
\zyxmod{The effective chiral envelopes $v_{1+2}$ are $\figopt{-\sin(8\pi x/L)}$ for the hyperbolic drive and $\figopt{1+\cos(8\pi x/L)}$ for the parabolic drive.
At $s=0$, both examples have the same asymptotic energy-peak positions:
$x_k^{(\mathrm{CEP},X)}=x_k^{(\mathrm{AEP},X)}=\figopt{L/8+k L/4}$, with $X=\mathrm{hype},\mathrm{para}$ \figopt{and
$k= 0,1,2,3$.}}

\begin{figure}[tp]
\centering
\includegraphics[width=\linewidth,height=0.82\textheight,keepaspectratio]
{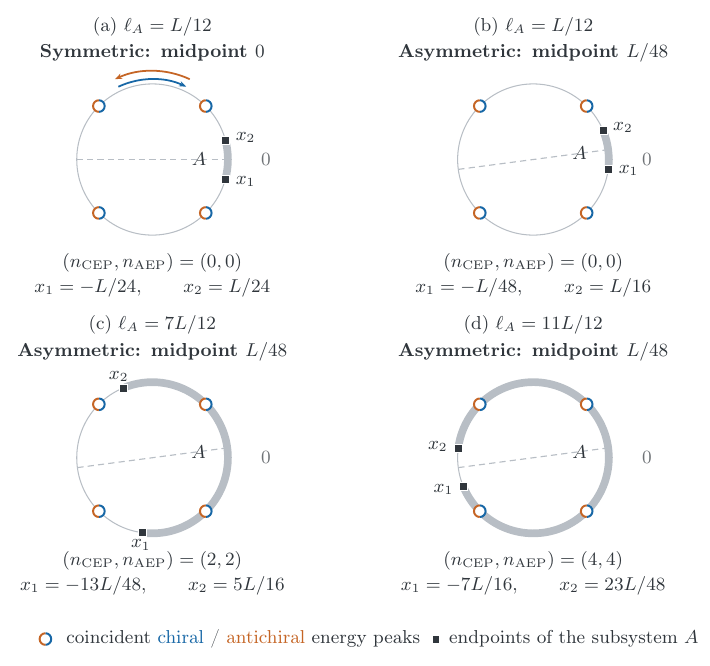}
\caption{
\zyxmod{Subsystem intervals and asymptotic energy peaks at $s=0$.
Panels~(b)--(d) show the asymmetric intervals; panel~(a) shows the symmetric small interval as a special case.
The endpoints are listed in Table~\ref{tab:example-intervals}, and the panel order matches Figures~\ref{fig:H} and~\ref{fig:P}.
Thick gray arcs mark $A$, and black squares mark its endpoints.
Dashed diameters pass through the interval midpoints.
Two-colored circles mark coincident CEPs and AEPs, whose counts are listed below each panel.}}
\label{fig:interval-energy-peaks}
\end{figure}

\begin{figure}[tp]
\centering
\includegraphics[width=\linewidth,height=0.83\textheight,keepaspectratio]
{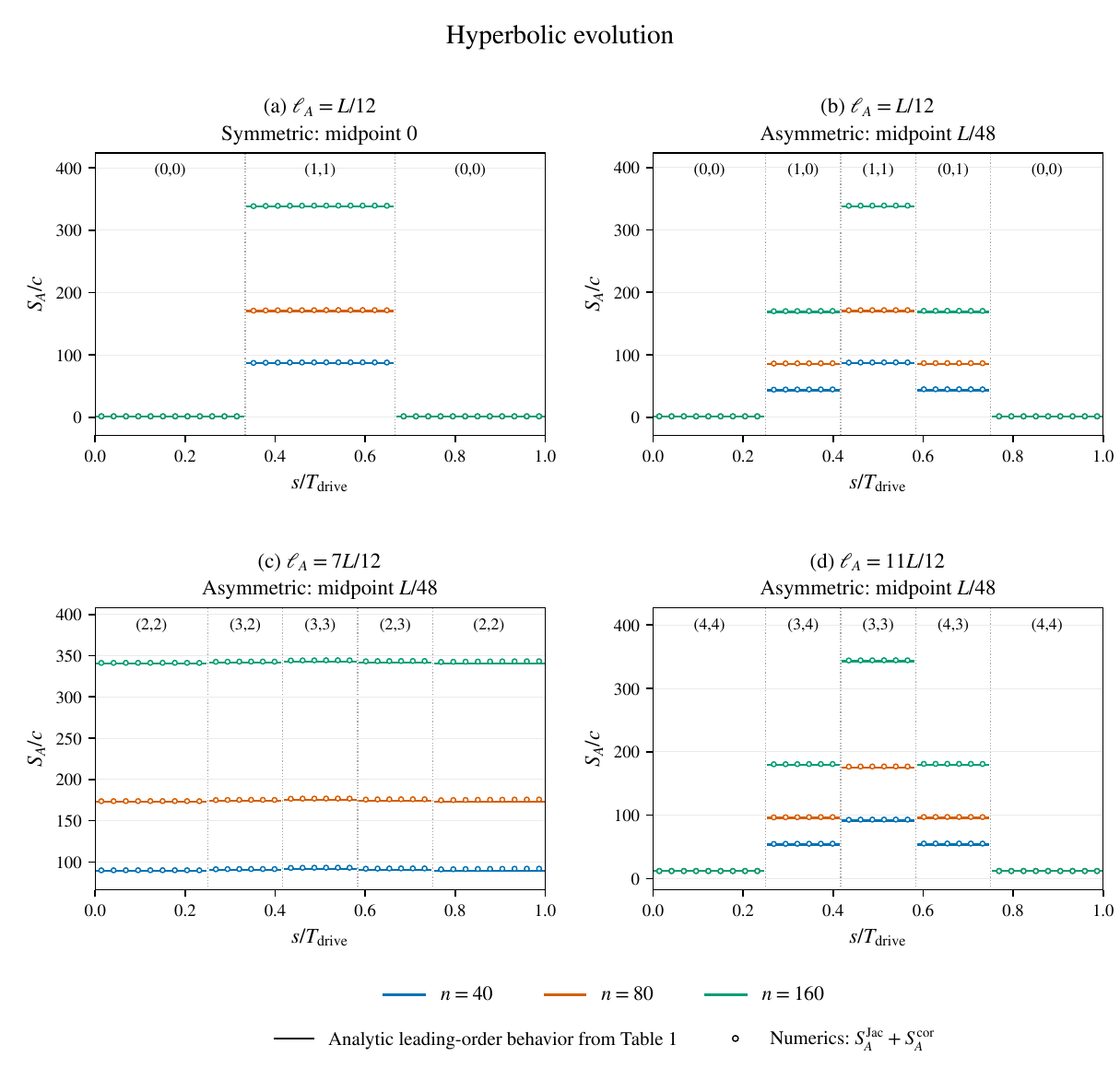}
\caption{
\zyxmod{Entanglement entropy $S_A/c$ for the hyperbolic parameters in~\eqref{eq:example-parameters}.
The asymmetric intervals in panels~(b)--(d) have midpoint \figopt{$L/48$ and lengths $L/12$, $7L/12$, and $11L/12$}, respectively.
Panel~(a) shows the symmetric interval of length $\figopt{L/12}$.
Blue, orange, and green correspond to $n=40$, $80$, and $160$.
Solid lines represent the leading expressions in Table~\ref{tab:late-time-entanglement}; open circles show the \textcolor{black}{exact results} computed from~\eqref{JcsJ} and~\eqref{eq:SAcor}.
Each sector is labeled by $(n_{\mathrm{CEP}},n_{\mathrm{AEP}})$.
Vertical dotted lines mark the asymptotic transition times in~\eqref{eq:asymmetric-sequences} and~\eqref{eq:symmetric-sequences}.
\textcolor{black}{We plot the leading expressions and the exact results at discrete values of $s/T_{\mathrm{drive}}$ and omit windows of half-width $0.005$ in $s/T_{\mathrm{drive}}$ around these crossings.}}}
\label{fig:H}
\end{figure}

\begin{figure}[tp]
\centering
\includegraphics[width=\linewidth,height=0.83\textheight,keepaspectratio]
{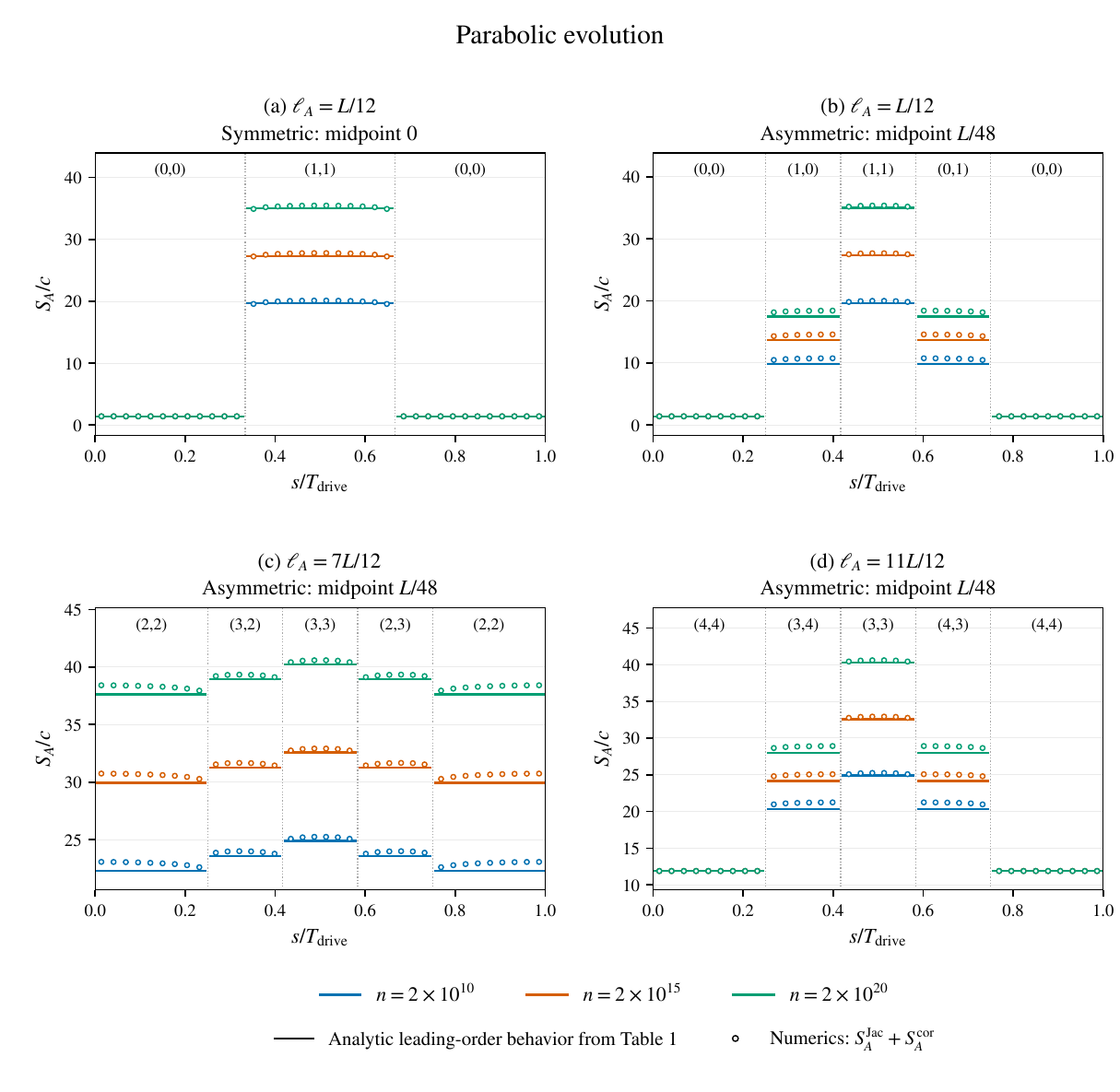}
\caption{
\zyxmod{Entanglement entropy $S_A/c$ for the parabolic parameters in~\eqref{eq:example-parameters}.
Panels~(b)--(d) show the asymmetric intervals, and panel~(a) shows the symmetric small interval.
The interval parameters and plotting conventions are those of Figure~\ref{fig:H}.
The sector sequences and asymptotic transition times follow~\eqref{eq:asymmetric-sequences} and~\eqref{eq:symmetric-sequences}.
Blue, orange, and green correspond to $n=2\times10^{10}$, $2\times10^{15}$, and $2\times10^{20}$.
Solid lines represent the leading expressions in Table~\ref{tab:late-time-entanglement}; open circles show the \textcolor{black}{exact results}.}}
\label{fig:P}
\end{figure}

\zyxmod{The three asymmetric intervals share the midpoint $\figopt{L/48}$ and have lengths \figopt{$L/12$, $7L/12$, and $11L/12$}.
They appear in panels~(b)--(d) of Figures~\ref{fig:H} and~\ref{fig:P}, respectively.
The symmetric interval in panel~(a) has length \figopt{$L/12$} and midpoint $0$.
Table~\ref{tab:example-intervals} lists the endpoints of all four intervals.}
\begin{table}[htbp]
\centering
\begin{tabular}{llll}
\toprule
\zyxmod{Panel}&\zyxmod{\(\ell_A\)}&\zyxmod{Midpoint}&\zyxmod{Endpoints}\\
\midrule
\zyxmod{(b)}&\figopt{\(L/12\)}&\figopt{\(L/48\)}&\figopt{\([-L/48,L/16]\)}\\
\zyxmod{(c)}&\figopt{\(7L/12\)}&\figopt{\(L/48\)}&\figopt{\([-13L/48,5L/16]\)}\\
\zyxmod{(d)}&\figopt{\(11L/12\)}&\figopt{\(L/48\)}&\figopt{\([-7L/16,23L/48]\)}\\
\midrule
\zyxmod{(a)}&\figopt{\(L/12\)}&\zyxmod{\(0\)}&\figopt{\([-L/24,L/24]\)}\\
\bottomrule
\end{tabular}
\caption{
\zyxmod{Endpoints of the three asymmetric intervals and the symmetric small interval.
Panel labels match Figures~\ref{fig:interval-energy-peaks}, \ref{fig:H}, and~\ref{fig:P}.}}
\label{tab:example-intervals}
\end{table}
\zyxmod{Figure~\ref{fig:interval-energy-peaks} shows these intervals relative to the asymptotic energy peaks at $s=0$.} 

\zyxmod{Using the late-time trajectories of the energy peaks in~\eqref{eq:entropy-translated-fixed-points} and the endpoints of subsystem $A$ in Table~\ref{tab:example-intervals}, we obtain the count pair $(n_{\mathrm{CEP}},n_{\mathrm{AEP}})$ throughout a late-time driving cycle.
Each transition occurs when a CEP or AEP crosses an interval endpoint.
For the asymmetric intervals in panels~(b)--(d), this gives the sequences}
\begin{align}
\zyxmod{\ell_A=\figopt{L/12}}&\qquad\zyxmod{(0,0)\xrightarrow{\,1/4\,}(1,0)\xrightarrow{\,5/12\,}(1,1)\xrightarrow{\,7/12\,}(0,1)\xrightarrow{\,3/4\,}(0,0),}\nonumber\\[4pt]
\zyxmod{\textcolor{black}{\ell_A={}}\figopt{7L/12}}&\qquad\zyxmod{(2,2)\xrightarrow{\,1/4\,}(3,2)\xrightarrow{\,5/12\,}(3,3)\xrightarrow{\,7/12\,}(2,3)\xrightarrow{\,3/4\,}(2,2),}\nonumber\\[4pt]
\zyxmod{\textcolor{black}{\ell_A={}}\figopt{11L/12}}&\qquad\zyxmod{(4,4)\xrightarrow{\,1/4\,}(3,4)\xrightarrow{\,5/12\,}(3,3)\xrightarrow{\,7/12\,}(4,3)\xrightarrow{\,3/4\,}(4,4)\textcolor{black}{,}}
\label{eq:asymmetric-sequences}
\end{align}
\textcolor{black}{where the label on each arrow is the crossing time $s/T_{\mathrm{drive}}$.}
\zyxmod{These crossing times are the same for the hyperbolic and parabolic examples.}

\zyxmod{Figures~\ref{fig:H} and~\ref{fig:P} compare the entanglement entropy of the asymmetric intervals in panels~(b)--(d) for the two drives.
At fixed $s$ away from crossings, the growing sectors exhibit linear growth in $n$ for the hyperbolic drive and logarithmic growth for the parabolic drive. For sectors with $1\le n_{\mathrm{CEP}},n_{\mathrm{AEP}}\le q-1$, we refer to the coefficient of the growing term in Table \ref{tab:late-time-entanglement} as the full growth coefficient.}

\zyxmod{For the small asymmetric interval in panel~(b), the entropy approaches the vacuum plateau $S_{\mathrm{vac}}^{(q)}(\ell_A)$ in the $(0,0)$ sector.
The $(1,1)$ sector has the full growth coefficient, while the $(1,0)$ and $(0,1)$ sectors have half this coefficient.}
\zyxmod{The intermediate interval in panel~(c) remains in the sectors $1\leq n_{\mathrm{CEP}},n_{\mathrm{AEP}}\leq3$ throughout the cycle.
All of these sectors therefore share the full growth coefficient, including $(3,2)$ and $(2,3)$.
The thermal terms in Table~\ref{tab:late-time-entanglement} account for the differences between their leading entropy values.}
\zyxmod{For the large asymmetric interval in panel~(d), the entropy approaches the plateau $S_{\mathrm{vac}}^{(q)}(L-\ell_A)+S_{\mathrm{BH}}$ in the $(4,4)$ sector.
The $(3,3)$ sector has the full growth coefficient, whereas $(3,4)$ and $(4,3)$ have half this coefficient.
For these two large mixed sectors, we have checked that the horizon RT branch dominates at the plotted points.}

\zyxmod{In the \((1,0)\), \((0,1)\), \((3,4)\), and \((4,3)\) sectors, the reduced growth coefficient comes from a cancellation within one chirality. Its growing Jacobian and correlator contributions cancel on the dominant RT branch, leaving only the growth from the other chirality.
The cancellation and the branch-selection condition are derived in Appendix~\ref{app:late-time-entropy}.}
%For the smallest and largest asymmetric intervals, these additional stages have the reduced growth coefficient. By contrast, for the two intermediate interval lengths, all stages belong to the interior class and share the same leading growth coefficient despite changes in the peak counts.

\zyxmod{The symmetric interval in panel~(a) has the same length as the asymmetric interval in panel~(b), but its midpoint is $0$.
In this special case, the asymptotic trajectories in~\eqref{eq:entropy-translated-fixed-points} give simultaneous endpoint crossings for the CEPs and AEPs.
The count pair $(n_{\mathrm{CEP}},n_{\mathrm{AEP}})$ then passes through three stages within a late-time driving cycle\textcolor{black}{,}
}
\begin{equation}
\zyxmod{\ell_A=\figopt{L/12}\qquad(0,0)\xrightarrow{\,1/3\,}(1,1)\xrightarrow{\,2/3\,}(0,0)\textcolor{black}{,}}
\label{eq:symmetric-sequences}
\end{equation}
\textcolor{black}{where the arrow labels again denote the crossing times $s/T_{\mathrm{drive}}$.}
\zyxmod{The CEP and AEP counts remain equal, so the entanglement entropy alternates directly between the $(0,0)$ plateau and the $(1,1)$ growing sector.
The plateau value and full growth coefficient match those of the asymmetric small interval in panel~(b).}

\zyxmod{In the hyperbolic case, the discrete points corresponding to the exact results closely follow the leading expression far from the crossing point. In the parabolic case, the exact results show more visible phase dependence and deviate more noticeably from the leading expression. This is consistent with the greater relative importance of the omitted bounded terms (i.e., the "$\dots$" terms in Table \ref{tab:late-time-entanglement}) when the growth is logarithmic. The detailed profile near the crossing time is beyond the scope of the asymptotic expressions in Table \ref{tab:late-time-entanglement}. Therefore, although the peak counting pattern repeats once per driving cycle, the entanglement entropy in the growth sector continues to increase cycle by cycle.}

\subsection{\texorpdfstring{\rev{The smooth drive as a post-selecting projective measurement}}{The smooth drive as a post-selecting projective measurement}}
\label{sec:ancilla}

\begin{figure}[htbp]
\centering
\includegraphics[width=0.88\textwidth]{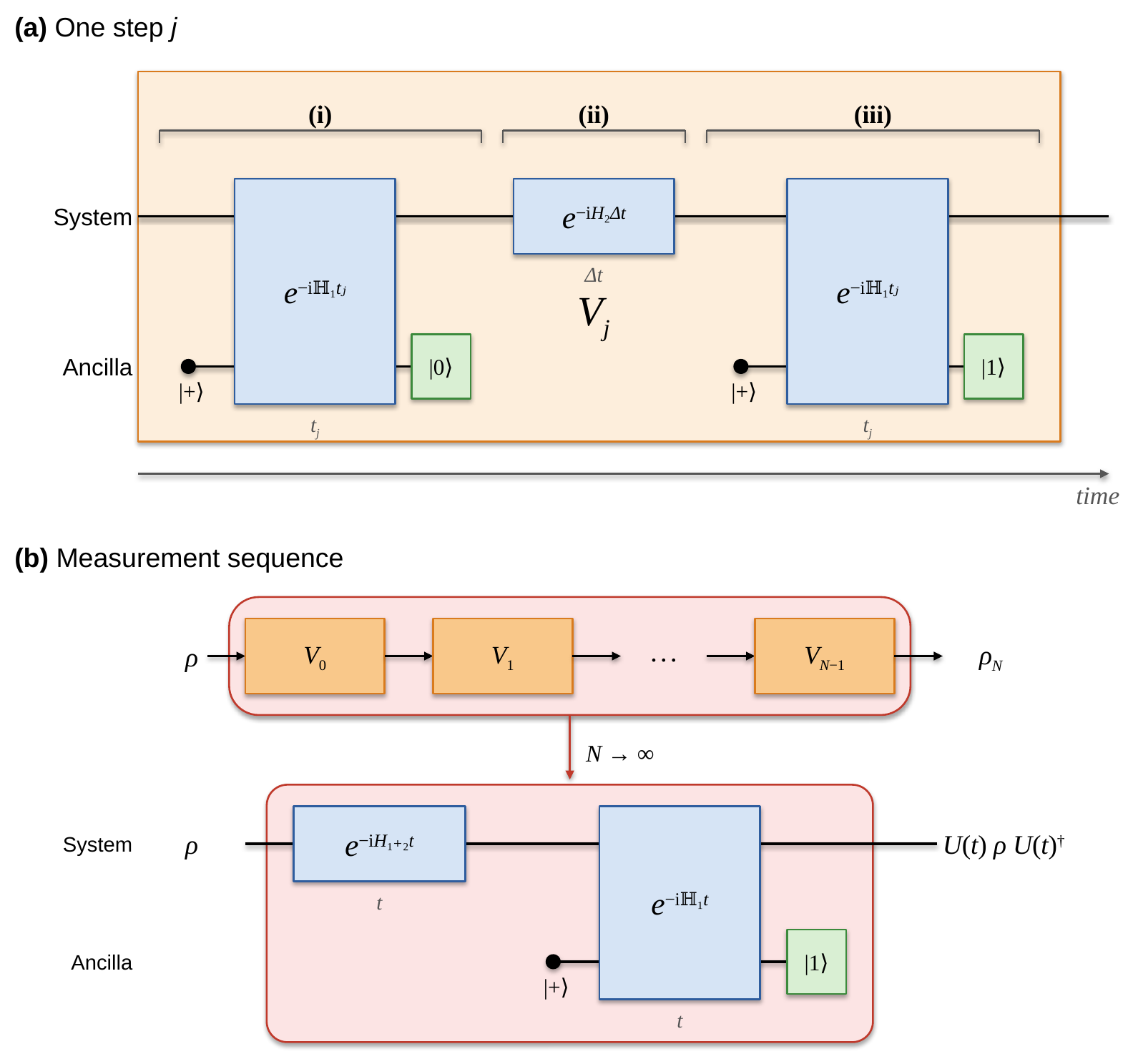}
\caption{\rev{Realization of the drive by post-selecting projective measurements on an ancilla. Blue boxes represent unitary evolutions, green boxes represent post-selected projections of the ancilla, and dots mark the ancilla prepared in $|+\rangle$. (a) The three operations (i)--(iii) of the $j$-th step, which act on the system through $V_j$ in \eqref{eq:Vj}. (b) The measurement sequence $\rho\to V_0\to\cdots\to V_{N-1}\to\rho_N$ (upper), which is replaced for $N\to\infty$ by the evolution with $H_{1+2}$ followed by a single backward transport through the ancilla (lower), as in \eqref{eq:collapse}.}}
\label{fig:ancilla}
\end{figure}

\begin{revblock}
In this \textcolor{black}{section}, we provide an interpretation of the drive as a process in an open system, in the spirit of~\cite{Lapierre:2025zsg,Mao:2025cfl}. Consider a quantum system with two static Hamiltonians $H_1$ and $H_2$, and the drive generated by $H(t)=e^{\mathrm{i}H_1t}H_2e^{-\mathrm{i}H_1t}$ as in \eqref{ourHt}. We show that this drive is obtained when the system evolves with $H_2$ alone and is coupled to a two-level ancilla on which post-selecting projective measurements are performed. All operations on the composite system are unitary evolutions and projections, and the operations induced on the system under consideration are unitary as well. We first describe the construction for general $H_1$ and $H_2$, and then apply it to the CFT drive considered in this paper, where the coupling to the ancilla and the measurements can induce the points of energy accumulation found in Section~\ref{sec:energy}.
\end{revblock}

\begin{revblock}
We divide the interval $[0,t]$ into $N$ short intervals $[t_j,t_j+\Delta t]$ of length $\Delta t=t/N$, where $N$ is a positive integer, $t_j=j\Delta t$, and $j=0,1,\dots,N-1$. We define the time evolution over the $j$-th interval as $e^{-\mathrm{i}H(t_j)\Delta t}$. The time-evolution operator $U(t)$ generated by the drive is recovered as the limit $N\to\infty$ of the product of these short-time evolutions,
\begin{equation}
\label{eq:product}
 U(t)=\lim_{N\to\infty}e^{-\mathrm{i}H(t_{N-1})\Delta t}\cdots e^{-\mathrm{i}H(t_1)\Delta t}\,e^{-\mathrm{i}H(t_0)\Delta t}.
\end{equation}
By \eqref{ourHt}, each factor in \eqref{eq:product} can be written as
\begin{equation}
\label{eq:step}
 e^{-\mathrm{i}H(t_j)\Delta t}=e^{\mathrm{i}H_1t_j}\,e^{-\mathrm{i}H_2\Delta t}\,e^{-\mathrm{i}H_1t_j}.
\end{equation}
That is, the system is transported by $H_1$ for the time $t_j$, evolves with $H_2$ for the time $\Delta t$, and then is transported back. We now propose how to realize this drive effectively in an open system, by implementing the product in \eqref{eq:product} with a finite $N$. The evolution $e^{-\mathrm{i}H_2\Delta t}$ in \eqref{eq:step} is performed by the system itself, while the transports $e^{-\mathrm{i}H_1t_j}$ and $e^{+\mathrm{i}H_1t_j}$ are realized by coupling the system to a two-level ancilla and by post-selecting the outcome of a measurement on the ancilla, as follows.
\end{revblock}

\begin{revblock}
We first show how the transports $e^{-\mathrm{i}H_1t'}$ and $e^{+\mathrm{i}H_1t'}$ for a duration $t'$ are realized by coupling the system to the ancilla and by post-selecting the outcome of a measurement on the ancilla. Let $|a=0,1\rangle$ be the eigenstates of the Pauli operator $\hat\sigma_{\mathrm z}$ of the ancilla, $\hat\sigma_{\mathrm z}|a\rangle=(-1)^a|a\rangle$. Moreover, we define $|+\rangle:=(|0\rangle+|1\rangle)/\sqrt2$. We couple the system and the ancilla through the time-independent Hamiltonian $\mathbb H_1$ defined by
\begin{equation}
\label{eq:HH1}
 \mathbb H_1:=H_1\otimes\hat\sigma_{\mathrm z}.
\end{equation}
Let $\rho$ be a density operator of the system under consideration, and prepare the ancilla in $|+\rangle$. Since $\mathbb H_1$ is diagonal in the basis $|0\rangle,|1\rangle$ of the ancilla, the time evolution of the composite system for the duration $t'$ gives
\begin{equation}
\label{eq:anc-evolution}
 e^{-\mathrm{i}\mathbb H_1t'}\bigl(\rho\otimes|+\rangle\langle+|\bigr)e^{\mathrm{i}\mathbb H_1t'}
 =\frac12\sum_{a,b=0,1}e^{-\mathrm{i}(-1)^aH_1t'}\,\rho\,e^{\mathrm{i}(-1)^bH_1t'}\otimes|a\rangle\langle b|.
\end{equation}
In the diagonal block $a=b=0$ ($a=b=1$), the system is transported by $H_1$ forward (backward) in time, and the off-diagonal blocks $a\neq b$ represent the coherence between the two. A projective measurement of the ancilla in the basis $|0\rangle,|1\rangle$ therefore selects one of the two time directions. The corresponding Kraus operators on the system are
\begin{equation}
\label{eq:kraus}
 K^{(a)}(t'):=\langle a|e^{-\mathrm{i}\mathbb H_1t'}|+\rangle=\frac{e^{-\mathrm{i}(-1)^aH_1t'}}{\sqrt2},\qquad a=0,1,
\end{equation}
and the state of the system after the measurement with the outcome $a$ is
\begin{equation}
\label{eq:post-state}
 \rho\;\mapsto\;\frac{K^{(a)}(t')\,\rho\,K^{(a)}(t')^\dagger}{\operatorname{tr}\bigl(K^{(a)}(t')\,\rho\,K^{(a)}(t')^\dagger\bigr)}
 =e^{-\mathrm{i}(-1)^aH_1t'}\,\rho\,e^{\mathrm{i}(-1)^aH_1t'}.
\end{equation}
Since $K^{(a)}(t')^\dagger K^{(a)}(t')=\tfrac12\mathbf 1$, each outcome occurs with probability $\operatorname{tr}\bigl(K^{(a)}(t')^\dagger K^{(a)}(t')\rho\bigr)=1/2$, irrespective of $\rho$. In~\cite{Mao:2025cfl}, a non-unitary operator, the Euclidean evolution by the Rindler Hamiltonian, was realized in the same way. This required a truncation of the spectrum of the Rindler Hamiltonian to embed the operator into a unitary operator on the composite system. Here, the operators to be realized are unitary, and no such regularization is required.
\end{revblock}

\begin{revblock}
We next realize the factor $e^{-\mathrm{i}H(t_j)\Delta t}$ in \eqref{eq:step}, using the ancilla twice. For a given $j$, we perform the following three operations (see Figure~\ref{fig:ancilla}(a)). (i) The ancilla is prepared in $|+\rangle$, the system and the ancilla are coupled through $\mathbb H_1$ for the duration $t_j$, and the ancilla is projected onto $|0\rangle$. (ii) The system evolves with $H_2$ for the time $\Delta t$. (iii) The ancilla is prepared in $|+\rangle$ again, the system and the ancilla are coupled through $\mathbb H_1$ for the duration $t_j$, and the ancilla is projected onto $|1\rangle$. By \eqref{eq:post-state} with $t'=t_j$, operations (i) and (iii) realize the forward and backward transports in \eqref{eq:step}, respectively. With these outcomes post-selected, operations (i)--(iii) act on the state of the system through the operator
\begin{equation}
\label{eq:Vj}
 V_j:=K^{(1)}(t_j)\,e^{-\mathrm{i}H_2\Delta t}\,K^{(0)}(t_j)=\frac12\,e^{\mathrm{i}H_1t_j}\,e^{-\mathrm{i}H_2\Delta t}\,e^{-\mathrm{i}H_1t_j}=\frac12\,e^{-\mathrm{i}H(t_j)\Delta t},
\end{equation}
where we used \eqref{eq:kraus} and \eqref{eq:step}. Thus, up to the factor $1/2$, operations (i)--(iii) realize the factor $e^{-\mathrm{i}H(t_j)\Delta t}$ in \eqref{eq:step}. Although the system evolves with the time-independent Hamiltonian $H_2$ whenever it is uncoupled from the ancilla, it effectively evolves with the time-dependent Hamiltonian $H(t_j)$ during the $j$-th step. The difference between $H(t_j)$ and $H_2$ is induced entirely by the coupling to the ancilla and the post-selection. In this sense, $H(t_j)$ is the Hamiltonian of the system dressed by the coupling to the ancilla and by the measurements.

The product in \eqref{eq:product} is obtained by performing operations (i)--(iii) successively for $j=0,1,\dots,N-1$. We call this sequence of operations the measurement sequence (see Figure~\ref{fig:ancilla}(b)). Let $\rho$ be the initial state of the system under consideration. After the $N$ steps, the normalized state of the system is
\begin{equation}
\label{eq:rhoN}
 \rho_N:=\frac{V_{N-1}\cdots V_0\,\rho\,V_0^\dagger\cdots V_{N-1}^\dagger}{\operatorname{tr}\bigl(V_{N-1}\cdots V_0\,\rho\,V_0^\dagger\cdots V_{N-1}^\dagger\bigr)}
 =e^{-\mathrm{i}H(t_{N-1})\Delta t}\cdots e^{-\mathrm{i}H(t_0)\Delta t}\,\rho\,e^{\mathrm{i}H(t_0)\Delta t}\cdots e^{\mathrm{i}H(t_{N-1})\Delta t}.
\end{equation}
By \eqref{eq:product}, $\rho_N$ tends to the state $U(t)\rho\,U(t)^\dagger$ of the system under the drive as $N\to\infty$. Since $V_j^\dagger V_j=\tfrac14\mathbf 1$, all the $2N$ projections give the required outcomes with probability $4^{-N}$, irrespective of $\rho$. This probability decreases exponentially as $N$ increases. If one is interested only in the state of the system at the time $t$, this decrease can be avoided, as shown below.
\end{revblock}

\begin{revblock}
If one is interested only in the state of the system at the time $t$, the ancilla need not be used at every step.
\textcolor{black}{By the factorization \eqref{eq:U-factorization-main}, we have
\begin{equation}
\label{eq:collapse}
 U(t)=e^{\mathrm{i}H_1t}e^{-\mathrm{i}H_{1+2}t}.
\end{equation}}
Accordingly, the state $U(t)\rho\,U(t)^\dagger$ is also obtained as follows (see Figure~\ref{fig:ancilla}(b)). The system evolves with the static Hamiltonian $H_{1+2}=H_1+H_2$ for the time $t$. Then the ancilla is prepared in $|+\rangle$, the system and the ancilla are coupled through $\mathbb H_1$ for the duration $t$, and the ancilla is projected onto $|1\rangle$. By \eqref{eq:post-state} with $t'=t$, this last operation realizes the backward transport $e^{\mathrm{i}H_1t}$, and the required outcome occurs with probability $1/2$, irrespective of $\rho$. Thus, the nonequilibrium dynamics generated by the dressed Hamiltonian $H(t)$ can be studied with this simple circuit built from $U(t)=e^{\mathrm{i}H_1t}e^{-\mathrm{i}H_{1+2}t}$.
\end{revblock}

\begin{revblock}
Finally, we apply the measurement sequence to the drive and the initial state considered in this paper, that is, $H_1=\lambda H_{\mathrm{CFT}}$, $H_2$ in \eqref{hmt2}, and the Gibbs state $\rho_0$ of Section~\ref{sec:energy}. For this choice, the dressed Hamiltonian $H(t_j)$ is given by $H_2$ with the translated envelopes \eqref{eq:sl2-time-dependent-envelopes}. We choose the parameters such that
\begin{equation}
\label{eq:anc-parameters}
 \sigma_0^2>\sigma_+^2+\sigma_-^2>(\sigma_0+\lambda)^2,
\end{equation}
so that $H_2$ is elliptic while the drive is hyperbolic (see \eqref{quadra}). Then, $H_1$ leaves $\rho_0$ invariant, and under the quench by $H_2$ alone the energy does not accumulate anywhere (see Section~\ref{sec:energy-static}), whereas under the drive the energy accumulates at the chiral and antichiral energy peaks, and the entanglement entropy grows linearly in time (see sections~\ref{sec:energy-smooth} and~\ref{sec:entropy-smooth}). In the measurement sequence, this accumulation of energy and the linear growth of the entanglement entropy are induced by the coupling to the ancilla and the post-selection. Since an inhomogeneous Hamiltonian of the form \eqref{Ht} describes the CFT on a curved background whose metric is determined by the envelopes~\cite{DubailStephanVitiCalabrese2017,Moosavi2024,Lapierre:2020ftq,Fan:2020orx,Erdmenger:2025chu,Miyata:2024gvr,Bai:2024azk}, the coupling to the ancilla and the post-selection change the static background of $H_2$ into the time-dependent background of the drive, with the envelopes \eqref{eq:sl2-time-dependent-envelopes}.
\end{revblock}

\section{\texorpdfstring{Holographic description of the \rev{drive}}{Holographic description of the drive}}
\label{sec:holography}

\subsection{Dual bulk geometry}
\label{sec:holography-construction}

 We have discussed the entanglement entropy in the Heisenberg picture in the previous section. The time evolution of \rev{$S_A^{\mathrm{cor}}$ in~\eqref{SA}} is captured by a dynamical RT surface in a static BTZ black hole geometry. Switching to the Schrödinger picture, the bulk
spacetime dual to the time-dependent state $U(t)\rho_0 U(t)^\dagger$ becomes time-dependent. As discussed in previous literature \cite{Banados:1998gg,Roberts:2012aq}, we can construct the gravity dual utilizing the expectation value\rev{s} of the \rev{chiral and antichiral stress tensors under the drive}. This is equivalent to rewriting the geometry given by the static BTZ black hole in the $(x^+_{\text{new}},\,x^-_{\text{new}})$ coordinate system in terms of the original $(x,t)$ coordinates. The resulting metric is given by
\begin{align}
 ds^2
 =&\frac{\ell_{\mathrm{AdS}}^2}{r^2-r_0^2}dr^2-\frac{4\pi^2}{L^2}\bigg[\Big(f_{tt,1}r^2-f_{tt,2}\frac{r_0^2}{4}\Big)dt^2-\Big(f_{xx,1}r^2+f_{xx,2}\frac{r_0^2}{4}\Big)dx^2\nonumber\\
 -&\Big(f_{tx,1}r^2+f_{tx,2}\frac{r_0^2}{2}\Big) dtdx\bigg],\label{metricbtz}
\end{align}
with
\begin{alignat}{2}
    f_{tt,1}
    &= v_t\bar v_t
       \frac{\partial x^+_{\text{new}}}{\partial x}
       \frac{\partial x^-_{\text{new}}}{\partial x},
    &\qquad
    f_{tt,2}
    &= 
       \Bigl(
           v_t\frac{\partial x^+_{\text{new}}}{\partial x}
           + \bar v_t\frac{\partial x^-_{\text{new}}}{\partial x}
       \Bigr)^2,
    \nonumber\\[6pt]
    f_{xx,1}
    &= 
       \frac{\partial x^+_{\text{new}}}{\partial x}
       \frac{\partial x^-_{\text{new}}}{\partial x},
    &\qquad
    f_{xx,2}
    &=
       \Bigl(
           \frac{\partial x^+_{\text{new}}}{\partial x}
        -\frac{\partial x^-_{\text{new}}}{\partial x}
       \Bigr)^2,
    \nonumber\\[6pt]
    f_{tx,1}
    &=(v_t-\bar v_t)\frac{\partial x^+_{\text{new}}}{\partial x}\frac{\partial x^-_{\text{new}}}{\partial x},&\qquad f_{tx,2}&=\Bigl( \frac{\partial x^+_{\text{new}}}{\partial x}
        -\frac{\partial x^-_{\text{new}}}{\partial x}\Bigr)
       \Bigl(
           v_t\frac{\partial x^+_{\text{new}}}{\partial x}
           + \bar v_t\frac{\partial x^-_{\text{new}}}{\partial x}
       \Bigr),
\end{alignat}
where $\ell_{\mathrm{AdS}}$ is the AdS radius\rev{, $r$ the radial coordinate of the BTZ geometry,} and $r_0$\rev{${}=\ell_{\mathrm{AdS}}L/\beta$} the black hole horizon radius in $(x^+_{\text{new}},x^{-}_{\text{new}})$ coordinates. Introducing a new radial coordinate
\begin{equation}
\label{eq:bulk-radial-rescaling}
\begin{aligned}
 r'&=r\sqrt{\frac{\partial x^+_{\text{new}}}{\partial x}\frac{\partial x^-_{\text{new}}}{\partial x}},
\end{aligned}
\end{equation}
\rev{we obtain the asymptotic form of the geometry~\eqref{metricbtz} at large $r'$ as} 
\begin{equation}
\label{eq:bulk-boundary-metric}
 ds^2\simeq\frac{\ell_{\mathrm{AdS}}^2dr'^2}{r'^2}
 +\left(\frac{2\pi r'}{L}\right)^2(dx+v_tdt)(dx-\bar v_tdt)\rev{.}
\end{equation}
Notice that the asymptotic boundary metric, up to the Weyl factor $e^{2\omega}$, coincides with the curved-cylinder metric \eqref{curveM3} in the quasiparticle description in Section~\ref{sec:earlytimeEE}, with spatial identification $x\sim x+L$. In these coordinates, the BTZ horizon has the
time-dependent radial profile
\begin{align}
    r'_{\text{horizon}}(t,x)=&r_0 \sqrt{\frac{\partial x^+_{\text{new}}(t,x)}{\partial x}\frac{\partial x^-_{\text{new}}(t,x)}{\partial x}}\nonumber\\[6pt]
    =&r_0 \sqrt{J_{1+2}(t,x-\lambda t)J_{1+2}(t,-x-\lambda t)}\rev{,}\label{rphorizon}
\end{align}
\rev{where the second line follows from $\partial_xx^\pm_{\mathrm{new}}(t,x)=J_{1+2}(t,\pm x-\lambda t)$ shown in Section~\ref{sec:earlytimeEE}.}
\subsection{Deformed horizon}
\zyxmod{From~\eqref{rphorizon}, we determine the time dependence of the horizon
profile from the same Jacobians as the boundary energy density.
As discussed in Section~\ref{sec:energy-smooth}, we can therefore change
the type of horizon evolution by varying $\lambda$ at fixed $H_2$.
For example, when
$\sigma_0^2>\sigma_+^2+\sigma_-^2>(\sigma_0+\lambda)^2$,
we obtain a periodic horizon profile under the quench by $H_2$ alone.
Under the smooth drive, we instead obtain the hyperbolic evolution
studied below.}
\subsubsection{Elliptic evolution}
\label{sec:holography-elliptic}
 When $(\sigma_0+\lambda)^2>\sigma_+^2+\sigma_-^2$\rev{ and $\lambda\ne0$}, \rev{the time evolution of the horizon is determined by the same factors as that of the energy density}. \rev{That is, by~\eqref{rphorizon}, the time dependence of $r'_{\mathrm{horizon}}$ is determined by $J_{1+2}(t,\pm x-\lambda t)$, which also determine that of the energy density, as shown in Section~\ref{sec:energy-smooth}.} \rev{The time evolutions by $H_1$ and by $H_1+H_2$} produce the phases
$e^{-2\pi \mathrm{i}q\lambda t/L}$ and
$e^{-2\pi \mathrm{i}q {\mathcal C} t/L}$\rev{, through $e^{2\pi\mathrm{i}q(\pm x-\lambda t)/L}$ and $\Lambda(t)$ in~\eqref{JE}}, respectively\rev{, where $\mathcal C$ is defined in ~\eqref{mathcalC}}. \rev{Their} periods are
\begin{equation}
\label{eq:horizon-elliptic-periods}
 \rev{T_{\mathrm{drive}}=}\frac{L}{q|\lambda|}
 \qquad\text{and}\qquad
 \rev{T_{1+2}=}\frac{L}{q{\mathcal C}}{,}
\end{equation}
\rev{respectively, as for the energy density in Section~\ref{sec:energy-smooth}.} If \rev{$\mathcal C/|\lambda|$} is rational, \rev{$r'_{\mathrm{horizon}}(t,x)$ is periodic in $t$ with the least common multiple of $T_{\mathrm{drive}}$ and $T_{1+2}$ as a period}. \rev{If $\mathcal C/|\lambda|$ is irrational, which is the case for generic parameters, $r'_{\mathrm{horizon}}(t,x)$ is quasiperiodic in $t$, as is the energy density in Section~\ref{sec:energy-smooth}.}

\begin{figure}[tbp]
 \centering
 \includegraphics[width=0.85\textwidth]{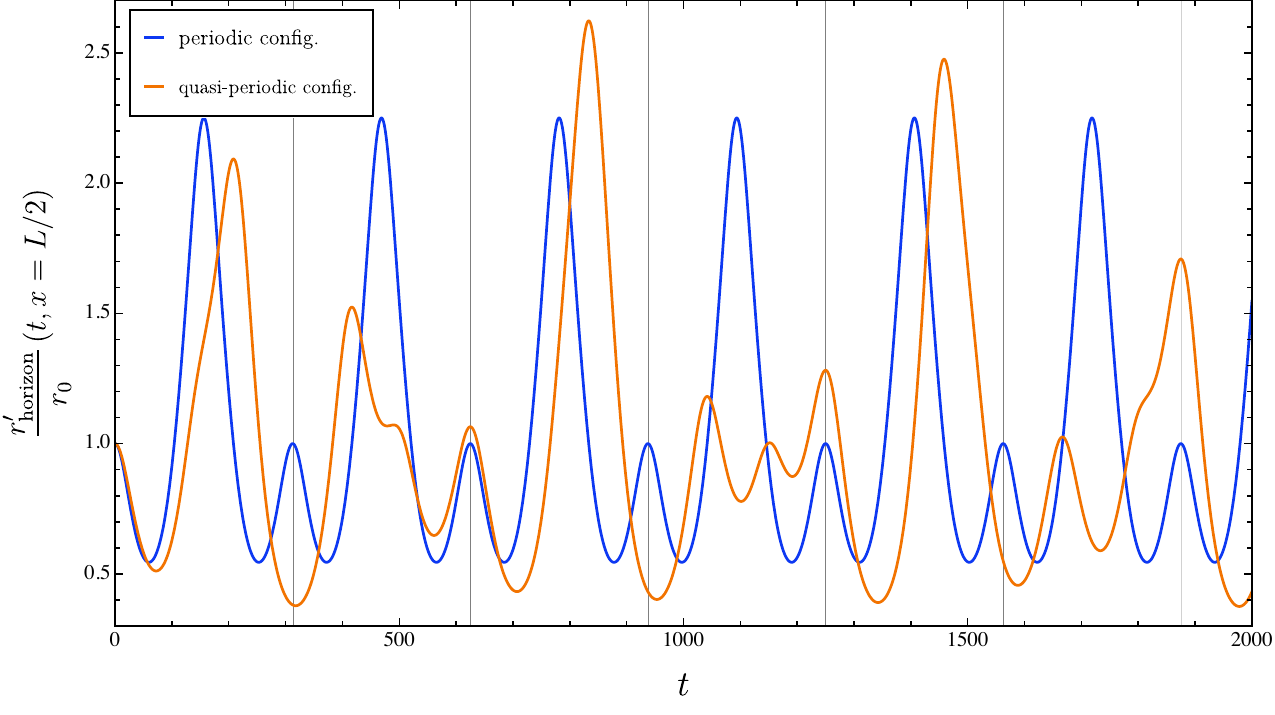}
 \caption{Horizon radius at $x=L/2$ for elliptic smooth drives with $q=4$ and \figopt{$L=1000$}. The parameters $(\lambda,\sigma_0,\sigma_+,\sigma_-)$ are $(8/5,1,-1,0)$ for the blue periodic curve and $(6/5,1,-1,0)$ for the orange quasiperiodic curve. Grey vertical lines mark $t=nT_{\mathrm{com}}$, with $T_{\mathrm{com}}\rev{{}=2T_{\mathrm{drive}}=3T_{1+2}}=\figopt{625/2}$ and $n\geq0$.}
 \label{fig:horizon-elliptic-onepoint}
\end{figure}

\begin{figure}[tbp]
 \centering
 \begin{subfigure}{0.49\textwidth}
  \includegraphics[width=\linewidth]{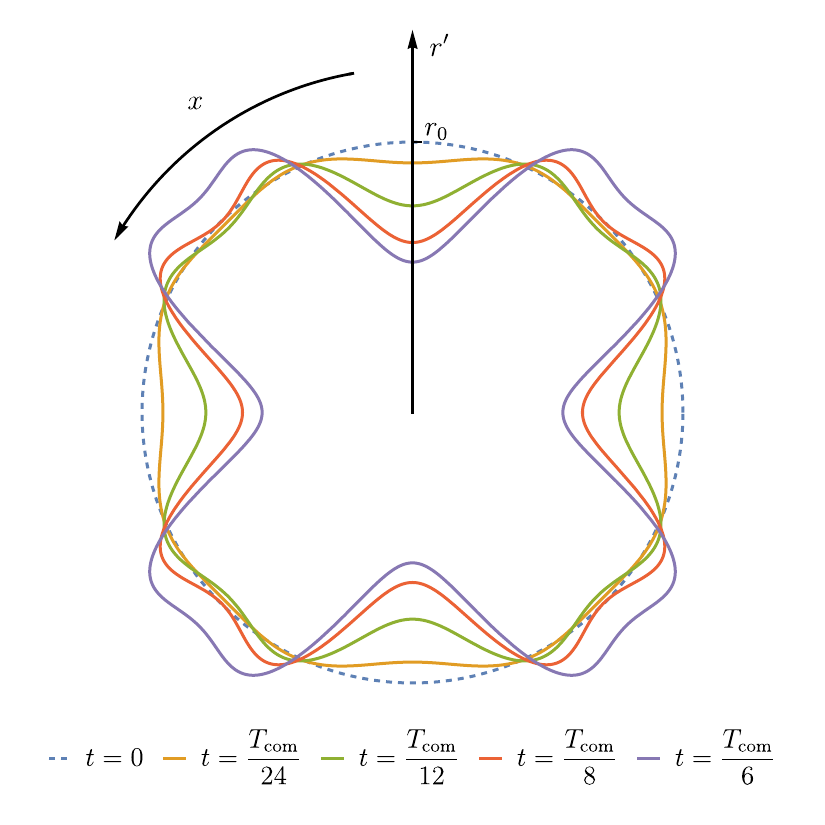}
  \caption{$0\leq t\leq T_{\mathrm{com}}/6$.}
 \end{subfigure}\hfill
 \begin{subfigure}{0.49\textwidth}
  \includegraphics[width=\linewidth]{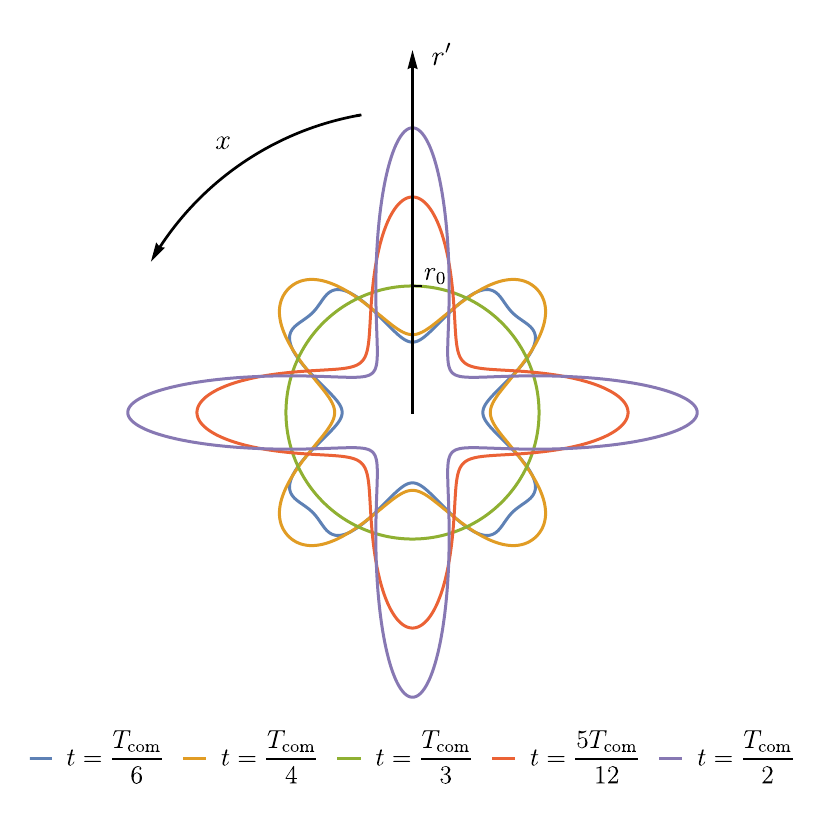}
  \caption{$T_{\mathrm{com}}/6\leq t\leq T_{\mathrm{com}}/2$.}
 \end{subfigure}
 \caption{Horizon profiles during half a cycle of the periodic elliptic example in Figure~\ref{fig:horizon-elliptic-onepoint}: $q=4$, \figopt{$L=1000$}, and $(\lambda,\sigma_0,\sigma_+,\sigma_-)=(8/5,1,-1,0)$. The angular coordinate represents $x$ and the radial coordinate represents \protect\rev{$r'_{\mathrm{horizon}}(t,x)$}. The remaining half-cycle follows by $t\mapsto T_{\mathrm{com}}-t$. The profile at $t=T_{\mathrm{com}}/3$ coincides with the initial circle.}
 \label{fig:horizon-elliptic-profiles}
\end{figure}

 \rev{We compare} these behaviors at $x=L/2$ \rev{ in Figure~\ref{fig:horizon-elliptic-onepoint}}. For the periodic example, \rev{we choose the parameters such that } \figopt{$T_{\mathrm{com}}=625/2$} is twice \rev{$T_{\mathrm{drive}}$} and three times \rev{$T_{1+2}$}. \rev{Since $\sigma_-=0$ and $T_{\mathrm{com}}$ is a common multiple of $T_{\mathrm{drive}}$ and $T_{1+2}$ in this example, }\rev{the} full profile also satisfies \rev{$r'_{\mathrm{horizon}}(t,x)=r'_{\mathrm{horizon}}(T_{\mathrm{com}}-t,x)$}, so \rev{we display} only the first half-cycle \rev{ in Figure~\ref{fig:horizon-elliptic-profiles}}. \rev{Setting $t=0$ in~\eqref{eq:elliptic-shift}, we find that $x^+_{1+2,T_{1+2}}$ is the translation by $\mathrm{sgn}(\sigma_0+\lambda)L/q$. Hence, $J_{1+2}(T_{1+2},x)=\partial_xx^+_{1+2,T_{1+2}}(x)=1$ for all $x$, and, by the second line of~\eqref{rphorizon},} the entire horizon returns to the circle \rev{$r'_{\mathrm{horizon}}=r_0$ at $t=T_{\mathrm{com}}/3=T_{1+2}$}.

\subsubsection{Parabolic evolution}\label{sec:parabolic-evolution}
 \rev{When $(\sigma_0+\lambda)^2=\sigma_+^2+\sigma_-^2$ and $\lambda\ne0$, the chiral and antichiral energy density distributions of the CFT on the asymptotic boundary each form $q$ energy peaks whose heights \textcolor{black}{grow} polynomially in time, as \textcolor{black}{shown} in Section~\ref{sec:energy}. Here, the Jacobian $\partial x^+_{\mathrm{new}}/\partial x$ ($\partial x^-_{\mathrm{new}}/\partial x$) determines the time dependence of the chiral (antichiral) stress tensor.}
%, and also corresponds to the density distributions of left-moving (right-moving) quasiparticles in the quasiparticle picture. 
\rev{At time $t$, the peaks are located} at \textcolor{black}{$x^{(\mathrm{CEP,para})}_{\mathrm{peak},k}(t)$ and $x^{(\mathrm{AEP,para})}_{\mathrm{peak},k}(t)$ in~\eqref{cep1} and~\eqref{AEP1}, respectively.}
\rev{\textcolor{black}{These peaks} asymptotically approach the moving points in~\eqref{eq:parabolic-asymptotic-peak-trajectories}, which move with} constant velocities $\pm \lambda$.

 The evolution pattern of the horizon is jointly determined by the boundary chiral and antichiral stress tensors. When the CEPs are far away from the AEPs,  there are $2q$ horizon peaks, of which $q$ asymptotically tend to the trajectory $\eqref{cep1}$ of CEPs, and the other $q$ tend to the trajectory $\eqref{AEP1}$ of AEPs\rev{. The positions of these horizon peaks are}
\begin{revblock}
\begin{align}
&x^{\mathrm{(horizon\ peak,para})}_{\pm;k}(t)
=\Biggl[\frac{kL}{q}\pm\frac{L}{2\pi q}\arccos\Biggl\{\frac{L^2+2\pi^2q^2(\sigma_0+\lambda)^2t^2}{2\pi qt|\sigma_0+\lambda|\sqrt{L^2+\pi^2q^2(\sigma_0+\lambda)^2t^2}}\nonumber\\
&\hspace{150pt}\times\cos\frac{2\pi qx^{(\mathrm{CEP,para})}_{\mathrm{peak},0}(t)}{L}\Biggr\}\Biggr]\bmod L,\label{zhudianc}
\end{align}
\end{revblock}%
\rev{with $k=0,1,\ldots,q-1$. Here, the two signs enumerate the two solutions in each spatial period. For $t\gg L/(2\pi q|\sigma_0+\lambda|)$, the positions in~\eqref{zhudianc} approach those in~\eqref{cep1} and~\eqref{AEP1} as sets of positions.}
\rev{We obtain the positions in~\eqref{zhudianc} by solving} the equation $\partial_x r'_{\text{horizon}} = 0$ with respect to \rev{$x$}. Substituting \eqref{zhudianc} into \eqref{rphorizon}, \rev{ we obtain the common height of the $2q$ horizon peaks as}
\begin{align}
    r'_{\text{horizon peak}}(t)=\frac{r_0}{\Big|\sin\frac{2\pi q\rev{x^{(\mathrm{CEP,para})}_{\mathrm{peak},0}(t)}}{L}\Big|}.\label{rh'1}
\end{align}
 The above expression must fail as \rev{$x^{(\mathrm{CEP,para})}_{\mathrm{peak},0}$} approaches \rev{$kL/(2q)$, $k=0,1,\ldots,2q-1$}; otherwise, we would obtain an infinite horizon height in a finite amount of time, while the boundary energy \rev{density }is finite. Indeed, \rev{we find two candidate solutions of the equation $\partial_x r'_{\mathrm{horizon}}=0$,}  
\begin{align}
\text{candidate 1:}\quad & 
\begin{aligned}[t]
    \cos\frac{2\pi q \rev{x^{(\mathrm{horizon\ peak,para})}}}{L}
    &= \cos\Bigl(\frac{2\pi q\lambda t}{L}+\theta+\arctan\frac{L}{\pi q t(\sigma_0+\lambda)}\Bigr) \\
    &\quad \times \left(\frac{L^2+2\pi^2 q^2\big(\sigma_0+\lambda\big)^2t^2}{2\pi q t|\sigma_0+\lambda|\sqrt{L^2+\pi^2q^2(\sigma_0+\lambda)^2t^2}}\right),
\end{aligned} \label{zhudian}\\[10pt]
\text{candidate 2:}\quad & 
    \sin\frac{2\pi q \rev{x^{(\mathrm{horizon\ peak,para})}}}{L} = 0,\label{jzzdian}
\end{align}
where \rev{$\theta$ is defined by $\gamma=e^{\mathrm{i}\theta}$ for $\gamma$ in~\eqref{fpp}, and we obtain~\eqref{zhudianc} from the first candidate}. However, \rev{we obtain real solutions of~\eqref{zhudian}} if and only if the absolute value \rev{of} the right-hand side of  \eqref{zhudian} is less than  or equal to 1, or equivalently
\begin{align}
    \left| \sin \left(\frac{2\pi q \rev{x^{(\mathrm{CEP,para})}_{\mathrm{peak},0}(t)}}{L}\right) \right| \geq\frac{1}{ 1+\dfrac{2\pi^2q^2t^2(\sigma_0+\lambda)^2}{L^2} }.\label{rsc}
\end{align}
When the above inequality is \rev{strictly }satisfied, \rev{we obtain} $2q$ horizon peaks \rev{from the first candidate,} as mentioned above. As \rev{$x^{(\mathrm{CEP,para})}_{\mathrm{peak},0}$} approaches \rev{$kL/(2q)$, $k=0,1,\ldots,2q-1$}, which also means that CEPs and AEPs are very close to each other, the inequality will be violated, and \rev{we therefore obtain the horizon peaks from} the second candidate solution \textcolor{black}{ with finite height (see~\eqref{r'h2})}. Pictorially, the $q$ \rev{horizon peaks following the CEPs} and the $q$ \rev{horizon peaks following the AEPs}, after approaching each other, merge into $q$ peaks stationary at $x=kL/q$ or \rev{$x=(2k+1)L/(2q)$, $k=0,\ldots,q-1$}. After a period of time, the above inequality is satisfied again, \rev{and }thus the $q$ peaks split into $2q$ moving peaks characterized by \eqref{zhudianc}. This process occurs \rev{repeatedly}.

 \rev{We determine} \rev{the} time windows $[t_{l,-}, t_{l,+}]$ ($l=1, 2, 3, \dots$) for the second candidate by solving the transcendental equation \rev{given by the equality case of} \eqref{rsc}. There is no exact closed-form solution. Resorting to an asymptotic expansion in the large-$t$ limit, \rev{defined by $l\gg1$, we obtain} the asymptotic boundaries of the time windows as
\begin{equation}
t_{l,\pm} = t_{l,\pm}^{\text{asymp}} + O(l^{-3}),
\end{equation}
where
\begin{align}
t^{\text{asymp}}_{l,\pm} ={}&
\frac{L\big[l\pi-\operatorname{sgn}(\lambda)\theta\big]}
{2\pi q|\lambda|}
-\frac{L\operatorname{sgn}(\lambda)}
{\pi q(\sigma_0+\lambda)
\big[l\pi-\operatorname{sgn}(\lambda)\theta\big]}
\nonumber\\[4pt]
&\quad\pm
\frac{L|\lambda|}
{\pi q(\sigma_0+\lambda)^2
\big[l\pi-\operatorname{sgn}(\lambda)\theta\big]^2}.
\end{align}
The time windows shrink at a rate of $l^{-2}$ as time increases.  In the windows $(t\in[t_{l,-},t_{l,+}])$, \rev{we obtain the height of the horizon peak from~\eqref{jzzdian} as}
\begin{align}
    r'_{\text{horizon peak}}(t)=&
    \frac{r_0L^2}{
    \begin{aligned}
    &L^2+2\pi^2q^2t^2(\sigma_0+\lambda)^2-
    2\pi qt|\sigma_0+\lambda|
    \sqrt{L^2+\pi^2q^2t^2(\sigma_0+\lambda)^2}
    \bigg|
    \cos\frac{2\pi q \rev{x^{(\mathrm{CEP,para})}_{\mathrm{peak},0}(t)}}{L}\bigg|
\end{aligned}
}.\label{r'h2}
\end{align}
The horizon varies continuously with time: \rev{we find that~\eqref{rh'1} and~\eqref{r'h2} take the same value at the endpoints, namely}
\begin{align}
r'_{\mathrm{horizon\,peak}}(t_{l,\pm})
=
r_0\left[
1+\frac{2\pi^2q^2t_{l,\pm}^{\,2}(\sigma_0+\lambda)^2}{L^2}
\right].\label{eq:para-boundary-height}
\end{align}

 \rev{The CEPs and AEPs in the window meet when $x^{(\mathrm{CEP,para})}_{\mathrm{peak},0}=kL/(2q)$, $k=0,\ldots,2q-1$. In particular, at these times, the factor $\bigl|\cos\bigl(2\pi qx^{(\mathrm{CEP,para})}_{\mathrm{peak},0}(t)/L\bigr)\bigr|$ in~\eqref{r'h2} takes its maximum value $1$, and we obtain}
\begin{align}
r'_{\text{horizon peak}}\rev{(t)}
=&
r_0\left[
\sqrt{1+\frac{\pi^2q^2t^2(\sigma_0+\lambda)^2}{L^2}}
+\frac{\pi qt|\sigma_0+\lambda|}{L}
\right]^2\nonumber\\
\approx& r_0\frac{4\pi^2 q^2 t^2(\sigma_0+\lambda)^2}{L^2}\rev{\qquad\Bigl(\text{for }t\gg\frac{L}{2\pi q|\sigma_0+\lambda|}\Bigr).}\label{eq:para-coincidence-height}
\end{align}

\begin{figure}[tbp]
\centering
\includegraphics[width=\textwidth]{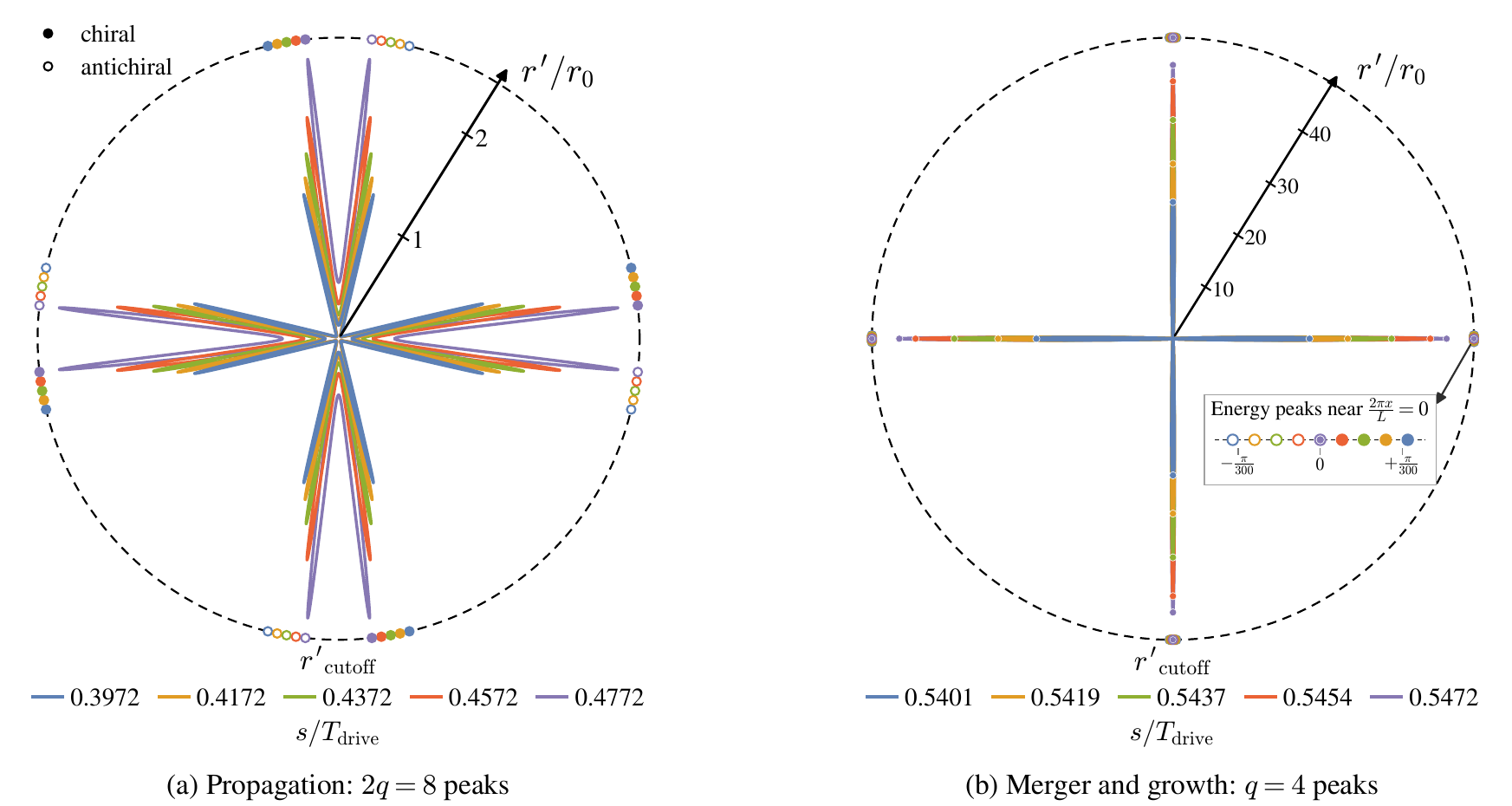}
\caption{Dynamics of the horizon within a driving cycle for the parabolic smooth drive. The parameters are $q=4$, \figopt{$L=1000$}, and $(\lambda,\sigma_0,\sigma_+,\sigma_-)=\figopt{(-2\pi,1+2\pi,1,0)}$ as in Figure \ref{fig:floquet-parabolic-chiral-energy}. 
\figopt{ The colors indicate $s/T_{\mathrm{drive}}$ at $t=nT_{\mathrm{drive}}+s$, with $n=6$ and $T_{\mathrm{drive}}=\zyxmod{125/\pi}$.}
\figopt{(a) Eight horizon peaks propagate in two groups of four moving in opposite directions. (b) Four stationary peaks at $x=kL/q$ ($k=0,1,2,3$) grow from $22.4r_0$ at the onset of merger to $44.8r_0$ when the chiral and antichiral energy peaks coincide. Dots on the profiles mark the horizon maxima.}
\figopt{The dashed circle represents the radial cutoff. For display, we choose its radius $r'_{\mathrm{cutoff}}$ separately for each panel and keep it fixed across the five snapshots. The radial axes give the peak heights in units of $r_0$ in both panels.}
\figopt{Filled and open markers on the circle give} the exact chiral and antichiral energy-density peak positions, respectively, with colors matching the horizon at the same time. \figopt{The inset shows these positions near $0$.}
All curves are computed from the exact Jacobians in~\eqref{rphorizon}.}
\label{fig:horizon-parabolic}
\end{figure}

 \rev{From the above results, we have established} the late-time horizon dynamics within a single evolutionary cycle, $t = n T_{\text{drive}} + s$ ($n \gg 1$, $0 \leq s < T_{\text{drive}}$)\rev{. We call the time intervals in which~\eqref{rsc} is strictly satisfied the splitting phases, and the time windows $[t_{l,-},t_{l,+}]$ the merger phases. We can characterize these dynamics by an alternating sequence of splitting and merger phases}. We illustrate the propagation and merger for an example in Figure~\ref{fig:horizon-parabolic}. Starting in the splitting phase, the horizon profile features $2q$ equal-height peaks described by \rev{\eqref{rh'1}. Elsewhere, the horizon profile is suppressed toward zero, since both factors $J_{1+2}$ in~\eqref{rphorizon} decay in time as $t^{-2}$ away from the energy peaks, as shown in Section~\ref{sec:energy}}. Closely tracking the chiral and antichiral energy peaks of the \rev{CFT on the asymptotic boundary}, these counter-propagating peaks travel \rev{with asymptotic} velocities $\pm\lambda$ until colliding at $x = kL/q$ \rev{or $x=(2k+1)L/(2q)$, with $k=0,\ldots,q-1$}. Their collision initiates the merger phase, coalescing the $2q$ moving peaks into $q$ spatially stationary peaks governed by \rev{\eqref{r'h2}}. \rev{This merger phase, $t_{l,-}\leq t\leq t_{l,+}$, lasts only an $O(n^{-2})$ interval, but it triggers a sharp transient surge of the peak height. To leading order in $n$, we obtain from~\eqref{eq:para-boundary-height} and~\eqref{eq:para-coincidence-height} the peak heights $2r_0\pi^2q^2(nT_{\mathrm{drive}})^2(\sigma_0+\lambda)^2/L^2$ at $t=t_{l,-}$ and $4r_0\pi^2q^2(nT_{\mathrm{drive}})^2(\sigma_0+\lambda)^2/L^2$ when the CEPs and AEPs meet, respectively. Hence, the peak height doubles in the merger phase and then relaxes back to the same leading height at $t=t_{l,+}$.} Exiting the merger \rev{phase}, the stationary peaks split and resume counter-propagation.  A second brief merger occurs at the other set of positions, $x=(2k+1)L/(2q)$ (or $x=kL/q$), after which the peaks split once more. At the end of the cycle,  the peaks return \rev{asymptotically }to their initial spatial configuration\rev{, since the set of the moving points in~\eqref{eq:parabolic-asymptotic-peak-trajectories} returns to itself after one period, as shown in Section~\ref{sec:entropy-smooth}}.

\subsubsection{Hyperbolic evolution}
\label{sec:hyperbolic-evolution}
 \rev{When $(\sigma_0+\lambda)^2<\sigma_+^2+\sigma_-^2$ and $\lambda\neq0$, the chiral and antichiral energy density distributions of the CFT on the asymptotic boundary each form $q$ energy peaks whose heights \textcolor{black}{grow} exponentially in time, as \textcolor{black}{shown} in Section~\ref{sec:energy}. Here, the Jacobian $\partial x^+_{\mathrm{new}}/\partial x$ ($\partial x^-_{\mathrm{new}}/\partial x$) determines the time dependence of the chiral (antichiral) stress tensor. At time $t$, the peaks are located at} \textcolor{black}{$x^{(\mathrm{CEP,hype})}_{\mathrm{peak},k}(t)$ and $x^{(\mathrm{AEP,hype})}_{\mathrm{peak},k}(t)$ in~\eqref{eq:hyp-cep} and~\eqref{eq:hyp-aep}, respectively.}
\rev{\textcolor{black}{These peaks} asymptotically approach the moving points in~\eqref{eq:chiral-hyperbolic-peak-trajectory} and~\eqref{eq:antichiral-hyperbolic-peak-trajectory}, which move with constant velocities $\pm\lambda$.}

 \rev{The time evolution} of the horizon is jointly determined by the boundary chiral and antichiral stress tensors. When the chiral energy peaks (CEPs) are far away from the antichiral energy peaks (AEPs), there are $2q$ horizon peaks, of which $q$ asymptotically approach the trajectories of CEPs and the other $q$ approach those of AEPs. \rev{The positions of these horizon peaks} are
\begin{revblock}
\begin{align}
&x^{\mathrm{horizon\ peak,hype}}_{\pm;k}(t)
=\Biggl[\frac{kL}{q}\pm\frac{L}{2\pi q}\arccos\Biggl\{\cos\frac{2\pi qx^{(\mathrm{CEP,hype})}_{\mathrm{peak},0}(t)}{L}\nonumber\\
&\qquad\times\biggl[1-\frac{\mathcal C^4}{\bigl\{(\sigma_+^2+\sigma_-^2)\cosh(2\pi q\mathcal Ct/L)-(\sigma_0+\lambda)^2\bigr\}^2}\biggr]^{-1/2}\Biggr\}\Biggr]\bmod L,\label{eq:hyp-moving-peaks}
\end{align}
\end{revblock}%
with $k=0,1,\ldots,q-1$. Here\rev{,} the two signs enumerate the two solutions in each spatial period\rev{. For $t\gg L/(2\pi q\mathcal C)$, the positions in~\eqref{eq:hyp-moving-peaks} approach those in~\eqref{eq:hyp-cep} and~\eqref{eq:hyp-aep} as sets of positions, except near the times at which the CEPs and AEPs meet.}
\rev{We obtain the positions in~\eqref{eq:hyp-moving-peaks}} by solving $\partial_xr'_{\mathrm{horizon}}=0$ with respect to $x$. Substituting \eqref{eq:hyp-moving-peaks} into the horizon profile\rev{~\eqref{rphorizon}}, \rev{we obtain the common height of the $2q$ horizon peaks as}
\begin{revblock}
\begin{equation}
\label{eq:hyp-moving-height}
r'_{\mathrm{horizon\ peak}}(t)=\frac{r_0}{\Bigl|\sin\dfrac{2\pi qx^{(\mathrm{CEP,hype})}_{\mathrm{peak},0}(t)}{L}\Bigr|}.
\end{equation}
\end{revblock}%

 The above expression must cease to apply as \rev{$x^{(\mathrm{CEP,hype})}_{\mathrm{peak},0}$} approaches $kL/(2q)$, \rev{where }$k=0,1,\ldots,2q-1$; otherwise, \rev{we would erroneously obtain} an infinite horizon height at a finite time, whereas the exact profile remains finite. Indeed, \rev{we find two candidate solutions of the equation $\partial_xr'_{\mathrm{horizon}}=0$} \textcolor{black}{as}
\begin{revblock}
\begin{align}
&\text{candidate 1:}\quad
\cos\frac{2\pi qx^{\mathrm{horizon\ peak,hype}}}{L}
=\cos\frac{2\pi qx^{(\mathrm{CEP,hype})}_{\mathrm{peak},0}(t)}{L}\nonumber\\
&\hspace{80pt}\times\biggl[1-\frac{\mathcal C^4}{\bigl\{(\sigma_+^2+\sigma_-^2)\cosh(2\pi q\mathcal Ct/L)-(\sigma_0+\lambda)^2\bigr\}^2}\biggr]^{-1/2},\label{eq:hyp-candidate-one}\\[4pt]
&\text{candidate 2:}\quad
\sin\frac{2\pi qx^{\mathrm{horizon\ peak,hype}}}{L}=0.\label{eq:hyp-candidate-two}
\end{align}
\end{revblock}%
\rev{We obtain~\eqref{eq:hyp-moving-peaks} from the first candidate.} However, \rev{we obtain real solutions of~\eqref{eq:hyp-candidate-one}} if and only if the absolute value of its right-hand side does not exceed unity, or equivalently,
\begin{revblock}
\begin{equation}
\label{eq:hyp-splitting-condition}
\left|\sin\frac{2\pi qx^{(\mathrm{CEP,hype})}_{\mathrm{peak},0}(t)}{L}\right|
\geq\frac{\mathcal C^2}{(\sigma_+^2+\sigma_-^2)\cosh(2\pi q\mathcal Ct/L)-(\sigma_0+\lambda)^2}.
\end{equation}
\end{revblock}%
When this inequality is \rev{strictly satisfied, we obtain} $2q$ distinct horizon peaks \rev{from the first candidate,} as mentioned above. \rev{When~\eqref{eq:hyp-splitting-condition} holds with equality}, these peaks merge pairwise into $q$ peaks. As \rev{$x^{(\mathrm{CEP,hype})}_{\mathrm{peak},0}$} approaches $kL/(2q)$, which also means that CEPs and AEPs are very close to each other, the inequality is violated, and \rev{we therefore obtain the horizon peaks from} the second candidate solution \textcolor{black}{ with finite height}. \rev{The} two families of $q$ moving horizon peaks, after approaching each other, merge into $q$ peaks stationary at $x=kL/q$ or $x=(2k+1)L/(2q)$, \rev{where }$k=0,\ldots,q-1$. After a period of time, the inequality is satisfied again, and the $q$ peaks split into $2q$ moving peaks characterized by \eqref{eq:hyp-moving-peaks}. This process repeats throughout the evolution.

 \rev{We determine the} time windows $[t_{l,-},t_{l,+}]$ for the second candidate by solving the transcendental equation \rev{given by} equality in \eqref{eq:hyp-splitting-condition}. Although the endpoints are not generally available in closed form, \rev{using an asymptotic expansion in the large-$t$ limit, we obtain}
\begin{revblock}
\begin{equation}
\label{eq:hyp-window-error}
t_{l,\pm}=t_{l,\pm}^{\mathrm{asymp}}
+O\!\left(\frac{L}{|\lambda|}e^{-2l\pi\mathcal C/|\lambda|}\right),
\end{equation}
\end{revblock}%
where
\begin{revblock}
\begin{align}
t_{l,\pm}^{\mathrm{asymp}}
={}&\frac{L}{2\pi q|\lambda|}\bigl[l\pi-\operatorname{sgn}(\lambda)\theta_{\mathrm u}\bigr]
+\frac{L}{\pi q|\lambda|(\sigma_+^2+\sigma_-^2)}\bigl[-\operatorname{sgn}(\lambda)(\sigma_0+\lambda)\mathcal C\pm\mathcal C^2\bigr]\nonumber\\
&\times\exp\Bigl[-\frac{\mathcal C}{|\lambda|}\bigl(l\pi-\operatorname{sgn}(\lambda)\theta_{\mathrm u}\bigr)\Bigr].\label{eq:hyp-window-asymptotics}
\end{align}
\end{revblock}%
Here\rev{,} $l$ is a sufficiently large positive integer labeling the successive late-time windows, and $-$ and $+$ denote the earlier and later endpoints for either sign of $\lambda$. The time windows shrink exponentially as time increases, rather than at the polynomial rate found in the parabolic case. Within the $l$-th window, the stationary peaks lie at $x=kL/q$ for even $l$ and at $x=(2k+1)L/(2q)$ for odd $l$.

 In the windows $t\in[t_{l,-},t_{l,+}]$, \rev{we obtain the height of the horizon peak from~\eqref{eq:hyp-candidate-two} as}
\begin{revblock}
\begin{align}
&r'_{\mathrm{horizon\ peak}}(t)
=r_0\mathcal C^2\Biggl\{(\sigma_+^2+\sigma_-^2)\cosh\frac{2\pi q\mathcal Ct}{L}-(\sigma_0+\lambda)^2\nonumber\\
&\qquad-\Biggl[\Bigl((\sigma_+^2+\sigma_-^2)\cosh\frac{2\pi q\mathcal Ct}{L}-(\sigma_0+\lambda)^2\Bigr)^2-\mathcal C^4\Biggr]^{1/2}\nonumber\\
&\hspace{180pt}\times\Bigl|\cos\frac{2\pi qx^{(\mathrm{CEP,hype})}_{\mathrm{peak},0}(t)}{L}\Bigr|\Biggr\}^{-1}.\label{eq:hyp-merged-height}
\end{align}
\end{revblock}%
The horizon varies continuously with time: \rev{we find that~\eqref{eq:hyp-moving-height} and~\eqref{eq:hyp-merged-height} take the same value at the endpoints, namely}
\begin{revblock}
\begin{equation}
\label{eq:hyp-boundary-height}
r'_{\mathrm{horizon\ peak}}(t_{l,\pm})
=r_0\frac{(\sigma_+^2+\sigma_-^2)\cosh(2\pi q\mathcal Ct_{l,\pm}/L)-(\sigma_0+\lambda)^2}{\mathcal C^2}.
\end{equation}
\end{revblock}%

 \rev{The CEPs and AEPs in the window meet when $x^{(\mathrm{CEP,hype})}_{\mathrm{peak},0}=kL/(2q)$, where $k=0,\ldots,2q-1$. In particular, at these times, the factor $\bigl|\cos\bigl(2\pi qx^{(\mathrm{CEP,hype})}_{\mathrm{peak},0}(t)/L\bigr)\bigr|$ in~\eqref{eq:hyp-merged-height} takes its maximum value $1$, and we obtain}
\begin{revblock}
\begin{align}
r'_{\mathrm{horizon\ peak}}(t)
={}&\frac{r_0}{\mathcal C^2}\Biggl\{(\sigma_+^2+\sigma_-^2)\cosh\frac{2\pi q\mathcal Ct}{L}-(\sigma_0+\lambda)^2\nonumber\\
&+\Biggl[\Bigl((\sigma_+^2+\sigma_-^2)\cosh\frac{2\pi q\mathcal Ct}{L}-(\sigma_0+\lambda)^2\Bigr)^2-\mathcal C^4\Biggr]^{1/2}\Biggr\}\nonumber\\
\simeq{}&\frac{r_0(\sigma_+^2+\sigma_-^2)}{\mathcal C^2}\exp\frac{2\pi q\mathcal Ct}{L}\qquad\Bigl(\text{for }t\gg\frac{L}{2\pi q\mathcal C}\Bigr).\label{eq:hyp-coincidence-height}
\end{align}
\end{revblock}%
\rev{To leading order at late times, this coincidence value gives the maximum of the horizon peak height in the window. However, the exact maximum in time occurs slightly after the CEPs and AEPs meet.}

\begin{figure}[tbp]
\centering
\includegraphics[width=\textwidth]{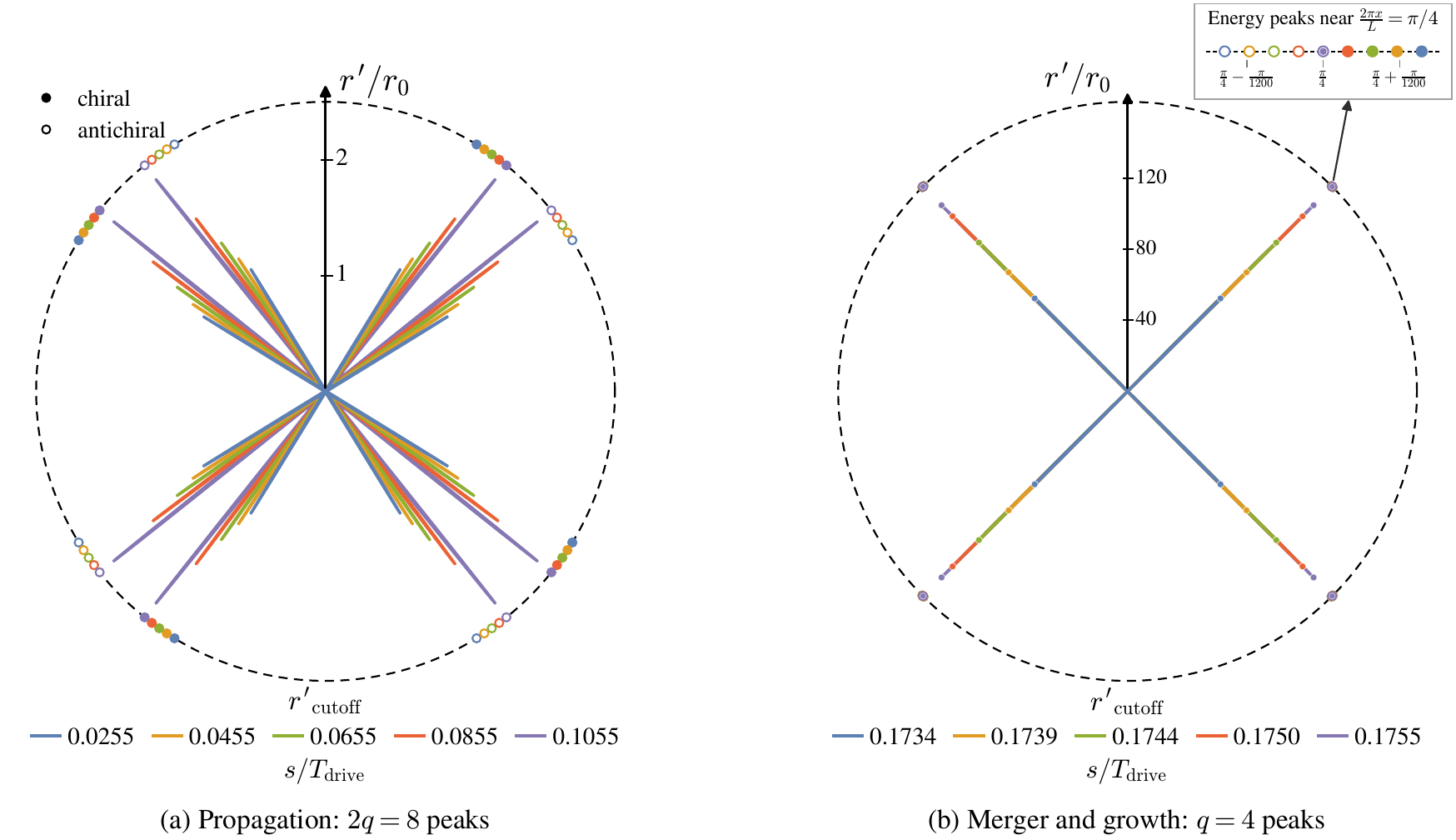}
\caption{Dynamics of the horizon within a driving cycle for the hyperbolic smooth drive. The parameters are $q=4$, \figopt{$L=1000$}, and $(\lambda,\sigma_0,\sigma_+,\sigma_-)=(-2\pi,1+2\pi,1,3/5)$, as in Figure~\ref{fig:floquet-hyperbolic-chiral-energy}.
\figopt{We measure the angle $2\pi x/L$ counterclockwise from the right. The colors indicate $s/T_{\mathrm{drive}}$ at $t=nT_{\mathrm{drive}}+s$, with $n=6$ and $T_{\mathrm{drive}}=\zyxmod{125/\pi}$.}
\figopt{(a) Eight horizon peaks propagate before merger. (b) Four stationary peaks at $x=(2k+1)L/(2q)$ ($k=0,1,2,3$) grow from $74r_0$ at the onset of merger to $148r_0$ when the chiral and antichiral energy peaks coincide. Dots on the profiles mark the horizon maxima.}
\figopt{The dashed circle represents the radial cutoff. We choose a fixed radius $r'_{\mathrm{cutoff}}$ for the five snapshots in each panel, with different radii in (a) and (b). The radial axes give the peak heights in units of $r_0$ in both panels.}
\figopt{Filled and open markers on the circle give} the exact chiral and antichiral energy-density peak positions, respectively, with colors matching the horizon at the same time. \figopt{The inset shows these positions near $\frac{2\pi x}{L}=\pi/4$.}
All curves are computed from the exact Jacobians in~\eqref{rphorizon}.}
\label{fig:horizon-hyperbolic}
\end{figure}

 \rev{From the above results, we have established} the late-time horizon dynamics within a single evolutionary cycle, $t=nT_{\mathrm{drive}}+s$ ($n\gg1$, $0\leq s<T_{\mathrm{drive}}$), with $T_{\mathrm{drive}}=L/(q|\lambda|)$\rev{. We call the time intervals in which~\eqref{eq:hyp-splitting-condition} is strictly satisfied the splitting phases, and the time windows $[t_{l,-},t_{l,+}]$ the merger phases. We can characterize these dynamics by an alternating sequence of splitting and merger phases}. We illustrate the propagation and merger for an example in Figure~\ref{fig:horizon-hyperbolic}. Starting in the splitting phase, the horizon profile features $2q$ equal-height peaks described by~\eqref{eq:hyp-moving-height}\rev{. Away from the peak trajectories, the horizon profile is suppressed toward zero, since both factors $J_{1+2}$ in~\eqref{rphorizon} decay exponentially in time there, as shown in Section~\ref{sec:energy}}. Closely tracking the chiral and antichiral energy peaks of the \rev{CFT on the asymptotic boundary}, these counter-propagating peaks travel with asymptotic velocities $\pm\lambda$ until merging at $x=kL/q$ \rev{or $x=(2k+1)L/(2q)$, with $k=0,\ldots,q-1$}. This \rev{merging }initiates the merger phase, coalescing the $2q$ moving peaks into $q$ spatially stationary peaks governed by~\eqref{eq:hyp-merged-height}. 
\rev{This merger phase, $t_{l,-}\leq t\leq t_{l,+}$, lasts only an interval $t_{l,+}-t_{l,-}$ of order $(L/|\lambda|)\exp(-2\pi n\mathcal C/|\lambda|)$, but it triggers a sharp transient surge of the peak height. To leading order, the peak height doubles from its value in~\eqref{eq:hyp-boundary-height} at $t=t_{l,-}$ to the coincidence value in~\eqref{eq:hyp-coincidence-height}, before relaxing back to the same leading height at $t=t_{l,+}$.} \rev{After the merger phase}, the stationary peaks split and resume counter-propagation. A second brief merger occurs at the other set of positions, $x=(2k+1)L/(2q)$ (or $x=kL/q$), after which the peaks split once more. Unlike in the parabolic case, the later \rev{peak} remains higher than the earlier one by the asymptotic factor \rev{$\exp(\pi\mathcal C/|\lambda|)$.}
At the end of the cycle, the peaks return asymptotically to their initial spatial configuration\rev{, since the set of the moving points in~\eqref{eq:chiral-hyperbolic-peak-trajectory} and~\eqref{eq:antichiral-hyperbolic-peak-trajectory} returns to itself after one period, as shown in Section~\ref{sec:entropy-smooth}}. The heights of corresponding \rev{peaks} in successive cycles, however, increase by the factor \rev{$\exp(2\pi\mathcal C/|\lambda|)$,}
while their merger \rev{phases} narrow by its inverse.

\section{\texorpdfstring{\rev{Discussions and future directions}}{Discussions and future directions}}
\label{sec:discussion}
In this section, we discuss the results obtained in this paper.

\paragraph*{\zyxmod{Evolution within a driving cycle.}} The exact solution at all times shows how the entanglement entropy changes within each driving cycle. As shown in Section~\ref{sec:entropy-smooth}, for $q\ge2$ and an interval of length $\ell_A<L/q$, the entanglement entropy can alternate within each driving cycle between the vacuum value $\Svac(\ell_A)$ in~\eqref{Svacq} and the growing forms in Table~\ref{tab:late-time-entanglement}, as the energy peaks traverse the interval.  \zyxmod{On the other hand, the propagation of energy peaks compels us to revisit Floquet cooling based on stroboscopic dynamics \cite{wen2022floquet}.
To identify regions of Floquet cooling, we must specify when we sample the system within each driving period. Suppose we sample at $t=nT_{\mathrm{drive}}+s$, a fixed time $s$ after the start of each period.
For our hyperbolic and parabolic smooth drives, the energy peaks approach positions set by $s$ as $n$ increases.
Away from these positions, the energy density tends to the vacuum Casimir value $-\pi c q^2/(6L^2)$ for a circle of circumference $L/q$.
At this sampling time, we would therefore observe cooling from cycle to cycle in an interval that stays away from the peaks.
Within each period, however, the chiral and antichiral peaks move in opposite directions and will pass through that interval.
%If we instead sample when a peak lies inside the same interval, we can observe its energy and entanglement entropy growing from cycle to cycle.
} Hence, the local cooling that one infers from observations at stroboscopic times need not persist throughout the driving period.

\zyxmod{We similarly compare the stroboscopic-time evolution and real-time evolution of the black hole horizon from the bulk side. From the perspective of stroboscopic dynamics, for the parabolic or hyperbolic type, the black hole's horizon will form up to $2q$ peaks approaching the fixed points in \eqref{ee106} and \eqref{para} (for the hyperbolic type, the unstable one). This agrees with the stroboscopic result for piecewise-constant driving~\cite{Jiang:2024hgt}.} In contrast, for our drives, we obtain the horizon profile~\eqref{rphorizon} at all times. \zyxmod{As shown in Sections~\ref{sec:parabolic-evolution} and~\ref{sec:hyperbolic-evolution}, the $2q$ horizon peaks merge into $q$ peaks and split again within each period of the parabolic and hyperbolic drives.}

\paragraph*{\zyxmod{The failure of the quasiparticle picture at late times.}}
\zyxmod{The late-time linear and logarithmic growth found above cannot be captured by
the quasiparticle picture introduced in Section~\ref{sec:earlytimeEE}, even at high temperature. In this picture,
the total number of quasiparticles is fixed, and the entropy is therefore bounded
by the total entanglement carried by these quasiparticles. This motivates two
possible explanations for the breakdown of the description at late times.}

\zyxmod{One possibility is that the quasiparticle picture needs to incorporate
the production of additional entangled pairs by the drive. This idea
has already been used to understand the dynamical phases in piecewise-constant Floquet CFTs~\cite{Fan:2019upv,Fan:2020orx}. The switching of the Hamiltonian produces entangled pairs of quasiparticles whose velocities are determined by the envelope function \cite{Fan:2019upv}. Their subsequent motion
and accumulation at energy peaks provide a semiclassical description
of the entanglement shared between the peaks.}

\zyxmod{The pairs representing the initial thermal state connect the original
system to the auxiliary copy that purifies it. Newly produced pairs
would lie entirely within the original system. A pair would contribute
to the entropy of $A$ when one member lies in $A$ and the other in
its complement. We could model pair production by a nonnegative local
source $f(x,t)$. Both members of a pair would originate at the same
point and then propagate
according to~\eqref{qpfloweq}. The resulting description would have to recover the full late-time entanglement entropy, beyond the
leading thermal contribution captured by \eqref{quasipre}. For example, consider a symmetric interval with $0<\ell_A<L/q$
under a hyperbolic drive with $q\geq2$. The thermal quasiparticle
contribution in \eqref{quasipre} approaches a bounded profile
alternating between zero and $c\pi L/(3q\beta)$. However, as shown
in Table~\ref{tab:late-time-entanglement}, the total entropy grows
linearly with the cycle number $n$ in the $(1,1)$ sector, whereas
it approaches $\Svac(\ell_A)$ in the $(0,0)$ sector. A pair-production
model must therefore reproduce the growth in the $(1,1)$ sector and
the same vacuum plateau for all sampling times $s$ in the $(0,0)$ sector.
Away from the times at which energy peaks cross the interval endpoints,
any residual dependence on $s$ in the $(0,0)$ sector must decay
exponentially with $n$. This requires accounting for both the
accumulation of entangled quasiparticles at the peaks and the
contribution of newly produced pairs during their propagation.
The source and the resulting pair count would need to satisfy
these requirements simultaneously.}

\zyxmod{Another possibility is that the failure reflects the strong scrambling dynamics
of the holographic CFT. The breakdown of the quasiparticle picture due to
entanglement scrambling in holographic CFTs has been discussed
in \cite{Asplund:2015eha}, suggesting a possible origin of the failure observed here.
In the growing sectors of Table~\ref{tab:late-time-entanglement}, we trace the late-time growth of $S_A$ to the Jacobian term $\SJ$ in~\eqref{JcsJ}.
For a given drive and interval, $\SJ/c$ is independent of the CFT.
To determine how much of this growth survives in $S_A$, we also need $\SC$.
As shown in the first line of~\eqref{SA}, we obtain $\SC$ from the theory-dependent two-point function of the twist operators on the torus.
A useful test would be to study the same smooth drive in an integrable CFT,
such as a free-fermion CFT, where the quasiparticle picture is expected to
remain applicable at late times. Comparing the resulting entanglement dynamics
with those of the holographic theory would help assess whether scrambling
is responsible for the late-time breakdown in the present setting.}

\paragraph*{\zyxmod{Open-system interpretation of the drive.}}
Finally, we discuss our drives from the viewpoint of open systems. As shown in Section~\ref{sec:ancilla}, the system itself evolves with $H_2$ alone, and the coupling to the ancilla and the post-selection change the static background of $H_2$ into the time-dependent background of the drive. Since the construction in Section~\ref{sec:ancilla} holds for general $H_1$ and $H_2$, this suggests that, in general quantum field theories as well, one may interpret a part of the effects of a curved background as the effects of the coupling to an ancilla and the post-selection.

\paragraph{Outlook.} We anticipate several directions for further work.
\begin{enumerate}
\item \textbf{General conjugating Hamiltonians and nonperiodic drives.}
One can replace $H_1=\lambda H_{\mathrm{CFT}}$ by a general $\mathfrak{sl}^{(q)}(2,\mathbb R)$ Hamiltonian. The first question is whether $H(t)$ still has a period. By~\eqref{ourHt}, \rev{$T_{\mathrm{drive}}>0$ is a period of $H(t)$} precisely when \rev{$e^{\mathrm{i}H_1T_{\mathrm{drive}}}H_2e^{-\mathrm{i}H_1T_{\mathrm{drive}}}=H_2$}. Thus\rev{,} periodicity is determined by the adjoint orbit of $H_2$ under $H_1$; the classification of $H_1+H_2$ \rev{in Section~\ref{sec:operator-evolution}} does not by itself settle this question. An elliptic $H_1$ has periodic adjoint action within a single $\mathfrak{sl}^{(q)}(2,\mathbb R)$ sector, whereas generic hyperbolic or parabolic choices give nonperiodic drives. Independent chiral sectors must also admit a common period, and commuting generators give the static exception. Without a drive period, the usual description by repeated application of \rev{a single one-cycle evolution} operator is unavailable. Nevertheless, the exact factorization~\eqref{eq:U-factorization-main} remains valid. This extension would therefore provide a tractable setting in which to determine which features of energy transport and entanglement require periodicity and which follow from the underlying conformal flows\rev{.}

\item \textbf{Out-of-time-order correlators and operator spreading.}
Out-of-time-order correlators (OTOCs) have been studied in inhomogeneous quenches~\zyxmod{\cite{Khetrapal2023,Porey:2026wgb}} and Floquet drives \cite{DasEtAl2022DrivenOTOC,Das:2022pez,LapierreEtAl2025Chaos}. In Floquet CFTs, a spatially inhomogeneous scrambling effect has been found through \rev{an analysis at stroboscopic times}. Our exact conformal maps provide a setting for extending this analysis throughout each driving cycle. In particular, one could track the trajectories of the four-point cross-ratios and their analytic continuation, and ask whether barriers to operator propagation inferred from Floquet horizons \cite{LapierreEtAl2025Chaos} persist between stroboscopic times. \rev{It} would also be interesting to compare OTOCs under our smooth drive with those under the static Hamiltonian $H_2$. At each instant, $H(t)$ has the same spectrum as $H_2$, but this equality does not determine the time-ordered evolution or its multi-time correlation functions.

\item \textbf{Open boundary conditions.}
\rev{One should also study our construction} on a finite interval, with generators compatible with the chosen conformal boundary conditions. Reflections at the boundaries relate the two chiral sectors and can change how the images of the \rev{endpoints of the subsystem} approach their limiting positions. \rev{One must consequently reconsider the fixed-point counting argument on a circle in Section~\ref{sec:entanglement}.} A concrete question is whether the late-time growth and saturation regimes persist, and how they depend on the placement of the subsystem relative to the physical boundaries. This would clarify the role of spatial topology in the entropy classification and make the continuum analysis more directly applicable to finite chains with open ends.

\item \textbf{Higher-dimensional extensions.}
The operator identity~\eqref{eq:U-factorization-main} is independent of spacetime dimension. A natural generalization is therefore to choose $H_1$ and $H_2$ among the conformal charges of a higher-dimensional CFT. Piecewise-constant \rev{drives} for higher-dimensional CFTs have already been investigated, revealing distinct stroboscopic dynamical regimes~\cite{DasEtAl2024HigherD,DasEtAl2026HigherD}. Starting from states that are not invariant under the drive, one could investigate energy redistribution and entanglement throughout the cycle. The main challenge is to extract these observables without the Virasoro symmetry and holomorphic factorization available in two dimensions. For holographic CFTs, following the corresponding extremal surfaces would help determine which features of the entropy dynamics survive in higher dimensions and how they depend on evolution between stroboscopic times.
% Items 5 and 6 added on 2026-11-14 (claude/sec5_revisions.md). Their placement and the word "four" above are undecided.
\item \rev{\textbf{Drives beyond finite-dimensional subalgebras.}
In the drives studied in this paper, $H_1$ and $H_2$ belong to the $\mathfrak{sl}^{(q)}(2,\mathbb R)$ subalgebra in each chiral sector, so that $H(t)$ in~\eqref{ourHt} contains only finitely many Virasoro generators. If $H_1$ and $H_2$ of the form~\eqref{Ht} do not close into a finite-dimensional subalgebra, $H(t)$ can contain infinitely many Virasoro generators. Nevertheless, one can solve such drives exactly by the same method as in this paper (see Section~\ref{sec:protocol}). It would be interesting to study energy transport and entanglement dynamics under such complicated drives, and to determine which of the behaviors found in this paper rely on the finite-dimensional structure.}

\item \rev{\textbf{Growth of the wormhole.}
As shown in Section~\ref{sec:energy-smooth}, the time dependence of the Hamiltonian can drastically change the dynamics of the system. For a given $H_2$, the time evolution for $\lambda\neq0$, where $H(t)$ depends on time, and that for $\lambda=0$, where $H(t)=H_2$, can belong to different types. It would be interesting to study how this change affects the growth of the wormhole in the dual geometry, a phenomenon characteristic of holography. To this end, one can replace the initial thermal state by the TFD state introduced in Section~\ref{sec:earlytimeEE} and consider a holographic CFT. Such a study would clarify how the dynamics of the CFT affects the growth of the interior of the black hole.}
\end{enumerate}

\section*{Acknowledgment}
{We would like to thank Chen Bai, Ping Gao, Song He, Wen-Xin Lai, Weibo Mao, Yuan Sun, Farzad Omidi, Dimitrios Patramanis, Jia Tian, Xiao-Shuai Wang, and Long Zhao for very helpful discussions. Y.-X.Z. thanks Shanxi University and Inner Mongolia University for their warm hospitality during the completion of this paper. Y.-X.Z. and A.M. also thank Duy Tan University and the organizers of \textit{Danang, Holography and String Theory, 8th} for their kind hospitality during the early stages of this work.} A.M.~was supported by JSPS KAKENHI Grant Number JP26KJ0186.
\textcolor{black}{M.N. is supported by the Beijing Natural Science Foundation, No. IS26022 {(2026--2028).}}

{This work benefited from the use of Claude and ChatGPT to cross-check calculations and improve the clarity of the manuscript.}

\appendix

\section{Curved-spacetime realization of the protocol}
\label{sec:curved}

% \textcolor{red}{(AM: The font used for the imaginary unit "$i$" in this section differs from that in other sections "$\mathrm{i}$", so we should make it consistent.)   }

In this section, we review the curved\figopt{-}spacetime realization of a general driven CFT protocol. The discussion covers the correspondence at the level of both
the quantum Hamiltonian and the Heisenberg evolution of local operators.

An inhomogeneous deformation can be realized by placing the CFT on a curved background, with the deformation envelopes determined by the metric \figopt{\cite{Wen:2018vux,deBoer:2023lrd,Erdmenger:2025chu}}. In particular, the time-dependent Hamiltonian \eqref{Ht} admits a geometric description on the Lorentzian cylinder
\begin{equation}
\label{edg}
 ds^2=e^{2\rho}(dx+v_t\,dt)(dx-\bar v_t\,dt).
\end{equation}
Here $\rho$, $v_t$, and $\bar v_t$ are real functions, and the Weyl factor $\rho$ may be chosen freely. We review this correspondence using Euclidean CFT methods followed by Wick rotation.

The corresponding Euclidean metric in Beltrami gauge is
\begin{equation}
\label{dugui}
 ds^2=e^{2\rho_E}(dx-\mathrm{i}u_\tau\,d\tau)(dx+\mathrm{i}\bar u_\tau\,d\tau),
\end{equation}
where $x\sim x+L$.
\figopt{For real $\rho_E$, the Euclidean metric is real and positive
definite if $u_\tau^*=\bar u_\tau$ and $u_\tau+\bar u_\tau>0$.
However, for our smooth drives, the analytic envelopes
$u_\tau(x)=v_2(x+\mathrm{i}\lambda\tau)$ and
$\bar u_\tau(x)=v_2(-x+\mathrm{i}\lambda\tau)$ need not be complex conjugates
at real $\tau$.  In \eqref{dygx1}, $u_\tau$ determines the flow of $w$, while
$\bar u_\tau$ determines the flow of $\bar w$.\footnote{A similar
distinction arises for the conformal charge in \eqref{TTQ}.
In the complexified conformal algebra, one may choose the holomorphic
and antiholomorphic components of the conformal Killing field
independently. For a real vector field on the Euclidean surface,
the two components are complex conjugates.}
We use the local expressions below on patches where the metric is
nondegenerate and the coordinate transformation is invertible.} \figopt{Setting $\tau=\mathrm{i}t$ in \eqref{dugui}, we obtain \eqref{edg} with}\footnote{\figopt{For our smooth drives, at $\tau=\mathrm{i}t$, the two envelopes reduce to $v_2(x-\lambda t)$
and $v_2(-x-\lambda t)$, both of which are real for real $x$ and $t$. Since $\det g=-e^{4\rho}(v_t+\bar v_t)^2/4$, the metric
\eqref{edg} is real \zyxmod{and nondegenerate with Lorentzian signature} wherever $v_t+\bar v_t\ne0$.
For the drives in \eqref{eq:sl2-time-dependent-envelopes} with
$\lambda\ne0$, this condition holds at every point on the circle
throughout a full driving period if and only if
$\sigma_0^2>\sigma_+^2+\sigma_-^2$.}}
\begin{equation}
 \rho=\rho_E\big|_{\tau=\mathrm{i}t},\qquad
 v_t=u_{\mathrm{i}t},\qquad \bar v_t=\bar u_{\mathrm{i}t}.
\end{equation}

Introduce complex coordinates $(w,\bar w)$ satisfying
\begin{equation}
\label{dygx1}
\begin{aligned}
 \partial_\tau w(\tau,w_0)&=\zeta_\tau(w_0)\partial_{w_0}w(\tau,w_0),\\
 \partial_\tau\bar w(\tau,\bar w_0)&=\bar\zeta_\tau(\bar w_0)\partial_{\bar w_0}\bar w(\tau,\bar w_0),\\
 (w,\bar w)\big|_{\tau=0}&=(w_0,\bar w_0)=(\mathrm{i}x,-\mathrm{i}x),
\end{aligned}
\end{equation}
where
\begin{equation}
\label{zeta1}
 \zeta_\tau(w_0)=u_\tau(-\mathrm{i}w_0),\qquad
 \bar\zeta_\tau(\bar w_0)=\bar u_\tau(\mathrm{i}\bar w_0).
\end{equation}
In these coordinates, \eqref{dugui} is conformally flat:
\begin{equation}
 ds^2=\exp\!\left[2\rho_E-\log\!\left(\partial_xw\,\partial_x\bar w\right)\right]dw\,d\bar w
 \equiv e^{2\sigma}dw\,d\bar w.
\end{equation}

\subsection{Recovering the inhomogeneous Hamiltonian}
\label{sec:curved-hamiltonian}

We now show that the Schr\"odinger-picture Hamiltonian on the curved Lorentzian cylinder \eqref{edg} takes the form
\begin{equation}
\label{ee66}
 H^S(t)=\frac{1}{2\pi}\int_0^L dx\,
 \left[v_t(x)\tilde T(\mathrm{i}x)+\bar v_t(x)\tilde{\bar T}(-\mathrm{i}x)\right]
 +\text{a scalar multiple of }\mathbf 1.
\end{equation}
The operators $\tilde T$ and $\tilde{\bar T}$ are the metric-dressed chiral and antichiral stress tensors introduced in \cite{EguchiOoguri1987}, defined below in \eqref{ttildeT}. We then establish that \eqref{ee66} and \eqref{Ht} generate the same operator evolution after identifying the dressed operators.

\paragraph{Euclidean signature.}
\label{sec:curved-euclidean} We begin with the Euclidean geometry \eqref{dugui}. The Hamiltonian on a slice of constant $\tau$ is
\begin{align}
 H^H(\tau)
 &:=-\int_\tau\sqrt h\,dx\,n^\mu(\partial_\tau)^\nu T_{\mu\nu}\nonumber\\
 &=\int_0^L dx\,\Big[
 u_\tau(x)(\partial_xw)^2T_{ww}(w,\bar w)
 +\bar u_\tau(x)(\partial_x\bar w)^2T_{\bar w\bar w}(w,\bar w)\nonumber\\
 &\hspace{35mm}-(\partial_xw)(\partial_x\bar w)(u_\tau+\bar u_\tau)T_{w\bar w}\Big].
\end{align}
Here $h$ is the induced metric on the slice and $n^\mu$ is its unit normal, oriented toward increasing Euclidean time. \figopt{For a classical action invariant under diffeomorphisms and
Weyl transformations, the stress tensor is conserved and traceless
on shell. In conformal coordinates, these
conditions give $\nabla_\mu T^{\mu\nu}=0$ and $T_{w\bar w}=0$.} The on-shell Hamiltonian therefore splits into chiral and antichiral contributions involving $T_{ww}(w)$ and $T_{\bar w\bar w}(\bar w)$.
% TODO: The source asserts off-shell tracelessness for a general CFT; specify the classical action and improvement convention, or qualify this statement by possible equation-of-motion terms.

Quantum mechanically, the Weyl anomaly gives
\begin{equation}
\label{WN}
 T^\mu{}_{\mu}[g]=\frac{c}{24\pi}R[g]\,\mathbf 1,
\end{equation}
where $\mathbf 1$ is the identity operator. \figopt{We use the curvature convention in which a round sphere has
positive scalar curvature. For the metric $ds^2=e^{2\sigma}dw\,d\bar w$,
this gives $R=-8e^{-2\sigma}\partial_w\partial_{\bar w}\sigma$.} Combining \eqref{WN} with $\nabla_\mu T^{\mu\nu}=0$ yields
\begin{equation}
\label{tTww}
\begin{aligned}
 \partial_{\bar w}T_{ww}-\frac{c}{24\pi}\partial_{\bar w}t_{ww}&=0,\\
 \partial_wT_{\bar w\bar w}-\frac{c}{24\pi}\partial_wt_{\bar w\bar w}&=0,\\
 t_{ww}&=\partial_w\Gamma^w_{ww}-\frac12(\Gamma^w_{ww})^2,\\
 t_{\bar w\bar w}&=\partial_{\bar w}\Gamma^{\bar w}_{\bar w\bar w}
 -\frac12(\Gamma^{\bar w}_{\bar w\bar w})^2.
\end{aligned}
\end{equation}
The relevant Levi-Civita connection coefficients are $\Gamma^w_{ww}=2\partial_w\sigma$ and $\Gamma^{\bar w}_{\bar w\bar w}=2\partial_{\bar w}\sigma$. Thus $T_{ww}$ depends on both $w$ and $\bar w$: the anomaly obstructs the chiral decomposition.

\zyxmod{We can nevertheless use~\eqref{tTww} to define} metric-dressed chiral and antichiral stress tensors~\cite{EguchiOoguri1987}:
\begin{equation}
\label{ttildeT}
\begin{aligned}
 \tilde T_{ww}&=T_{ww}-\frac{c}{24\pi}t_{ww},\\
 \tilde T_{\bar w\bar w}&=T_{\bar w\bar w}-\frac{c}{24\pi}t_{\bar w\bar w},\\
 \partial_{\bar w}\tilde T_{ww}&=\partial_w\tilde T_{\bar w\bar w}=0.
\end{aligned}
\end{equation}
In terms of these operators, the Hamiltonian becomes
\begin{align}
\label{ee80}
 H^H(\tau)
 &=\int_\tau dx\,\Big[u_\tau(x)(\partial_xw)^2\tilde T_{ww}(w)
 +\bar u_\tau(x)(\partial_x\bar w)^2\tilde T_{\bar w\bar w}(\bar w)\Big]\nonumber\\
 &\quad+\frac{c}{24\pi}\int_\tau dx\,\Big[u_\tau(x)(\partial_xw)^2t_{ww}(w,\bar w)
 +\bar u_\tau(x)(\partial_x\bar w)^2t_{\bar w\bar w}(w,\bar w)\Big]\nonumber\\
 &\quad-\int_\tau dx\,(\partial_xw)(\partial_x\bar w)
 (u_\tau+\bar u_\tau)T_{w\bar w}.
\end{align}
The last two lines are scalar multiples of the identity.

Strictly speaking, $\tilde T_{ww}$ is not a tensor: under a holomorphic coordinate transformation $w\mapsto z=z(w)$, the quantity $t_{ww}$ acquires a Schwarzian term,
\begin{equation}
\label{wel1}
\begin{aligned}
 t_{zz}\!\left[e^{2\sigma(w(z),\bar w(\bar z))}
 \left|\frac{dw}{dz}\right|^2dz\,d\bar z\right](z,\bar z)
 &=\left(\frac{dw}{dz}\right)^2
 t_{ww}[e^{2\sigma(w,\bar w)}dw\,d\bar w](w,\bar w)\\
 &\quad+\{w;z\}.
\end{aligned}
\end{equation}
The subtraction that spoils tensorial covariance restores Weyl invariance:
\begin{equation}
\label{wel2}
 \tilde T_{ww}[e^{2\omega}g]=\tilde T_{ww}[g].
\end{equation}
Indeed, the anomalous terms in the Weyl transformations of $T_{ww}$ and $c\,t_{ww}/(24\pi)$ cancel, since
\begin{align}
 t_{ww}[e^{2\chi}g]
 &=t_{ww}[g]+2\left(\nabla_w^2\chi-(\partial_w\chi)^2\right),\\
 T_{ww}[e^{2\chi}g]
 &=T_{ww}[g]+\frac{c}{12\pi}\left(\nabla_w^2\chi-(\partial_w\chi)^2\right).
\end{align}
\figopt{We combine a diffeomorphism with a compensating Weyl transformation.
Using \eqref{wel1} and \eqref{wel2}, we recover the flat-space
transformation law for the dressed stress tensor,}
\begin{equation}
\begin{aligned}
 \tilde T_{zz}[e^{2\sigma(z,\bar z)}dz\,d\bar z](z)
 &=\left(\frac{dw}{dz}\right)^2
 \tilde T_{ww}[e^{2\sigma(w,\bar w)}dw\,d\bar w](w)
 -\frac{c}{24\pi}\{w;z\}.
\end{aligned}
\end{equation}
With the normalization
\begin{equation}
 \tilde T=-2\pi\tilde T_{ww},\qquad
 \tilde{\bar T}=-2\pi\tilde T_{\bar w\bar w},
\end{equation}
the stress-tensor OPE likewise takes its flat-space form,
\begin{equation}
\label{TTOPE}
 \tilde T(w')\tilde T(w)
 \sim\frac{c/2}{(w'-w)^4}
 +\frac{2\tilde T(w)}{(w'-w)^2}
 +\frac{\partial_w\tilde T(w)}{w'-w},
\end{equation}
with an analogous antiholomorphic OPE. \figopt{This OPE follows from the Weyl invariance of $\tilde T$. For a path-integral derivation, see~\cite{EguchiOoguri1987}.}

The same OPE gives the same commutation relations. Define
\begin{equation}
\label{TTQ}
\begin{aligned}
 Q_{\xi,\bar\xi}
 &=\figopt{-}\int_\tau\sqrt h\,dx\,n^\mu\xi^\nu\tilde T_{\mu\nu}\\
 &=\frac{1}{2\pi \mathrm{i}}\int_\tau dw\,\xi(w)\tilde T(w)
 -\frac{1}{2\pi \mathrm{i}}\int_\tau d\bar w\,\bar\xi(\bar w)\tilde{\bar T}(\bar w),
 \qquad \tilde T_{w\bar w}:=0.
\end{aligned}
\end{equation}
Here $\xi^w=\xi(w)$ and $\xi^{\bar w}=\bar\xi(\bar w)$ are locally holomorphic and antiholomorphic functions, respectively, so $\xi^\mu$ locally obeys the conformal Killing equation. The charge is topological: it is independent of the choice of time slice. \zyxmod{From~\eqref{TTOPE}, we obtain}
\begin{equation}
\label{dygx}
 [Q_{\xi,\bar\xi},\tilde T(w)]
 =\left(\xi(w)\partial_w+2\partial_w\xi(w)\right)\tilde T(w)
 +\frac{c}{12}\partial_w^3\xi(w).
\end{equation}
Using the functions $\zeta_\tau$ and $\bar\zeta_\tau$ determined by the metric, introduce the time-dependent operator
\begin{align}
\label{Heu}
 Q_\zeta(\tau)
 &:=\frac{1}{2\pi \mathrm{i}}\int_0^{\mathrm{i}L}dw_0\,\zeta_\tau(w_0)\tilde T(w_0)
 -\frac{1}{2\pi \mathrm{i}}\int_0^{-\mathrm{i}L}d\bar w_0\,\bar\zeta_\tau(\bar w_0)
 \tilde{\bar T}(\bar w_0)\nonumber\\
 &=\frac{1}{2\pi}\int_0^L dx\,
 \left[u_\tau(x)\tilde T(\mathrm{i}x)+\bar u_\tau(x)\tilde{\bar T}(-\mathrm{i}x)\right].
\end{align}
It satisfies
\begin{equation}
 [Q_\zeta(\tau'),\tilde T(w)]
 =\left(\zeta_{\tau'}(w)\partial_w+2\partial_w\zeta_{\tau'}(w)\right)
 \tilde T(w)+\frac{c}{12}\partial_w^3\zeta_{\tau'}(w).
\end{equation}
The evolution operator
\begin{equation}
 U_{Q_\zeta}(\tau)
 :=\overleftarrow{\mathcal T}\exp\!\left[-\int_0^\tau d\tau'\,Q_\zeta(\tau')\right]
\end{equation}
therefore implements the finite conformal transformation
\begin{equation}
\label{eeqq}
 U_{Q_\zeta}(\tau)^{-1}\tilde T(w_0)U_{Q_\zeta}(\tau)
 =\left(\frac{\partial w_{\mathrm{new}}}{\partial w_0}\right)^2
 \tilde T(w_{\mathrm{new}})+\frac{c}{12}\{w_{\mathrm{new}};w_0\}.
\end{equation}
Expanding $U_{Q_\zeta}(\tau+d\tau)$ to first order determines the maps $w_{\mathrm{new}}$ and $\bar w_{\mathrm{new}}$. They obey precisely the same initial-value problem as the coordinates in \eqref{dygx1}:
\begin{equation}
\label{dygx11}
\begin{aligned}
 \partial_\tau w_{\mathrm{new}}(\tau,w_0)
 &=\zeta_\tau(w_0)\partial_{w_0}w_{\mathrm{new}}(\tau,w_0),\\
 \partial_\tau\bar w_{\mathrm{new}}(\tau,\bar w_0)
 &=\bar\zeta_\tau(\bar w_0)\partial_{\bar w_0}\bar w_{\mathrm{new}}(\tau,\bar w_0),\\
 (w_{\mathrm{new}},\bar w_{\mathrm{new}})\big|_{\tau=0}
 &=(w_0,\bar w_0)=(\mathrm{i}x,-\mathrm{i}x).
\end{aligned}
\end{equation}
Applying \eqref{eeqq} to $Q_\zeta$ itself gives
\begin{align}
\label{ee78}
 U_{Q_\zeta}(\tau)^{-1}Q_\zeta(\tau)U_{Q_\zeta}(\tau)
 &=-\frac{1}{2\pi}\int dx\,\Big[
 u_\tau(x)(\partial_xw_{\mathrm{new}})^2\tilde T(w_{\mathrm{new}})\nonumber\\
 &\hspace{26mm}+\bar u_\tau(x)(\partial_x\bar w_{\mathrm{new}})^2
 \tilde{\bar T}(\bar w_{\mathrm{new}})\Big]\nonumber\\
 &\quad+\frac{c}{24\pi}\int dx\,\Big[
 u_\tau(x)\{w_{\mathrm{new}};w_0\}
 +\bar u_\tau(x)\{\bar w_{\mathrm{new}};\bar w_0\}\Big].
\end{align}
\figopt{The Hamiltonian $H^H(\tau)$ in \eqref{ee80} is related to
the Schr\"odinger-picture Hamiltonian by}
\[
\figopt{
H^H(\tau)=U_{H^S}(\tau)^{-1}H^S(\tau)U_{H^S}(\tau).
}
\]
\figopt{To compare \eqref{ee78} with \eqref{ee80}, we use the fact
that \eqref{dygx11} and \eqref{dygx1} have the same initial data
and hence give $w_{\mathrm{new}}=w$ and
$\bar w_{\mathrm{new}}=\bar w$. By \eqref{ttildeT}, the chiral
stress tensor in both expressions is the holomorphic continuation
of the same field on the initial slice. The same argument applies
to the antichiral component. With the normalization
$\tilde T=-2\pi\tilde T_{ww}$ and its antichiral counterpart,
we find that taking $Q_\zeta$ as the Schr\"odinger-picture
Hamiltonian reproduces \eqref{ee80} up to a scalar multiple
of the identity.}  Denoting this equivalence by $\mathrel{\dot{=}}$, we have
\begin{equation}
 H^S(\tau)\mathrel{\dot{=}}Q_\zeta(\tau).
\end{equation}

\paragraph{Continuation to real time.}
\label{sec:curved-real-time} Wick rotation $\tau=\mathrm{i}t$ takes \eqref{dugui} to the Lorentzian geometry \eqref{edg}. Its Schr\"odinger-picture Hamiltonian is therefore the analytic continuation of \eqref{Heu}, up to a scalar term:
\begin{equation}
\label{at}
 H^S(t)\mathrel{\dot{=}}Q_\zeta(\mathrm{i}t)
 =\frac{1}{2\pi}\int dx\,\Big[v_t(x)\tilde T(\mathrm{i}x)
 +\bar v_t(x)\tilde{\bar T}(-\mathrm{i}x)\Big].
\end{equation}
The corresponding evolution operator is
\begin{equation}
\label{eqyaoz}
 U_{H^S}(t)=\overleftarrow{\mathcal T}\exp\!\left[-\mathrm{i}\int_0^t dt'\,H^S(t')\right].
\end{equation}
A real scalar term in the Hamiltonian changes state vectors only by an overall phase and leaves Heisenberg operators and density matrices unchanged. The real-time evolution of the dressed stress tensor is consequently the analytic continuation of \eqref{eeqq}:
\begin{equation}
 U_{H^S}(t)^\dagger\tilde T(w_0)U_{H^S}(t)
 =\left(\frac{\partial w_{\mathrm{new}}}{\partial w_0}\right)^2
 \tilde T(w_{\mathrm{new}})+\frac{c}{12}\{w_{\mathrm{new}};w_0\},
\end{equation}
where
\begin{equation}
\label{eq:euclidean-transport-main23}
 \partial_t w_{\mathrm{new}}
 =\mathrm{i}v_t(-\mathrm{i}w_0)\partial_{w_0}w_{\mathrm{new}},
 \qquad w_{\mathrm{new}}(0,w_0)=w_0.
\end{equation}
This is the flow equation \eqref{eq:euclidean-transport-main} of the time-dependent driven CFT.

\subsection{Recovering Heisenberg-picture operator evolution}
\label{sec:curved-operators}

Primary operators also admit a metric dressing~\cite{EguchiOoguri1987}. For a tensor primary $\mathcal O$ of conformal weights $(h,\bar h)$, write
\begin{equation}
 h=h_{\mathrm{cl}}+\frac{\eta}{2},\qquad
 \bar h=\bar h_{\mathrm{cl}}+\frac{\eta}{2}.
\end{equation}
The classical chiral and antichiral weights $h_{\mathrm{cl}}$ and $\bar h_{\mathrm{cl}}$ enter its Lie derivative along a conformal Killing vector:
\begin{equation}
\begin{aligned}
 \mathcal L_\xi[\mathcal O](w,\bar w)
 =\Big(&\xi(w)\partial_w+\bar\xi(\bar w)\partial_{\bar w}
 +h_{\mathrm{cl}}\partial_w\xi(w)\\
 &+\bar h_{\mathrm{cl}}\partial_{\bar w}\bar\xi(\bar w)\Big)\mathcal O(w,\bar w).
\end{aligned}
\end{equation}
The anomalous Weyl weight $\eta$ is defined by
\begin{equation}
\label{WeylO}
 \mathcal O[e^{2\omega}g]=e^{-\eta\omega}\mathcal O[g].
\end{equation}
Define the dressed primary by
\begin{equation}
 \tilde{\mathcal O}(w,\bar w)
 :=(2g_{w\bar w})^{\eta/2}\mathcal O(w,\bar w)
 =e^{\eta\sigma}\mathcal O(w,\bar w).
\end{equation}
Under $w\mapsto z=z(w)$, it transforms as
\begin{equation}
\label{diffeoO}
\begin{aligned}
 &\tilde{\mathcal O}\!\left[
 e^{2\sigma(w(z),\bar w(\bar z))}\left|\frac{dw}{dz}\right|^2dz\,d\bar z
 \right](z,\bar z)\\
 &\qquad=\left(\frac{dw}{dz}\right)^h
 \left(\frac{d\bar w}{d\bar z}\right)^{\bar h}
 \tilde{\mathcal O}[e^{2\sigma(w,\bar w)}dw\,d\bar w](w,\bar w),
\end{aligned}
\end{equation}
while it is invariant under Weyl transformations:
\begin{equation}
\label{welO}
 \tilde{\mathcal O}[e^{2\chi}g]=\tilde{\mathcal O}[g].
\end{equation}
\zyxmod{Combining~\eqref{diffeoO} and~\eqref{welO}, we obtain} the usual flat-space conformal transformation law,
\begin{equation}
\begin{aligned}
 \tilde{\mathcal O}[e^{2\sigma(z,\bar z)}dz\,d\bar z](z,\bar z)
 =\left(\frac{dw}{dz}\right)^h
 \left(\frac{d\bar w}{d\bar z}\right)^{\bar h}
 \tilde{\mathcal O}[e^{2\sigma(w,\bar w)}dw\,d\bar w](w,\bar w).
\end{aligned}
\end{equation}
The OPE of the dressed operators is likewise
\begin{equation}
 \tilde T(w')\tilde{\mathcal O}(w,\bar w)
 \sim\frac{h\tilde{\mathcal O}(w,\bar w)}{(w'-w)^2}
 +\frac{\partial_w\tilde{\mathcal O}(w,\bar w)}{w'-w},
\end{equation}
with an analogous expression for $\tilde{\bar T}\tilde{\mathcal O}$. Weyl invariance permits us to compute the OPE in the flat metric $ds^2=dw\,d\bar w$ and then return to the curved metric. A path-integral derivation can be found in \cite{EguchiOoguri1987}.

The OPE implies the flat-space commutator with the topological charge \eqref{TTQ}:
\begin{equation}
\begin{aligned}
 \bigl[Q_{\xi,\bar\xi},\tilde{\mathcal O}(w,\bar w)\bigr]
 =\Big(&\xi(w)\partial_w+\bar\xi(\bar w)\partial_{\bar w}
 +h\partial_w\xi(w)\\
 &+\bar h\partial_{\bar w}\bar\xi(\bar w)\Big)
 \tilde{\mathcal O}(w,\bar w).
\end{aligned}
\end{equation}
The Hamiltonian evolution \eqref{eqyaoz} thus acts in the Heisenberg picture as
\begin{equation}
 U_{H^S}(t)^\dagger\tilde{\mathcal O}(w,\bar w)U_{H^S}(t)
 =\left(\frac{\partial w_{\mathrm{new}}}{\partial w}\right)^h
 \left(\frac{\partial\bar w_{\mathrm{new}}}{\partial\bar w}\right)^{\bar h}
 \tilde{\mathcal O}(w_{\mathrm{new}},\bar w_{\mathrm{new}}),
\end{equation}
where the initial arguments $(w,\bar w)$ are denoted by $(w_0,\bar w_0)$ in the flow equations,
\begin{equation}
\label{eq:euclidean-transport-main4}
\begin{aligned}
 \partial_t w_{\mathrm{new}}
 &=\mathrm{i}v_t(-\mathrm{i}w_0)\partial_{w_0}w_{\mathrm{new}},
 &w_{\mathrm{new}}(0,w_0)&=w_0,\\
 \partial_t\bar w_{\mathrm{new}}
 &=\mathrm{i}\bar v_t(\mathrm{i}\bar w_0)\partial_{\bar w_0}\bar w_{\mathrm{new}},
 &\bar w_{\mathrm{new}}(0,\bar w_0)&=\bar w_0.
\end{aligned}
\end{equation}
This recovers the primary-operator flow \eqref{eq:euclidean-transport-main} for the time-dependent driven CFT.

\section{Time evolution of entanglement entropy}\label{appb:TEofEE}
\subsection{Late-time driving cycles}\label{app:late-time-entropy}
\zyxmod{We calculate the entanglement entropy during a late-time driving cycle, $t=nT_{\mathrm{drive}}+s$, in the regime defined by~\eqref{latetimeregime}.} \figopt{Using the twist-operator formalism, we write the entanglement entropy
of a single interval $A$ as}
\begin{align}
    S_A(t)=\SJ(t)+\SC(t),
\end{align}
\figopt{where $\SJ(t)$ and $\SC(t)$ are the Jacobian and correlation-function
contributions, respectively.}

\paragraph{The Jacobian contribution.}\label{sec:jacobian} We first consider the late-time Jacobian contribution to the entanglement entropy. The twist transformation gives the original expression
\begin{equation}
\SJ(t)=-\frac c{12}\log\prod_{i=1}^2
J_{1+2}(t,x_i-\lambda t)J_{1+2}(t,-x_i-\lambda t).
\label{eq:jac-exact}
\end{equation}
\zyxmod{For a hyperbolic drive, suppose that neither endpoint coincides with any unstable fixed point. The Jacobians at the two endpoints then satisfy}
\begin{equation}
\sqrt{J_{1+2}(t,x_1)J_{1+2}(t,x_2)}
\simeq\frac{\sin^2[\pi q(x_0^{(\text{s})}-x_0^{(\text{u})})/L]}
{\left|\prod_{i=1}^2\sin[\pi q(x_i-x_0^{(\text{u})})/L]\right|}
e^{-2\pi q\mathcal Ct/L},
\label{eq:pair-jac-hype}
\end{equation}
\figopt{where $x_0^{(\mathrm{s})}$ and $x_0^{(\mathrm{u})}$ denote the stable
and unstable chiral fixed points, respectively, for $k=0$
in~\eqref{ee106}.}

For parabolic evolution,
\begin{equation}
\sqrt{J_{1+2}(t,x_1)J_{1+2}(t,x_2)}
\simeq\dfrac{\Big(\frac{L}{2\pi q\zyxmod{\sqrt{\sigma_+^2+\sigma_-^2}}\,t}\Big)^2}
{\left|\prod_{i=1}^2\sin[\pi q(x_i-x_0^{(\mathrm{para})})/L]\right|}
,
\label{eq:pair-jac-para}
\end{equation}
where $x^{(\text{para})}_0$ is the first fixed point of the parabolic Möbius mapping.
\zyxmod{By the spatial periodicity of $J_{1+2}$ in~\eqref{eq:dpm-cycle}, we may replace $\pm x_i-\lambda t$ by $\pm x_i-\lambda s$ in its spatial argument.}
\figopt{Substituting \eqref{eq:pair-jac-hype} and \eqref{eq:pair-jac-para}
into~\eqref{eq:jac-exact}, we obtain}
\begin{align}
S_A^{\text{Jac}}(t)\Big|_{\text{hype}}\simeq{}&\frac{2\pi qc\mathcal C}{3L}t
-\frac c6\log\frac{\sin^4[\pi q(x_0^{(\text{s})}-x_0^{(\text{u})})/L]}
{\left|\prod_{i=1}^2
\sin[\pi q(x_i-\lambda s-x_0^{(\text{u})})/L]
\sin[\pi q(x_i+\lambda s+x_0^{(\text{u})})/L]\right|},
\label{eq:jac-hype}\\
S_A^{\text{Jac}}(t)\Big|_{\text{para}}\simeq{}&\frac{2c}{3}\log\frac {2\pi q\zyxmod{\sqrt{\sigma_+^2+\sigma_-^2}}\,t}{L}
+\frac c6\log\left|\prod_{i=1}^2
\sin\frac{\pi q(x_i-\lambda s-x_0^{(\mathrm{para})})}L
\sin\frac{\pi q(x_i+\lambda s+x_0^{(\mathrm{para})})}L\right|,
\label{eq:jac-para}
\end{align}
with $t=nT_{\text{drive}}+s$.
\paragraph{The correlation-function contribution.}\label{sec:correlator} We next evaluate the correlation-function contribution $\SC$ at late times. \figopt{As in the main text, we measure lengths and times in units of the UV cutoff.} \zyxmod{As shown in Section~\ref{sec:earlytimeEE}, the Ryu--Takayanagi prescription gives the following expression for $S_A^{\mathrm{cor}}$ at leading order in the large-$c$ expansion.}
\begin{align}
\SC={}&\figopt{\frac c3\log\frac\beta{\pi}}
+\min\left\{\frac c6\log\left[
\sinh\frac{\pi d_+}\beta\sinh\frac{\pi d_-}\beta\right],\right.\nonumber\\
&\left.\hspace{23mm}\frac c6\log\left[
\sinh\frac{\pi(L-d_+)}\beta\sinh\frac{\pi(L-d_-)}\beta\right]
+\SBH\right\},
\label{eq:RT}
\end{align}
where $d_\pm$ are defined in \eqref{eq:dpm}.

\figopt{We write $t=nT_{\mathrm{drive}}+s$ and take $n\to\infty$ at fixed $s$.
We consider values of $s$ for which neither endpoint of $A$ lies on an
energy-peak trajectory. From~\eqref{eq:entropy-cycle-limits}, we obtain}
\begin{equation}
\lim_{n\to\infty} d_+(nT_{\mathrm{drive}}+s)
=\frac{n_{\mathrm{CEP}}(s)L}{q},
\qquad
\lim_{n\to\infty} d_-(nT_{\mathrm{drive}}+s)
=\frac{n_{\mathrm{AEP}}(s)L}{q},
\label{eq:limiting-lengths}
\end{equation}
\figopt{where $n_{\mathrm{CEP}}(s)$ and $n_{\mathrm{AEP}}(s)$ count the chiral
and antichiral energy peaks in $A$ at that point in the late-time cycle. From the M\"obius map in~\eqref{emob} and the endpoint relations
in~\eqref{eq:dpm-cycle}, we obtain}
\begin{align}
\sin\frac{\pi q d_\pm(t)}{L}
=\sin\frac{\pi q\ell_A}{L}
\sqrt{J_{1+2}(t,\pm x_1-\lambda s)\,
      J_{1+2}(t,\pm x_2-\lambda s)}.
\end{align}
\figopt{When the corresponding peak count vanishes, $d_\pm(t)$ tends to zero.
We then expand the sine on the left to first order in $d_\pm(t)$
and use~\eqref{eq:pair-jac-hype} and~\eqref{eq:pair-jac-para}
to obtain}
\begin{align}
d_\pm(t)\Big|_{\text{hype}}\simeq{}&\frac{L}{q\pi}\sin\frac{q\pi\ell_A}{L}
\frac{\sin^2[\pi q(x_0^{(\text{s})}-x_0^{(\text{u})})/L]}
{\left|\prod_{i=1}^2\sin[\pi q(x_i\mp\lambda s\mp x_0^{(\text{u})})/L]\right|}
e^{-2\pi q\mathcal Ct/L},\nonumber\\
d_\pm(t)\Big|_{\text{para}}\simeq{}&\frac{L}{q\pi}\sin\frac{q\pi\ell_A}{L}
\frac{\Big(\frac{L}{2\pi q\zyxmod{\sqrt{\sigma_+^2+\sigma_-^2}}\,t}\Big)^2}
{\left|\prod_{i=1}^2\sin[\pi q(x_i\mp\lambda s\mp x_0^{(\mathrm{para})})/L]\right|}.
\label{eq:small-length-para2}
\end{align}
\figopt{When the corresponding peak count equals $q$, the effective length
$L-d_\pm(t)$ of the complementary interval tends to zero.
Applying the same expansion to the complementary interval of length
$L-\ell_A$, we obtain}
\begin{align}
d_\pm(t)\Big|_{\text{hype}}\simeq{}&L-\frac{L}{q\pi}\sin\frac{q\pi(L-\ell_A)}{L}
\frac{\sin^2[\pi q(x_0^{(\text{s})}-x_0^{(\text{u})})/L]}
{\left|\prod_{i=1}^2\sin[\pi q(x_i\mp\lambda s\mp x_0^{(\text{u})})/L]\right|}
e^{-2\pi q\mathcal Ct/L},\nonumber\\
d_\pm(t)\Big|_{\text{para}}\simeq{}&L-\frac{L}{q\pi}\sin\frac{q\pi(L-\ell_A)}{L}
\frac{\Big(\frac{L}{2\pi q\zyxmod{\sqrt{\sigma_+^2+\sigma_-^2}}\,t}\Big)^2}
{\left|\prod_{i=1}^2\sin[\pi q(x_i\mp\lambda s\mp x_0^{(\mathrm{para})})/L]\right|}.
\label{eq:small-length-para}
\end{align}

\paragraph{No peaks or all peaks.}
For \((n_{\mathrm{CEP}},n_{\mathrm{AEP}})=(0,0)\), the first RT branch in \eqref{eq:RT} dominates at late time and gives
\begin{align}
\SC(t)\Big|_{\text{hype}}\simeq{}&-\frac{2\pi qc\mathcal C}{3L}t
+\figopt{\frac c3\log\left[\frac{L}{q\pi}
 \sin\frac{q\pi\ell_A}{L}\right]}\nonumber\\
&+\frac c6\log\frac{\sin^4[\pi q(x_0^{(\text{s})}-x_0^{(\text{u})})/L]}
{\left|\prod_{i=1}^2
\sin[\pi q(x_i-\lambda s-x_0^{(\text{u})})/L]
\sin[\pi q(x_i+\lambda s+x_0^{(\text{u})})/L]\right|},
\label{eq:cor-zero-hype}\\
\SC(t)\Big|_{\text{para}}\simeq{}&-\frac{2c}{3}\log \Big(\frac{2\pi q\zyxmod{\sqrt{\sigma_+^2+\sigma_-^2}}\,t}{L}\Big)
+\figopt{\frac c3\log\left[\frac{L}{q\pi}
 \sin\frac{q\pi\ell_A}{L}\right]}\nonumber\\
&-\frac c6\log\left|\prod_{i=1}^2
\sin\frac{\pi q(x_i-\lambda s-x_0^{\mathrm{para}})}L
\sin\frac{\pi q(x_i+\lambda s+x_0^{\mathrm{para}})}L\right|.
\label{eq:cor-zero-para}
\end{align}
Adding~\eqref{eq:jac-hype} or~\eqref{eq:jac-para} cancels both time-dependent
and endpoint-dependent terms, giving 
\begin{align}
S_A\simeq\Svac(\ell_A)\label{SA00latetime}.
\end{align}
For $(n_{\text{CEP}},n_{\text{AEP}})=(q,q)$, the second RT branch in \eqref{eq:RT} dominates at late time and gives
\begin{equation}
S_A\simeq\Svac(L-\ell_A)+\SBH.
\label{eq:cor-full}
\end{equation}

\paragraph{Interior counts.}
For \(1\le n_{\mathrm{CEP}},n_{\mathrm{AEP}}\le q-1\),
\begin{align}
\SC\simeq{}&\figopt{\frac c3\log\frac\beta{\pi}}
+\min\left\{\frac c6\log\left[
\sinh\frac{\pi n_{\mathrm{CEP}}L}{q\beta}
\sinh\frac{\pi n_{\mathrm{AEP}}L}{q\beta}\right],\right.\nonumber\\
&\left.\hspace{15mm}\frac c6\log\left[
\sinh\frac{\pi(q-n_{\mathrm{CEP}})L}{q\beta}
\sinh\frac{\pi(q-n_{\mathrm{AEP}})L}{q\beta}\right]+\SBH\right\}.
\label{eq:interior-cor}
\end{align}
The total entanglement entropy follows by adding the full explicit Jacobian in
\eqref{eq:jac-hype} or~\eqref{eq:jac-para}.
For \(\beta\ll L/q\), the first RT branch wins and
\begin{equation}
\SC=\figopt{\frac c3\log\frac\beta{2\pi}}
+\frac{c\pi(n_{\mathrm{CEP}}+n_{\mathrm{AEP}})L}{6q\beta}
+O(c e^{-2\pi L/(q\beta)}).
\label{eq:interior-high-T}
\end{equation}
\figopt{For the hyperbolic and parabolic drives, we define the finite part of $S_A$ at fixed $s$ as follows.
From $S_A(nT_{\mathrm{drive}}+s)$ we subtract the growing term in the
corresponding row of Table~\ref{tab:late-time-entanglement}, evaluated
at $t=nT_{\mathrm{drive}}$. We then take $n\to\infty$ with $s$ fixed.
We denote the resulting functions by
$f_{\mathrm{hype}}^{(q;n_{\mathrm{CEP}},n_{\mathrm{AEP}})}(s)$ and
$f_{\mathrm{para}}^{(q;n_{\mathrm{CEP}},n_{\mathrm{AEP}})}(s)$
for the hyperbolic and parabolic drives, respectively.
For $1\leq n_{\mathrm{CEP}},n_{\mathrm{AEP}}\leq q-1$, we obtain}
\begin{multline}
f_{\mathrm{hype}}^{(q;n_{\mathrm{CEP}},n_{\mathrm{AEP}})}(s)
=\frac{2\pi qc\mathcal C}{3L}s+\figopt{\frac c3\log\frac\beta{2\pi}}
+\frac{c\pi(n_{\mathrm{CEP}}+n_{\mathrm{AEP}})L}{6q\beta}\\
-\frac c6\log\frac{\sin^4[\pi q(x_0^{(\text{s})}-x_0^{(\text{u})})/L]}
{\left|\prod_{i=1}^2
\sin[\pi q(x_i-\lambda s-x_0^{(\text{u})})/L]
\sin[\pi q(x_i+\lambda s+x_0^{(\text{u})})/L]\right|}
+O(c e^{-2\pi L/(q\beta)}),
\label{eq:interior-f-hype}
\end{multline}
\begin{multline}
f_{\mathrm{para}}^{(q;n_{\mathrm{CEP}},n_{\mathrm{AEP}})}(s)
=\figopt{\frac c3\log\frac\beta{2\pi}}
+\frac{c\pi(n_{\mathrm{CEP}}+n_{\mathrm{AEP}})L}{6q\beta}\\
+\frac c6\log\left|\prod_{i=1}^2
\sin\frac{\pi q(x_i-\lambda s-x_0^{(\mathrm{para})})}L
\sin\frac{\pi q(x_i+\lambda s+x_0^{(\mathrm{para})})}L\right|
+O(c e^{-2\pi L/(q\beta)}).
\label{eq:interior-f-para}
\end{multline}
For finite \(\beta\), replace the first two thermal terms in each function
by the explicit thermal minimum in~\eqref{eq:interior-cor}.
These expressions include the small
\((1,1)\) region. The parabolic within-cycle logarithm remains
\(2c\log[1+s/(nT_{\mathrm{drive}})]/3=O(n^{-1})\).
Global high temperature \(\beta\ll L\) alone does not justify
\eqref{eq:interior-high-T} when \(q\) is large.

\paragraph{One vanishing effective length.}
For \((n_{\mathrm{CEP}},n_{\mathrm{AEP}})=(0,1)\) and \(q\ge2\),
\begin{align}
\SC\simeq{}&-\frac{\pi qc\mathcal C}{3L}t
+\frac c6\log\left[\frac{\beta L}{q\pi^2}
\sin\frac{q\pi\ell_A}{L}\sinh\frac{\pi L}{q\beta}
\frac{\sin^2[\pi q(x_0^{(\text{s})}-x_0^{(\text{u})})/L]}
{\left|\prod_{i=1}^2\sin[\pi q(x_i-\lambda s-x_0^{(\text{u})})/L]\right|}
\right],
\label{eq:mixed-cor-hype}\\
S_A\simeq{}&\frac{\pi qc\mathcal C}{3L}t
+\frac c6\log\left[\frac{\beta L}{q\pi^2}
\sin\frac{q\pi\ell_A}{L}\sinh\frac{\pi L}{q\beta}
\frac{\left|\prod_{i=1}^2\sin[\pi q(x_i+\lambda s+x_0^{(\text{u})})/L]\right|}
{\sin^2[\pi q(x_0^{(\text{s})}-x_0^{(\text{u})})/L]}\right].
\label{eq:mixed-total-hype}
\end{align}
For parabolic evolution the corresponding expressions are
\begin{align}
\SC\simeq{}& -\frac c3\log\!\frac{2\pi q\sqrt{\sigma_+^2+\sigma_-^2}\,t}{L}+\frac c6\log\left[\frac{\beta L}{q\pi^2}
\sin\frac{q\pi\ell_A}{L}\sinh\frac{\pi L}{q\beta}
\frac1{\left|\prod_{i=1}^2
\sin[\pi q(x_i-\lambda s-x_0^{\mathrm{para}})/L]\right|}\right],
\label{eq:mixed-cor-para}\\
S_A\simeq{}&\frac c3\log\!\frac{2\pi q\sqrt{\sigma_+^2+\sigma_-^2}\,t}{L}
+\frac c6\log\left[\frac{\beta L}{q\pi^2}
\sin\frac{q\pi\ell_A}{L}\sinh\frac{\pi L}{q\beta}
\left|\prod_{i=1}^2\sin\frac{\pi q(x_i+\lambda s+x_0^{\mathrm{para}})}L
\right|\right].
\label{eq:mixed-total-para}
\end{align}
For \((1,0)\), exchange the chiral and antichiral sine products.
Half the late-time Jacobian growth cancels. \figopt{Using the growth coefficients for $(0,1)$ in
Table~\ref{tab:late-time-entanglement}, we obtain the finite parts
at high temperature,}
\begin{multline}
f_{\mathrm{hype}}^{(q;0,1)}(s)=\frac{\pi qc\mathcal C}{3L}s
+\frac{c\pi L}{6q\beta}\\
+\frac c6\log\left[\frac{\beta L}{2q\pi^2}
\sin\frac{q\pi\ell_A}{L}
\frac{\left|\prod_{i=1}^2\sin[\pi q(x_i+\lambda s+x_0^{(u)})/L]\right|}
{\sin^2[\pi q(x_0^{(s)}-x_0^{(u)})/L]}\right]
+O(c e^{-2\pi L/(q\beta)}),
\label{eq:mixed-f-hype}
\end{multline}
\begin{multline}
f_{\mathrm{para}}^{(q;0,1)}(s)=\frac{c\pi L}{6q\beta}\\
+\frac c6\log\left[\frac{\beta L}{2q\pi^2}
\sin\frac{q\pi\ell_A}{L}
\left|\prod_{i=1}^2\sin\frac{\pi q(x_i+\lambda s+x_0^{\mathrm{para}})}L
\right|\right]+O(c e^{-2\pi L/(q\beta)}).
\label{eq:mixed-f-para}
\end{multline}

\paragraph{One vanishing complementary length.}
For \((q,q-1)\) and \(q\ge2\), use precisely
\eqref{eq:mixed-cor-hype}--\eqref{eq:mixed-total-para} with
\(\ell_A\mapsto L-\ell_A\), adding \(\SBH\) to both \(\SC\) and
\(S_A\). For \((q-1,q)\), exchange sectors.
\zyxmod{To obtain the finite parts at high temperature, we make the same replacement in~\eqref{eq:mixed-f-hype} and~\eqref{eq:mixed-f-para} and add $\SBH$ to each expression.}
Their leading thermal offset is \(c\pi(2q+1)L/(6q\beta)\).
These are the eventual horizon expressions.

For \((q,q-1)\), their hyperbolic branch-selection condition is
\begin{align}
\frac{2\pi q\mathcal C}{L}t>{}&
\log\left[\frac{L}{q\beta}\sin\frac{q\pi(L-\ell_A)}L
\frac{\sin^2[\pi q(x_0^{(s)}-x_0^{(u)})/L]}
{\left|\prod_{i=1}^2\sin[\pi q(x_i-\lambda s-x_0^{(u)})/L]\right|}
\right]\nonumber\\
&+\log\frac{\sinh[\pi L/(q\beta)]e^{2\pi L/\beta}}
{\sinh(\pi L/\beta)\sinh[\pi(q-1)L/(q\beta)]}.
\label{eq:branch-crossover}
\end{align}
For parabolic evolution replace the left side by \(2\log\!\frac{2\pi q\sqrt{\sigma_+^2+\sigma_-^2}\,t}{L}\),
the stable-point sine numerator by \(1\), and \(x_0^{(u)}\) by
\(x_0^{\mathrm{para}}\). These are leading fixed-phase conditions,
not exact finite-time inequalities.
At \(\beta\ll L/q\), the parabolic condition becomes
\begin{equation}
\frac{2\pi q\sqrt{\sigma_+^2+\sigma_-^2}\,t}{L}\gtrsim
\left[\frac{2L}{q\beta}\sin\frac{q\pi(L-\ell_A)}L
\frac1{\left|\prod_{i=1}^2
\sin[\pi q(x_i-\lambda s-x_0^{\mathrm{para}})/L]\right|}\right]^{1/2}
e^{\pi L/(q\beta)}.
\label{eq:parabolic-crossover}
\end{equation}
The transition time can therefore be exponentially large in
\(L/(q\beta)\). Before it, the direct branch has two finite lengths
and retains the full Jacobian growth.

\paragraph{The exceptional \(q=1\) mixed region.}
For \((0,1)\), both RT branches have one shrinking length. Hyperbolic
evolution gives
\begin{align}
S_A\simeq{}&\frac{\pi c\mathcal C}{3L}t
+\frac c6\log\left[\frac{\beta L}{\pi^2}
\sin\frac{\pi\ell_A}L\sinh\frac{\pi L}\beta\right]
-\frac c6\log\sin^2\frac{\pi(x_0^{(s)}-x_0^{(u)})}L\nonumber\\
&+\min\left\{\frac c6\log\left|\prod_{i=1}^2
\sin\frac{\pi(x_i+\lambda s+x_0^{(u)})}L\right|,\right.\nonumber\\
&\left.\hspace{16mm}\frac c6\log\left|\prod_{i=1}^2
\sin\frac{\pi(x_i-\lambda s-x_0^{(u)})}L\right|+\SBH\right\}.
\label{eq:q1-mixed}
\end{align}
For parabolic evolution replace the secular term by \(\frac c3\log\!\frac{2\pi \sqrt{\sigma_+^2+\sigma_-^2}\,t}{L}\),
delete the stable-point sine term, and replace \(x_0^{(u)}\) by
\(x_0^{\mathrm{para}}\).
The hyperbolic horizon condition is
\begin{equation}
\frac{\left|\prod_{i=1}^2\sin[\pi(x_i+\lambda s+x_0^{(u)})/L]\right|}
{\left|\prod_{i=1}^2\sin[\pi(x_i-\lambda s-x_0^{(u)})/L]\right|}
>e^{2\pi L/\beta},
\label{eq:q1-horizon}
\end{equation}
with the same position replacement for parabolic evolution.
For \((1,0)\), exchange sectors. \zyxmod{For fixed $s$ away from endpoint crossings, the direct branch dominates at sufficiently high temperature. The high-temperature limit is nonuniform near a crossing.}

\subsection{Early-time entanglement entropy and quasiparticle predictions}\label{app:numercompare}
\zyxmod{For hyperbolic and parabolic drives, we compare the early-time entanglement entropy obtained from the twist-operator formalism with the quasiparticle prediction of Section~\ref{sec:earlytimeEE}.}

\figopt{\zyxmod{We choose $q$, $\lambda$, and $(\sigma_0,\sigma_+,\sigma_-)$ as in~\eqref{eq:example-parameters}.}} \zyxmod{With these parameters, the envelope $v_t(x)$ is}
\begin{align}
v_t(x)=
\begin{cases}
   \displaystyle \figopt{1-\sin ({8\pi(x+t)}/{L})},&\quad \text{\zyxmod{hyperbolic}}: \,\,\sigma_+^2+\sigma_-^2>(\sigma_0+\lambda)^2,\\
    \displaystyle \figopt{2+\cos (8\pi(x+ t)/L)},& \quad\text{\zyxmod{parabolic}}:\,\,\sigma_+^2+\sigma_-^2=(\sigma_0+\lambda)^2,\label{vteq}
\end{cases}
\end{align}
with $\bar v_t(x)=v_t(-x)$. 

\begin{figure}[htbp]
  \centering
   \captionsetup[subfigure]{font=footnotesize,justification=centering}
\includegraphics[width=0.82\linewidth]{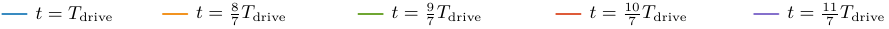}
    % 第一行
    \begin{subfigure}[t]{0.48\textwidth}
        \centering
    \includegraphics[width=\linewidth]{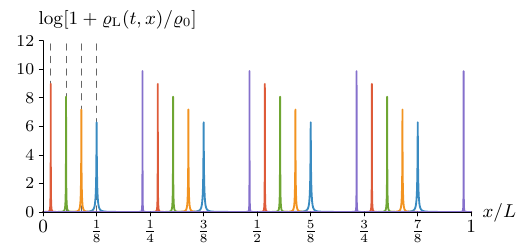}
        \caption{Left-moving quasiparticle density (hyperbolic)}
        \label{fig:a}
    \end{subfigure}
    \hfill
    \begin{subfigure}[t]{0.48\textwidth}
        \centering
        \includegraphics[width=\linewidth]{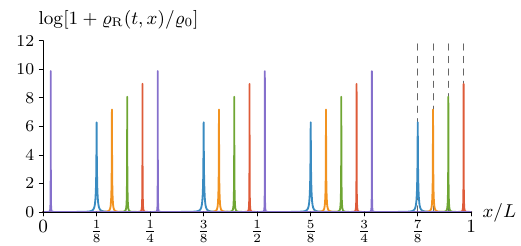}
        \caption{Right-moving quasiparticle density (hyperbolic)}
        \label{fig:b}
    \end{subfigure}

    \medskip

    % 第二行
    \begin{subfigure}[t]{0.48\textwidth}
        \centering
        \includegraphics[width=\linewidth]{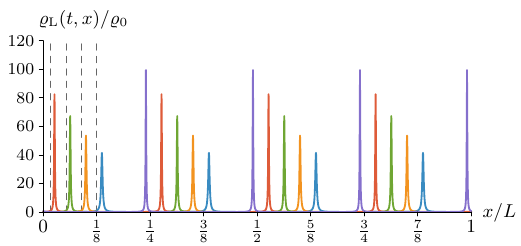}
        \caption{Left-moving quasiparticle density (parabolic)}
        \label{fig:c}
    \end{subfigure}
    \hfill
    \begin{subfigure}[t]{0.48\textwidth}
        \centering
        \includegraphics[width=\linewidth]{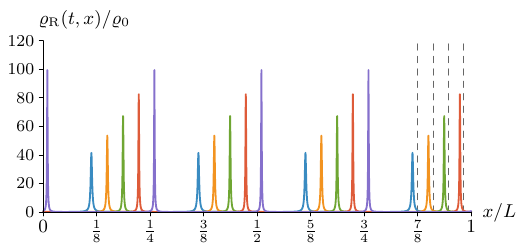}
        \caption{Right-moving quasiparticle density (parabolic)}
        \label{fig:d}
    \end{subfigure}

    \caption {The distributions of the right-moving and left-moving
quasiparticle densities at different times within an \figopt{early-time driving cycle $t=T_{\text{drive}}+s$ ($0\leq s< T_{\text{drive}}$). We normalize each density by its uniform initial value, $\varrho_0=c\pi/(6\beta)$. We set $L=10^7$ such that $T_{\text{drive}}=2.5\times10^6$. Vertical dashed lines mark the asymptotic peak positions at the sampling times shown.
We obtain these positions from~\eqref{eq:entropy-translated-fixed-points}
using the chiral trajectory in panels~(a) and~(c) and the antichiral trajectory
in panels~(b) and~(d).}}
    \label{fig:four}
\end{figure}

Using \eqref{vteq} and \eqref{rhoteq}, we first plot the distributions of the right-moving and left-moving quasiparticle densities at time $t$, as shown in Figure \ref{fig:four}.
From these figures, it can be clearly seen that the quasiparticles develop $q=4$ uniformly moving peaks shortly after the evolution began. \zyxmod{The peak heights grow exponentially under the hyperbolic drive and polynomially under the parabolic drive.} In both cases, the peaks move asymptotically with a constant velocity $\pm \lambda$. 

\begin{figure}[htbp]
\centering
\includegraphics[width=0.9\textwidth]{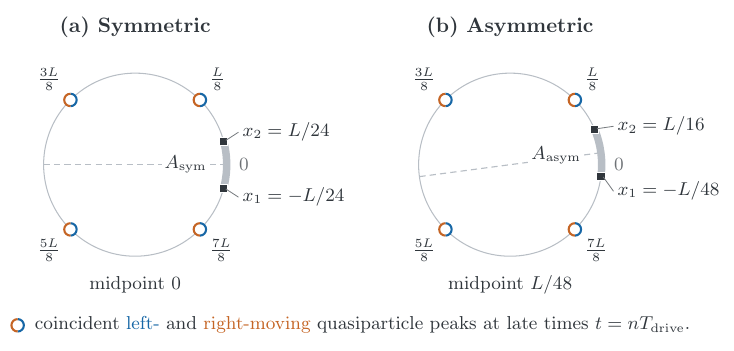}
\caption{Symmetric (a) and asymmetric (b) configurations of the subsystem $A$ with length $\ell_A=L/12$.  \figopt{As shown in Figure \ref{fig:four}, we have four left-moving and four right-moving quasiparticle peaks. As $n$ increases, they approach $x=L/8,\,3L/8,\,5L/8,\,7L/8$ at $t= n T_{\text{drive}}$.}}
\label{fig:floquet-entanglement-initial-geometry}
\end{figure}

\zyxmod{We next compare the early-time entanglement entropy at high temperature with the quasiparticle prediction.} Subsystem \(A\) can be symmetric with respect to \(x=\frac{r L}{2q},\,\,r=0,1,...,2q-1\), or it can be asymmetric. We call the former a symmetric configuration and the latter an asymmetric configuration. \zyxmod{We show both configurations in Figure~\ref{fig:floquet-entanglement-initial-geometry}.}

\begin{figure}[htbp]
    \centering

    % 第一行
    \begin{subfigure}[t]{0.48\textwidth}
        \centering
        \includegraphics[width=\linewidth]{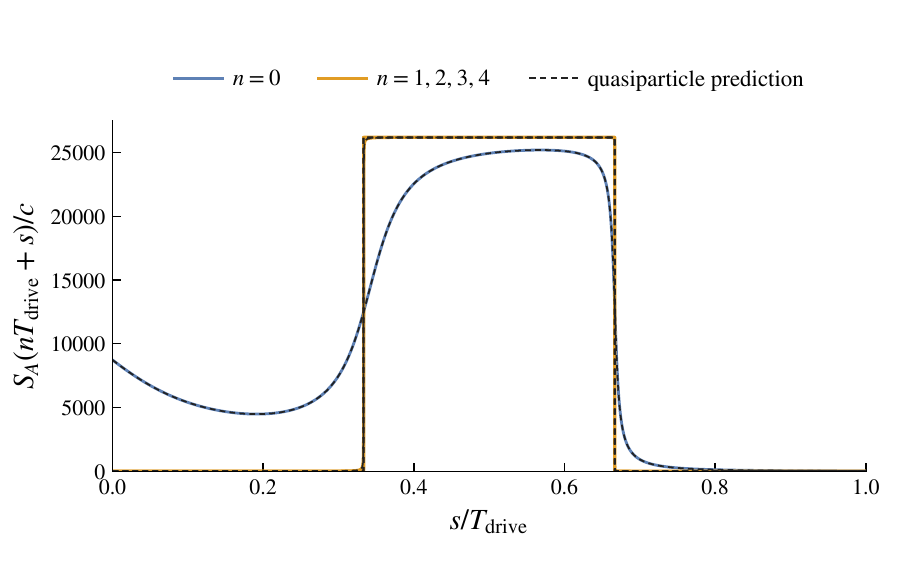}
        \caption{symmetric configuration (hyperbolic)}
        \label{fig:a}
    \end{subfigure}
    \hfill
    \begin{subfigure}[t]{0.48\textwidth}
        \centering
        \includegraphics[width=\linewidth]{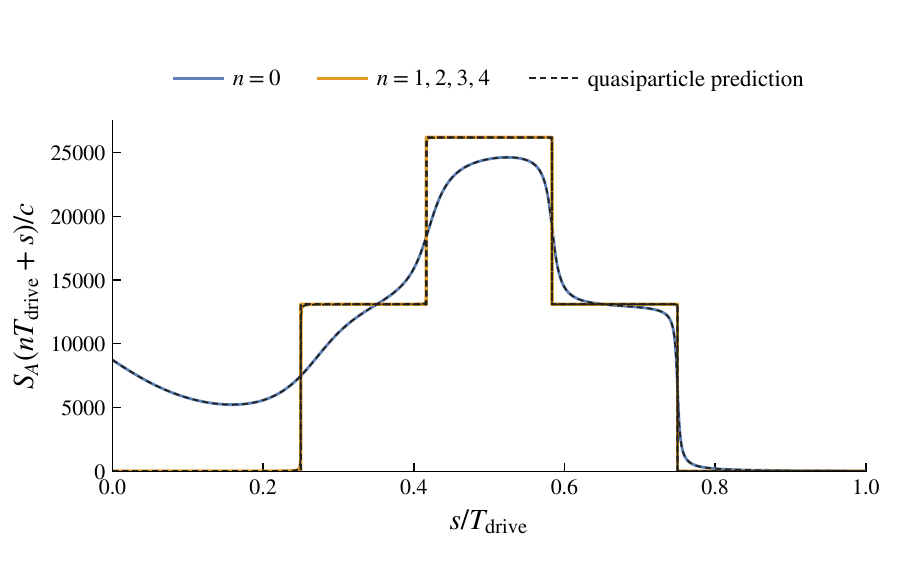}
        \caption{asymmetric configuration (hyperbolic)}
        \label{fig:b}
    \end{subfigure}

    \medskip

    % 第二行
    \begin{subfigure}[t]{0.48\textwidth}
        \centering
        \includegraphics[width=\linewidth]{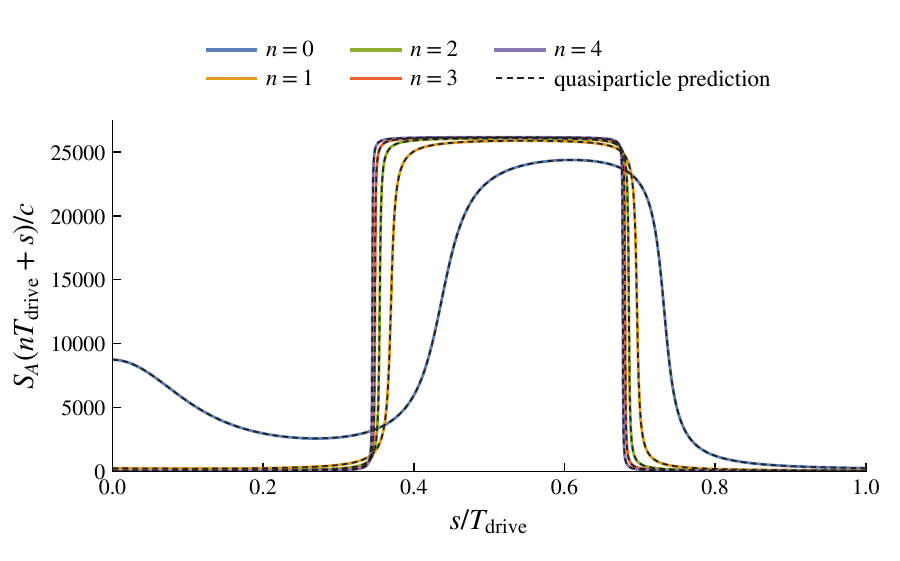}
        \caption{symmetric configuration (parabolic)}
        \label{fig:c}
    \end{subfigure}
    \hfill
    \begin{subfigure}[t]{0.48\textwidth}
        \centering
        \includegraphics[width=\linewidth]{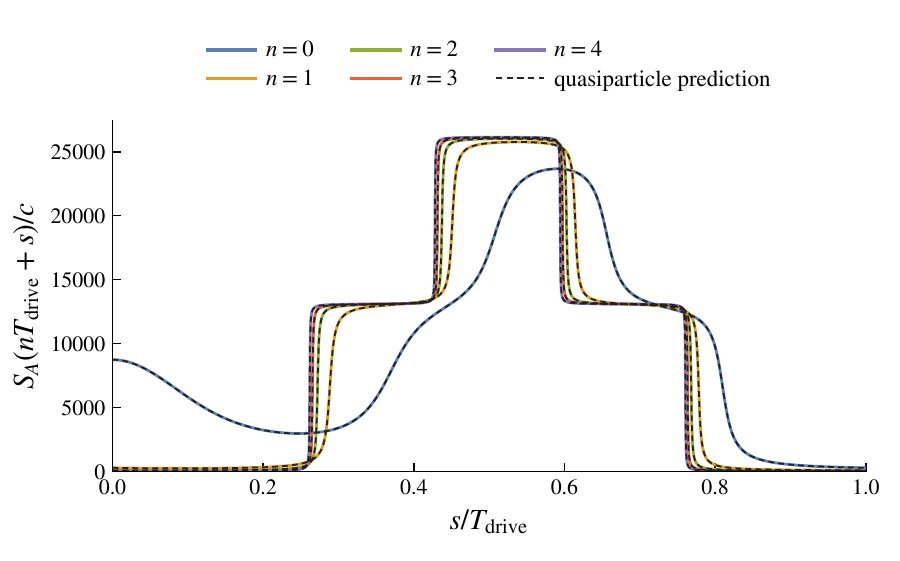}
        \caption{asymmetric configuration (parabolic)}
        \label{fig:d}
    \end{subfigure}

    \caption {Early-time entanglement entropy at \zyxmod{high temperature} (solid lines) and \zyxmod{quasiparticle} predictions (dashed lines).  \figopt{We set $L = 10^7$ and $\beta = 100$ in units of the UV cutoff. Both
configurations have subsystem length $L/12$, with midpoint 0 in (a) and (c) and $L/48$ in (b) and (d).}  }
    \label{fig:fourEE}
\end{figure}

As shown in Figure \ref{fig:fourEE}, we \zyxmod{plot} the early-time entanglement entropy of a small symmetric/asymmetric subsystem at high temperature. \zyxmod{The solid lines of different colors represent the holographic entanglement entropy given by~\eqref{JcsJ} and \eqref{eq:SAcor} in different early-time driving cycles.}  The result is seen
to be in excellent agreement with the quasiparticle prediction \eqref{quasipre} (dashed lines)\footnote{One small difference is that when the holographic entanglement entropy decays to the vacuum state value $S_{\rm vac}^{(q)}(\ell_A)$ in \eqref{Svacq}, the quasiparticle prediction decays towards 0. 
This difference also appears in \cite{Goto:2021sqx}. 
The near-zero
quasiparticle result  reflects the disappearance of the extensive
thermal contribution. The residual vacuum entanglement is too small
to resolve on the scale of Figure~\ref{fig:fourEE}.}.

\bibliographystyle{JHEP}
\bibliography{biblio}

@article{Malvimat:2024vhr,
    author = "Malvimat, Vinay and Porey, Somnath and Roy, Baishali",
    title = "{Krylov complexity in 2d CFTs with SL(2, {\ensuremath{\mathbb{R}}}) deformed Hamiltonians}",
    eprint = "2402.15835",
    archivePrefix = "arXiv",
    primaryClass = "hep-th",
    doi = "10.1007/JHEP02(2025)035",
    journal = "JHEP",
    volume = "02",
    pages = "035",
    year = "2025"
}

@article{Das:2024vqe,
    author = "Das, Suchetan and Ezhuthachan, Bobby and Porey, Somnath and Roy, Baishali",
    title = "{Notes on heating phase dynamics in Floquet CFTs and Modular quantization}",
    eprint = "2406.10899",
    archivePrefix = "arXiv",
    primaryClass = "hep-th",
    month = "6",
    year = "2024"
}

@article{MacCormack:2018rwq,
    author = "MacCormack, Ian and Liu, Aike and Nozaki, Masahiro and Ryu, Shinsei",
    title = "{Holographic Duals of Inhomogeneous Systems: The Rainbow Chain and the Sine-Square Deformation Model}",
    eprint = "1812.10023",
    archivePrefix = "arXiv",
    primaryClass = "cond-mat.str-el",
    doi = "10.1088/1751-8121/ab3944",
    journal = "J. Phys. A",
    volume = "52",
    number = "50",
    pages = "505401",
    year = "2019"
}

@article{Porey:2026wgb,
    author = "Porey, Somnath and Roy, Baishali and Roy, Rahul and Ezhuthachan, Bobby",
    title = "{Holographic Duals of $SL^{(q)}(2, \mathbb{R})$ Deformed CFTs}",
    eprint = "2611.25240",
    archivePrefix = "arXiv",
    primaryClass = "hep-th",
    month = "11",
    year = "2026"
}

@article{Das:2024lra,
    author = "Das, Jayashish and Kundu, Arnab",
    title = "{Flowery horizons {\&} bulk observers: sl$^{(q)}$(2,{\,}{\ensuremath{\mathbb{R}}}), drive in 2d holographic CFT}",
    eprint = "2412.18536",
    archivePrefix = "arXiv",
    primaryClass = "hep-th",
    doi = "10.1007/JHEP05(2025)035",
    journal = "JHEP",
    volume = "05",
    pages = "035",
    year = "2025"
}

@article{Gill:2026wcj,
    author = "Gill, Ankit and Sarkar, Anurag",
    title = "{Krylov Complexity in Periodically Driven CFTs and Critical Fermions}",
    eprint = "2605.26250",
    archivePrefix = "arXiv",
    primaryClass = "hep-th",
    month = "5",
    year = "2026"
}

@article{Ares:2026vjt,
    author = "Ares, Filiberto and Das, Jayashish and Kundu, Arnab",
    title = "{Symmetry Resolved Entanglement Entropy: Equipartition under Driven and Non-unitary Evolution in a Compact Boson CFT}",
    eprint = "2603.28567",
    archivePrefix = "arXiv",
    primaryClass = "hep-th",
    month = "3",
    year = "2026"
}

@article{Banerjee:2024zqb,
    author = "Banerjee, Tista and Das, Suchetan and Sengupta, Krishnendu",
    title = "{Entanglement asymmetry in periodically driven quantum systems}",
    eprint = "2412.03654",
    archivePrefix = "arXiv",
    primaryClass = "quant-ph",
    doi = "10.21468/SciPostPhys.19.2.051",
    journal = "SciPost Phys.",
    volume = "19",
    number = "2",
    pages = "051",
    year = "2025"
}

@article{Asplund:2015eha,
    author = "Asplund, Curtis T. and Bernamonti, Alice and Galli, Federico and Hartman, Thomas",
    title = "{Entanglement Scrambling in 2d Conformal Field Theory}",
    eprint = "1506.03772",
    archivePrefix = "arXiv",
    primaryClass = "hep-th",
    doi = "10.1007/JHEP09(2015)110",
    journal = "JHEP",
    volume = "09",
    pages = "110",
    year = "2015"
}

@article{Roberts:2012aq,
    author = "Roberts, Matthew M.",
    title = "{Time evolution of entanglement entropy from a pulse}",
    eprint = "1204.1982",
    archivePrefix = "arXiv",
    primaryClass = "hep-th",
    doi = "10.1007/JHEP12(2012)027",
    journal = "JHEP",
    volume = "12",
    pages = "027",
    year = "2012"
}

@article{Banados:1998gg,
    author = "Banados, Maximo",
    editor = "Falomir, H. and Gamboa Saravi, R. E. and Schaposnik, F. A.",
    title = "{Three-dimensional quantum geometry and black holes}",
    eprint = "hep-th/9901148",
    archivePrefix = "arXiv",
    doi = "10.1063/1.59661",
    journal = "AIP Conf. Proc.",
    volume = "484",
    number = "1",
    pages = "147--169",
    year = "1999"
}

@article{Das:2022pez,
    author = "Das, Suchetan and Ezhuthachan, Bobby and Kundu, Arnab and Porey, Somnath and Roy, Baishali and Sengupta, Krishnendu",
    title = "{Brane detectors of a dynamical phase transition in a driven CFT}",
    eprint = "2212.04201",
    archivePrefix = "arXiv",
    primaryClass = "hep-th",
    doi = "10.21468/SciPostPhys.15.5.202",
    journal = "SciPost Phys.",
    volume = "15",
    number = "5",
    pages = "202",
    year = "2023"
}

@article{Khetrapal2023,
  author = {Surbhi Khetrapal},
  title = {{Chaos and operator growth in 2d CFT}},
  journal = {JHEP},
  volume = {03},
  pages = {176},
  year = {2023},
  doi = {10.1007/JHEP03(2023)176},
  eprint = {2210.15860},
  archivePrefix = {arXiv},
  primaryClass = {hep-th}
}

@article{DasEtAl2022DrivenOTOC,
  author = {Suchetan Das and Bobby Ezhuthachan and Arnab Kundu and Somnath Porey and Baishali Roy and K. Sengupta},
  title = {{Out-of-Time-Order correlators in driven conformal field theories}},
  journal = {JHEP},
  volume = {08},
  pages = {221},
  year = {2022},
  doi = {10.1007/JHEP08(2022)221},
  eprint = {2202.12815},
  archivePrefix = {arXiv},
  primaryClass = {hep-th}
}

@article{LapierreEtAl2025Chaos,
  author = {Bastien Lapierre and Tokiro Numasawa and Titus Neupert and Shinsei Ryu},
  title = {{Floquet engineered inhomogeneous quantum chaos in critical systems}},
  journal = {Phys. Rev. B},
  volume = {112},
  number = {10},
  pages = {104317},
  year = {2025},
  doi = {10.1103/cn3z-vfgr},
  eprint = {2405.01642},
  archivePrefix = {arXiv},
  primaryClass = {cond-mat.str-el}
}

@article{DasEtAl2024HigherD,
  author = {Diptarka Das and Sumit R. Das and Arnab Kundu and Krishnendu Sengupta},
  title = {{Exactly solvable Floquet dynamics for conformal field theories in dimensions greater than two}},
  journal = {JHEP},
  volume = {09},
  pages = {095},
  year = {2024},
  doi = {10.1007/JHEP09(2024)095},
  eprint = {2311.13468},
  archivePrefix = {arXiv},
  primaryClass = {hep-th}
}

@article{DasEtAl2026HigherD,
  author = {Diptarka Das and Sumit R. Das and Arnab Kundu and Krishnendu Sengupta},
  title = {{Dynamical phases of higher dimensional Floquet CFTs}},
  journal = {SciPost Phys.},
  volume = {20},
  number = {2},
  pages = {045},
  year = {2026},
  doi = {10.21468/SciPostPhys.20.2.045},
  eprint = {2504.00099},
  archivePrefix = {arXiv},
  primaryClass = {hep-th}
}

@article{Lapierre:2025zsg,
    author = "Lapierre, Bastien and Pelliconi, Pietro and Ryu, Shinsei and Sonner, Julian",
    title = "{Driven nonunitary dynamics of quantum critical systems}",
    eprint = "2505.01508",
    archivePrefix = "arXiv",
    primaryClass = "cond-mat.str-el",
    doi = "10.1103/lwrz-jxrr",
    journal = "Phys. Rev. B",
    volume = "112",
    number = "10",
    pages = "104322",
    year = "2025"
}

@article{Bai:2026avl,
    author = "Bai, Chen and Mao, Weibo and Nozaki, Masahiro and Tan, Mao Tian and Wen, Xueda",
    title = "{Relaxation process during complex time evolution in two-dimensional integrable and chaotic CFTs}",
    eprint = "2601.09290",
    archivePrefix = "arXiv",
    primaryClass = "hep-th",
    reportNumber = "RIKEN-iTHEMS-Report-26",
    doi = "10.1007/JHEP08(2026)085",
    journal = "JHEP",
    volume = "08",
    pages = "085",
    year = "2026"
}

@article{Mao:2025cfl,
    author = "Mao, Weibo and Miyata, Akihiro and Nozaki, Masahiro and Omidi, Farzad",
    title = "{Entanglement Dynamics by (Non-)Unitary Local Operator Quenches in a 2D Holographic CFT}",
    eprint = "2512.18781",
    archivePrefix = "arXiv",
    primaryClass = "hep-th",
    reportNumber = "RIKEN-iTHEMS-Report-25",
    month = "12",
    year = "2025"
}

@article{Lapierre:2025gyf,
    author = "Lapierre, Bastien and Moosavi, Per and Oblak, Blagoje",
    title = "{Nonequilibrium probes of quantum geometry in gapless systems}",
    eprint = "2511.09639",
    archivePrefix = "arXiv",
    primaryClass = "cond-mat.str-el",
    doi = "10.1103/g647-2bnc",
    journal = "Phys. Rev. Res.",
    volume = "8",
    number = "4",
    pages = "043177",
    year = "2026"
}

@article{Li:2025rzl,
    author = "Li, Zhehan and Li, Zhifeng and Tian, Jia",
    title = "{The holography of the 2D inhomogeneously deformed CFT}",
    eprint = "2502.11135",
    archivePrefix = "arXiv",
    primaryClass = "hep-th",
    doi = "10.1007/JHEP05(2025)161",
    journal = "JHEP",
    volume = "05",
    pages = "161",
    year = "2025"
}

@article{Erdmenger:2025chu,
    author = "Erdmenger, Johanna and Kastikainen, Jani and Schuhmann, Tim",
    title = "{Driven inhomogeneous CFT as a theory in curved space-time}",
    eprint = "2508.18350",
    archivePrefix = "arXiv",
    primaryClass = "hep-th",
    doi = "10.1007/JHEP02(2026)255",
    journal = "JHEP",
    volume = "02",
    pages = "255",
    year = "2026"
}

@article{deBoer:2023lrd,
    author = "de Boer, Jan and Godet, Victor and Kastikainen, Jani and Keski-Vakkuri, Esko",
    title = "{Quantum information geometry of driven CFTs}",
    eprint = "2306.00099",
    archivePrefix = "arXiv",
    primaryClass = "hep-th",
    doi = "10.1007/JHEP09(2023)087",
    journal = "JHEP",
    volume = "09",
    pages = "087",
    year = "2023"
}

@article{Ishibashi:2015jba,
    author = "Ishibashi, Nobuyuki and Tada, Tsukasa",
    title = "{Infinite circumference limit of conformal field theory}",
    eprint = "1504.00138",
    archivePrefix = "arXiv",
    primaryClass = "hep-th",
    reportNumber = "UTHEP-672, RIKEN-TH-209, RIKEN-QHP-186, UTHEP-672, RIKEN-TH-209, RIKEN-QHP-186",
    doi = "10.1088/1751-8113/48/31/315402",
    journal = "J. Phys. A",
    volume = "48",
    number = "31",
    pages = "315402",
    year = "2015"
}

@article{Ishibashi:2016bey,
    author = "Ishibashi, Nobuyuki and Tada, Tsukasa",
    title = "{Dipolar quantization and the infinite circumference limit of two-dimensional conformal field theories}",
    eprint = "1602.01190",
    archivePrefix = "arXiv",
    primaryClass = "hep-th",
    reportNumber = "UTHEP-681, RIKEN-TH-210, RIKEN-QHP-211, RIKEN-STAMP-24",
    doi = "10.1142/S0217751X16501700",
    journal = "Int. J. Mod. Phys. A",
    volume = "31",
    number = "32",
    pages = "1650170",
    year = "2016"
}

@article{Lapierre:2019rwj,
    author = "Lapierre, Bastien and Choo, Kenny and Tauber, Cl{\'e}ment and Tiwari, Apoorv and Neupert, Titus and Chitra, Ramasubramanian",
    title = "{Emergent black hole dynamics in critical Floquet systems}",
    eprint = "1909.08618",
    archivePrefix = "arXiv",
    primaryClass = "cond-mat.str-el",
    doi = "10.1103/PhysRevResearch.2.023085",
    journal = "Phys. Rev. Res.",
    volume = "2",
    number = "2",
    pages = "023085",
    year = "2020"
}

@article{Wen:2020wee,
    author = "Wen, Xueda and Fan, Ruihua and Vishwanath, Ashvin and Gu, Yingfei",
    title = "{Periodically, quasiperiodically, and randomly driven conformal field theories}",
    eprint = "2006.10072",
    archivePrefix = "arXiv",
    primaryClass = "cond-mat.stat-mech",
    doi = "10.1103/PhysRevResearch.3.023044",
    journal = "Phys. Rev. Res.",
    volume = "3",
    number = "2",
    pages = "023044",
    year = "2021"
}

@article{Han:2020kwp,
    author = "Han, Bo and Wen, Xueda",
    title = "{Classification of $SL_2$ deformed Floquet conformal field theories}",
    eprint = "2008.01123",
    archivePrefix = "arXiv",
    primaryClass = "cond-mat.stat-mech",
    doi = "10.1103/PhysRevB.102.205125",
    journal = "Phys. Rev. B",
    volume = "102",
    number = "20",
    pages = "205125",
    year = "2020"
}

@article{Lapierre:2020ftq,
    author = "Lapierre, Bastien and Moosavi, Per",
    title = "{Geometric approach to inhomogeneous Floquet systems}",
    eprint = "2010.11268",
    archivePrefix = "arXiv",
    primaryClass = "cond-mat.stat-mech",
    doi = "10.1103/PhysRevB.103.224303",
    journal = "Phys. Rev. B",
    volume = "103",
    pages = "224303",
    year = "2021"
}

@article{Nozaki:2014uaa,
    author = "Nozaki, Masahiro",
    title = "{Notes on Quantum Entanglement of Local Operators}",
    eprint = "1405.5875",
    archivePrefix = "arXiv",
    primaryClass = "hep-th",
    reportNumber = "YITP-14-41, YITP-14-41",
    doi = "10.1007/JHEP10(2014)147",
    journal = "JHEP",
    volume = "10",
    pages = "147",
    year = "2014"
}

@article{RahavGilaryFishman2003,
  author = {Saar Rahav and Ido Gilary and Shmuel Fishman},
  title = {{Effective Hamiltonians for periodically driven systems}},
  journal = {Physical Review A},
  volume = {68},
  pages = {013820},
  year = {2003},
  doi = {10.1103/PhysRevA.68.013820},
  eprint = {nlin/0301033},
  archivePrefix = {arXiv}
}

@article{Maricq1982,
  author = {M. Matti Maricq},
  title = {{Application of average Hamiltonian theory to the NMR of solids}},
  journal = {Physical Review B},
  volume = {25},
  pages = {6622--6632},
  year = {1982},
  doi = {10.1103/PhysRevB.25.6622}
}

@article{Maricq1988,
  author = {M. Matti Maricq},
  title = {{Relaxation and equilibrium of a spin system coupled to a radiation field}},
  journal = {Physical Review B},
  volume = {37},
  pages = {7215--7229},
  year = {1988},
  doi = {10.1103/PhysRevB.37.7215}
}

@article{Magnus1954,
  author = {Wilhelm Magnus},
  title = {{On the exponential solution of differential equations for a linear operator}},
  journal = {Communications on Pure and Applied Mathematics},
  volume = {7},
  number = {4},
  pages = {649--673},
  year = {1954},
  doi = {10.1002/cpa.3160070404}
}

@article{SenNandySengupta2016,
  author = {Arnab Sen and Sourav Nandy and Krishnendu Sengupta},
  title = {{Entanglement generation in periodically driven integrable systems: Dynamical phase transitions and steady state}},
  journal = {Phys. Rev. B},
  volume = {94},
  pages = {214301},
  year = {2016},
  doi = {10.1103/PhysRevB.94.214301},
  eprint = {1511.03668},
  archivePrefix = {arXiv},
  url = {https://doi.org/10.1103/PhysRevB.94.214301}
}

@article{GoldmanDalibard2014,
  author = {Nathan Goldman and Jean Dalibard},
  title = {{Periodically-driven quantum systems: Effective Hamiltonians and engineered gauge fields}},
  journal = {Physical Review X},
  volume = {4},
  pages = {031027},
  year = {2014},
  doi = {10.1103/PhysRevX.4.031027},
  eprint = {1404.4373},
  archivePrefix = {arXiv}
}

@article{BukovDAlessioPolkovnikov2015,
  author = {Marin Bukov and Luca D'Alessio and Anatoli Polkovnikov},
  title = {{Universal High-Frequency Behavior of Periodically Driven Systems: from Dynamical Stabilization to Floquet Engineering}},
  journal = {Advances in Physics},
  volume = {64},
  pages = {139--226},
  year = {2015},
  doi = {10.1080/00018732.2015.1055918},
  eprint = {1407.4803},
  archivePrefix = {arXiv}
}

@article{YangEtAl2019FloquetDQPT,
  author = {Kai Yang and Longwen Zhou and Wenchao Ma and Xi Kong
            and Pengfei Wang and Xi Qin and Xing Rong and Ya Wang
            and Fazhan Shi and Jiangbin Gong and Jiangfeng Du},
  title = {{Floquet dynamical quantum phase transitions}},
  journal = {Physical Review B},
  volume = {100},
  pages = {085308},
  year = {2019},
  doi = {10.1103/PhysRevB.100.085308},
  eprint = {1901.10365},
  archivePrefix = {arXiv}
}

@article{ZhouDu2021FloquetDQPT,
  author = {Longwen Zhou and Qianqian Du},
  title = {{Floquet dynamical quantum phase transitions in periodically quenched systems}},
  journal = {Journal of Physics: Condensed Matter},
  volume = {33},
  pages = {345403},
  year = {2021},
  doi = {10.1088/1361-648X/ac0b60},
  eprint = {2011.00199},
  archivePrefix = {arXiv}
}

@article{Das2010Freezing,
  author = {Arnab Das},
  title = {{Exotic freezing of response in a quantum many-body system}},
  journal = {Physical Review B},
  volume = {82},
  pages = {172402},
  year = {2010},
  doi = {10.1103/PhysRevB.82.172402},
  eprint = {0904.2172},
  archivePrefix = {arXiv}
}

@article{HegdeEtAl2014Freezing,
  author = {Swathi S. Hegde and Hemant Katiyar and T. S. Mahesh
            and Arnab Das},
  title = {{Freezing a quantum magnet by repeated quantum interference: An experimental realization}},
  journal = {Physical Review B},
  volume = {90},
  pages = {174407},
  year = {2014},
  doi = {10.1103/PhysRevB.90.174407},
  eprint = {1307.8219},
  archivePrefix = {arXiv}
}

@article{ElseBauerNayak2016,
  author = {Dominic V. Else and Bela Bauer and Chetan Nayak},
  title = {{Floquet Time Crystals}},
  journal = {Physical Review Letters},
  volume = {117},
  pages = {090402},
  year = {2016},
  doi = {10.1103/PhysRevLett.117.090402},
  eprint = {1603.08001},
  archivePrefix = {arXiv}
}

@article{Zhang2017TimeCrystal,
  author = {J. Zhang and P. W. Hess and A. Kyprianidis and P. Becker
            and A. Lee and J. Smith and G. Pagano and I.-D. Potirniche
            and A. C. Potter and A. Vishwanath and N. Y. Yao
            and C. Monroe},
  title = {{Observation of a discrete time crystal}},
  journal = {Nature},
  volume = {543},
  pages = {217--220},
  year = {2017},
  doi = {10.1038/nature21413},
  eprint = {1609.08684},
  archivePrefix = {arXiv}
}

@article{Choi2017TimeCrystal,
  author = {Soonwon Choi and Joonhee Choi and Renate Landig
            and Georg Kucsko and Hengyun Zhou and Junichi Isoya
            and Fedor Jelezko and Shinobu Onoda and Hitoshi Sumiya
            and Vedika Khemani and Curt von Keyserlingk
            and Norman Y. Yao and Eugene Demler and Mikhail D. Lukin},
  title = {{Observation of discrete time-crystalline order in a disordered dipolar many-body system}},
  journal = {Nature},
  volume = {543},
  pages = {221--225},
  year = {2017},
  doi = {10.1038/nature21426},
  eprint = {1610.08057},
  archivePrefix = {arXiv}
}

@article{Lindner2011FloquetTopology,
  author = {Netanel H. Lindner and Gil Refael and Victor Galitski},
  title = {{Floquet topological insulator in semiconductor quantum wells}},
  journal = {Nature Physics},
  volume = {7},
  pages = {490--495},
  year = {2011},
  doi = {10.1038/nphys1926},
  eprint = {1008.1792},
  archivePrefix = {arXiv}
}

@article{Rechtsman2013PhotonicFloquet,
  author = {Mikael C. Rechtsman and Julia M. Zeuner and Yonatan Plotnik
            and Yaakov Lumer and Daniel Podolsky and Felix Dreisow
            and Stefan Nolte and Mordechai Segev and Alexander Szameit},
  title = {{Photonic Floquet topological insulators}},
  journal = {Nature},
  volume = {496},
  pages = {196--200},
  year = {2013},
  doi = {10.1038/nature12066},
  eprint = {1212.3146},
  archivePrefix = {arXiv}
}

@article{Jotzu2014Haldane,
  author = {Gregor Jotzu and Michael Messer and R{\'e}mi Desbuquois
            and Martin Lebrat and Thomas Uehlinger and Daniel Greif
            and Tilman Esslinger},
  title = {{Experimental realization of the topological Haldane model with ultracold fermions}},
  journal = {Nature},
  volume = {515},
  pages = {237--240},
  year = {2014},
  doi = {10.1038/nature13915},
  eprint = {1406.7874},
  archivePrefix = {arXiv}
}

@article{Shirley1965,
  author = {Jon H. Shirley},
  title = {{Solution of the Schr{\"o}dinger Equation with a Hamiltonian Periodic in Time}},
  journal = {Physical Review},
  volume = {138},
  pages = {B979--B987},
  year = {1965},
  doi = {10.1103/PhysRev.138.B979}
}

@article{DAlessioRigol2014,
  author = {Luca D'Alessio and Marcos Rigol},
  title = {{Long-time behavior of periodically driven isolated interacting lattice systems}},
  journal = {Physical Review X},
  volume = {4},
  pages = {041048},
  year = {2014},
  doi = {10.1103/PhysRevX.4.041048},
  eprint = {1402.5141},
  archivePrefix = {arXiv}
}

@article{Kudler-Flam:2023ahk,
    author = "Kudler-Flam, Jonah and Nozaki, Masahiro and Numasawa, Tokiro and Ryu, Shinsei and Tan, Mao Tian",
    title = {{Bridging two quantum quench problems {\textemdash} local joining quantum quench and M{\"o}bius quench {\textemdash} and their holographic dual descriptions}},
    eprint = "2309.04665",
    archivePrefix = "arXiv",
    primaryClass = "hep-th",
    doi = "10.1007/JHEP08(2024)213",
    journal = "JHEP",
    volume = "08",
    pages = "213",
    year = "2024"
}

@article{Mao:2024cnm,
    author = "Mao, Weibo and Nozaki, Masahiro and Tamaoka, Kotaro and Tan, Mao Tian",
    title = "{Local operator quench induced by two-dimensional inhomogeneous and homogeneous CFT Hamiltonians}",
    eprint = "2403.15851",
    archivePrefix = "arXiv",
    primaryClass = "hep-th",
    reportNumber = "RIKEN-iTHEMS-Report-24",
    doi = "10.1007/JHEP07(2024)200",
    journal = "JHEP",
    volume = "07",
    pages = "200",
    year = "2024"
}

@article{Mao:2025hkp,
    author = "Mao, Weibo and Nozaki, Masahiro",
    title = "{Time ordering effects and destruction of quasiparticles in two-dimensional holographic CFTs}",
    eprint = "2508.07645",
    archivePrefix = "arXiv",
    primaryClass = "hep-th",
    reportNumber = "RIKEN-iTHEMS-Report-25",
    doi = "10.1007/JHEP04(2026)053",
    journal = "JHEP",
    volume = "04",
    pages = "053",
    year = "2026"
}

@article{Miyata:2024gvr,
    author = "Miyata, Akihiro and Nozaki, Masahiro and Tamaoka, Kotaro and Watanabe, Masataka",
    title = "{Hawking-Page and entanglement phase transition in 2d CFT on curved backgrounds}",
    eprint = "2406.06121",
    archivePrefix = "arXiv",
    primaryClass = "hep-th",
    reportNumber = "RIKEN-iTHEMS-Report-24",
    doi = "10.1007/JHEP08(2024)190",
    journal = "JHEP",
    volume = "08",
    pages = "190",
    year = "2024"
}

@article{Bai:2024azk,
    author = "Bai, Chen and Miyata, Akihiro and Nozaki, Masahiro",
    title = {{Entanglement dynamics in 2d HCFTs on the curved background: the case of q-M{\"o}bius Hamiltonian}},
    eprint = "2408.06594",
    archivePrefix = "arXiv",
    primaryClass = "hep-th",
    reportNumber = "RIKEN-iTHEMS-Report-24",
    doi = "10.1007/JHEP12(2024)208",
    journal = "JHEP",
    volume = "12",
    pages = "208",
    year = "2024"
}

@article{Bernamonti:2024fgx,
    author = "Bernamonti, Alice and Galli, Federico and Ge, Dongsheng",
    title = {{Boundary-induced transitions in M{\"o}bius quenches of holographic BCFT}},
    eprint = "2402.16555",
    archivePrefix = "arXiv",
    primaryClass = "hep-th",
    doi = "10.1007/JHEP06(2024)184",
    journal = "JHEP",
    volume = "06",
    pages = "184",
    year = "2024"
}

@article{Moosavi2024,
  author = {Moosavi, Per},
  title = {{Inhomogeneous conformal field theory out of equilibrium}},
  journal = {Ann. Henri Poincare},
  volume = {25},
  pages = {1083--1122},
  year = {2024},
  doi = {10.1007/s00023-021-01118-0},
  eprint = {1912.04821},
  archivePrefix = {arXiv}
}

@article{LiuEtAl2025,
  author = {Liu, Xinyu and McDonald, Alexander and Numasawa, Tokiro and Lian, Biao and Ryu, Shinsei},
  title = {{Inhomogeneous Quantum Quenches of Conformal Field Theory with Boundaries}},
  journal = {Phys. Rev. Lett.},
  volume = {134},
  pages = {220404},
  year = {2025},
  doi = {10.1103/PhysRevLett.134.220404},
  eprint = {2309.04540},
  archivePrefix = {arXiv}
}

@article{Okunishi2016,
  author = {Okunishi, Kouichi},
  title = {{Sine-square deformation and Mobius quantization of two-dimensional conformal field theory}},
  journal = {PTEP},
  volume = {2016},
  pages = {063A02},
  year = {2016},
  doi = {10.1093/ptep/ptw060},
  eprint = {1603.09543},
  archivePrefix = {arXiv}
}

@article{Polkovnikov2011,
  author = {Anatoli Polkovnikov and Krishnendu Sengupta and Alessandro Silva and Mukund Vengalattore},
  title = {{Colloquium: Nonequilibrium dynamics of closed interacting quantum systems}},
  journal = {Rev. Mod. Phys.},
  volume = {83},
  pages = {863--883},
  year = {2011},
  doi = {10.1103/RevModPhys.83.863},
  eprint = {1007.5331},
  archivePrefix = {arXiv}
}

@article{NozakiNumasawaTakayanagi2014,
  author = {Masahiro Nozaki and Tokiro Numasawa and Tadashi Takayanagi},
  title = {{Quantum Entanglement of Local Operators in Conformal Field Theories}},
  journal = {Phys. Rev. Lett.},
  volume = {112},
  pages = {111602},
  year = {2014},
  doi = {10.1103/PhysRevLett.112.111602},
  eprint = {1401.0539},
  archivePrefix = {arXiv},
  primaryClass = {hep-th}
}

@article{HeEtAl2014,
  author = {Song He and Tokiro Numasawa and Tadashi Takayanagi and Kento Watanabe},
  title = {{Quantum Dimension as Entanglement Entropy in 2D CFTs}},
  journal = {Phys. Rev. D},
  volume = {90},
  pages = {041701},
  year = {2014},
  doi = {10.1103/PhysRevD.90.041701},
  eprint = {1403.0702},
  archivePrefix = {arXiv},
  primaryClass = {hep-th}
}

@article{Eisert2015,
  author = {J. Eisert and M. Friesdorf and C. Gogolin},
  title = {{Quantum many-body systems out of equilibrium}},
  journal = {Nature Phys.},
  volume = {11},
  pages = {124--130},
  year = {2015},
  doi = {10.1038/nphys3215},
  eprint = {1408.5148},
  archivePrefix = {arXiv}
}

@article{CalabreseCardy2005,
  author = {Pasquale Calabrese and John Cardy},
  title = {{Evolution of Entanglement Entropy in One-Dimensional Systems}},
  journal = {J. Stat. Mech.},
  volume = {0504},
  pages = {P04010},
  year = {2005},
  doi = {10.1088/1742-5468/2005/04/P04010},
  eprint = {cond-mat/0503393},
  archivePrefix = {arXiv}
}

@article{CalabreseCardy2006,
  author = {Pasquale Calabrese and John Cardy},
  title = {{Time-dependence of correlation functions following a quantum quench}},
  journal = {Phys. Rev. Lett.},
  volume = {96},
  pages = {136801},
  year = {2006},
  doi = {10.1103/PhysRevLett.96.136801},
  eprint = {cond-mat/0601225},
  archivePrefix = {arXiv}
}

@article{Wen:2018vux,
    author = "Wen, Xueda and Wu, Jie-Qiang",
    title = "{Quantum dynamics in sine-square deformed conformal field theory: Quench from uniform to nonuniform conformal field theory}",
    eprint = "1802.07765",
    archivePrefix = "arXiv",
    primaryClass = "cond-mat.str-el",
    doi = "10.1103/PhysRevB.97.184309",
    journal = "Phys. Rev. B",
    volume = "97",
    number = "18",
    pages = "184309",
    year = "2018"
}

@article{calabrese2009entanglement,
  title={Entanglement entropy and conformal field theory},
  author={Calabrese, Pasquale and Cardy, John},
  journal={Journal of physics a: mathematical and theoretical},
  volume={42},
  number={50},
  pages={504005},
  year={2009},
  publisher={IOP Publishing}
}

@article{vekic1993smooth,
  title={Smooth boundary conditions for quantum lattice systems},
  author={Veki{\'c}, M and White, SR},
  journal={Physical review letters},
  volume={71},
  number={26},
  pages={4283},
  year={1993},
  publisher={APS}
}

@article{gendiar2009spherical,
  title={Spherical deformation for one-dimensional quantum systems},
  author={Gendiar, Andrej and Krcmar, Roman and Nishino, Tomotoshi},
  journal={Progress of Theoretical Physics},
  volume={122},
  number={4},
  pages={953--967},
  year={2009},
  publisher={Oxford University Press}
}

@article{ueda2008hyperbolic,
  title={Hyperbolic deformation on quantum lattice hamiltonians},
  author={Ueda, Hiroshi and Nishino, Tomotoshi},
  journal={Journal of the Physical Society of Japan},
  volume={78},
  number={1},
  pages={014001},
  year={2008},
  publisher={The Physical Society of Japan}
}

@article{gendiar2011suppression,
  title={Suppression of finite-size effects in one-dimensional correlated systems},
  author={Gendiar, A and Dani{\v{s}}ka, M and Lee, Y and Nishino, T},
  journal={Physical Review A—Atomic, Molecular, and Optical Physics},
  volume={83},
  number={5},
  pages={052118},
  year={2011},
  publisher={APS}
}

@article{katsura2012sine,
  title={Sine-square deformation of solvable spin chains and conformal field theories},
  author={Katsura, Hosho},
  journal={Journal of Physics A: Mathematical and Theoretical},
  volume={45},
  number={11},
  pages={115003},
  year={2012},
  publisher={IOP Publishing}
}

@article{wen2022floquet,
      title={Floquet's Refrigerator: Conformal Cooling in Driven Quantum Critical Systems}, 
      author={Xueda Wen and Ruihua Fan and Ashvin Vishwanath},
      year={2022},
      eprint={2211.00040},
      archivePrefix={arXiv},
      primaryClass={cond-mat.str-el},
      url={https://arxiv.org/abs/2211.00040}, 
}

@article{Goto:2021sqx,
    author = "Goto, Kanato and Nozaki, Masahiro and Ryu, Shinsei and Tamaoka, Kotaro and Tan, Mao Tian",
    title = "{Non-equilibrating a black hole with inhomogeneous quantum quench}",
    eprint = "2112.14388",
    archivePrefix = "arXiv",
    primaryClass = "hep-th",
    reportNumber = "RIKEN-iTHEMS-Report-21",
    doi = "10.1007/JHEP08(2025)186",
    journal = "JHEP",
    volume = "08",
    pages = "186",
    year = "2025"
}

@article{Calabrese:2016xau,
    author = "Calabrese, Pasquale and Cardy, John",
    title = "{Quantum quenches in 1  +  1 dimensional conformal field theories}",
    eprint = "1603.02889",
    archivePrefix = "arXiv",
    primaryClass = "cond-mat.stat-mech",
    doi = "10.1088/1742-5468/2016/06/064003",
    journal = "J. Stat. Mech.",
    volume = "1606",
    number = "6",
    pages = "064003",
    year = "2016"
}

@article{Wen:2018agb,
    author = "Wen, Xueda and Wu, Jie-Qiang",
    title = "{Floquet conformal field theory}",
    eprint = "1805.00031",
    archivePrefix = "arXiv",
    primaryClass = "cond-mat.str-el",
    reportNumber = "MIT-CTP-4999",
    month = "4",
    year = "2018"
}

@article{Fan:2019upv,
    author = "Fan, Ruihua and Gu, Yingfei and Vishwanath, Ashvin and Wen, Xueda",
    title = "{Emergent Spatial Structure and Entanglement Localization in Floquet Conformal Field Theory}",
    eprint = "1908.05289",
    archivePrefix = "arXiv",
    primaryClass = "cond-mat.str-el",
    doi = "10.1103/PhysRevX.10.031036",
    journal = "Phys. Rev. X",
    volume = "10",
    number = "3",
    pages = "031036",
    year = "2020"
}

@article{Fan:2020orx,
    author = "Fan, Ruihua and Gu, Yingfei and Vishwanath, Ashvin and Wen, Xueda",
    title = "{Floquet conformal field theories with generally deformed Hamiltonians}",
    eprint = "2011.09491",
    archivePrefix = "arXiv",
    primaryClass = "hep-th",
    doi = "10.21468/SciPostPhys.10.2.049",
    journal = "SciPost Phys.",
    volume = "10",
    number = "2",
    pages = "049",
    year = "2021"
}

@article{Das:2021gts,
    author = "Das, Diptarka and Ghosh, Roopayan and Sengupta, Krishnendu",
    title = "{Conformal Floquet dynamics with a continuous drive protocol}",
    eprint = "2101.04140",
    archivePrefix = "arXiv",
    primaryClass = "hep-th",
    doi = "10.1007/JHEP05(2021)172",
    journal = "JHEP",
    volume = "05",
    pages = "172",
    year = "2021"
}

@article{Andersen:2020xvu,
    author = "Andersen, Malthe and N{\o}rfjand, Frederik and Zinner, Nikolaj Thomas",
    title = "{Real-time correlation function of Floquet conformal fields}",
    eprint = "2011.08494",
    archivePrefix = "arXiv",
    primaryClass = "cond-mat.str-el",
    doi = "10.1103/PhysRevD.103.056005",
    journal = "Phys. Rev. D",
    volume = "103",
    number = "5",
    pages = "056005",
    year = "2021"
}

@article{Jiang:2024hgt,
    author = "Jiang, Hanzhi and Mezei, M{\'a}rk",
    title = "{New horizons for inhomogeneous quenches and Floquet CFT}",
    eprint = "2404.07884",
    archivePrefix = "arXiv",
    primaryClass = "hep-th",
    doi = "10.1007/JHEP04(2025)025",
    journal = "JHEP",
    volume = "04",
    pages = "025",
    year = "2025"
}

@article{MaldacenaStrominger1998,
  author = {Maldacena, Juan and Strominger, Andrew},
  title = {{AdS3} Black Holes and a Stringy Exclusion Principle},
  journal = {JHEP},
  volume = {12},
  pages = {005},
  year = {1998},
  doi = {10.1088/1126-6708/1998/12/005},
  eprint = {hep-th/9804085},
  archivePrefix = {arXiv}
}

@article{EguchiOoguri1987,
  author = {Eguchi, Tohru and Ooguri, Hirosi},
  title = {Conformal and current algebras on a general {Riemann} surface},
  journal = {Nucl. Phys. B},
  volume = {282},
  pages = {308--328},
  year = {1987},
  doi = {10.1016/0550-3213(87)90686-9}
}

@article{DubailStephanVitiCalabrese2017,
  author = {Dubail, J{\'e}r{\^o}me and St{\'e}phan, Jean-Marie and Viti, Jacopo and Calabrese, Pasquale},
  title = {{Conformal Field Theory for Inhomogeneous One-dimensional Quantum Systems: the Example of Non-Interacting Fermi Gases}},
  journal = {SciPost Phys.},
  volume = {2},
  pages = {002},
  year = {2017},
  doi = {10.21468/SciPostPhys.2.1.002},
  eprint = {1606.04401},
  archivePrefix = {arXiv},
  primaryClass = {cond-mat.str-el}
}

@article{Ryu:2006bv,
    author = "Ryu, Shinsei and Takayanagi, Tadashi",
    title = "{Holographic derivation of entanglement entropy from AdS/CFT}",
    eprint = "hep-th/0603001",
    archivePrefix = "arXiv",
    doi = "10.1103/PhysRevLett.96.181602",
    journal = "Phys. Rev. Lett.",
    volume = "96",
    pages = "181602",
    year = "2006"
}

@article{Banados:1992wn,
    author = "Ba{\~n}ados, M{\'a}ximo and Teitelboim, Claudio and Zanelli, Jorge",
    title = "{The Black hole in three-dimensional space-time}",
    eprint = "hep-th/9204099",
    archivePrefix = "arXiv",
    doi = "10.1103/PhysRevLett.69.1849",
    journal = "Phys. Rev. Lett.",
    volume = "69",
    pages = "1849--1851",
    year = "1992"
}

@article{Hosur:2015ylk,
    author = "Hosur, Pavan and Qi, Xiao-Liang and Roberts, Daniel A. and Yoshida, Beni",
    title = "{Chaos in quantum channels}",
    eprint = "1511.04021",
    archivePrefix = "arXiv",
    primaryClass = "hep-th",
    doi = "10.1007/JHEP02(2016)004",
    journal = "JHEP",
    volume = "02",
    pages = "004",
    year = "2016"
}
\end{document}